%% file: main.tex
\documentclass[%
 reprint,
superscriptaddress,
preprintnumbers,
nofootinbib,
 amsmath,amssymb,
 aps, 
prd,
floatfix,
]{revtex4-2}

\usepackage{graphicx} 
\usepackage{bm}
\usepackage{mathtools} 

\usepackage[caption=false]{subfig}
\usepackage[usenames,dvipsnames]{color}
\usepackage{xcolor}
\usepackage{orcidlink}
\usepackage{booktabs}

\usepackage{longtable}
\usepackage{booktabs}

\usepackage[normalem]{ulem}
\usepackage{natbib}

\providecommand{\aap}{Astron. Astrophys.}
\providecommand{\aj}{Astron. J.}
\providecommand{\apj}{Astrophys. J.}

\providecommand{\mnras}{Mon. Not. R. Astron. Soc.}

\usepackage{mwe}

\definecolor{darkcyan}{RGB}{0, 139, 139}

\newcommand{\ICTS}{International Centre for Theoretical Sciences,
    Tata Institute of Fundamental Research, Bangalore 560089, India}
\newcommand{\IITM}{Department of Physics, Indian Institute of Technology Madras, Chennai 600036, India}
\newcommand{\CSGC}{Centre for Strings, Gravitation and Cosmology, Department of Physics, Indian Institute of Technology Madras, Chennai 600036, India}

\newcommand{\NIKHEF}{Nikhef – National Institute for Subatomic Physics,
Science Park 105, 1098 XG Amsterdam, The Netherlands}

\newcommand{\wrapcell}[1]{\begin{tabular}[t]{@{}l@{}}#1\end{tabular}}

\newcommand{\NumEvents}{82}
\newcommand{\NumCircEvents}{48}

\newcommand{\chirpmass}{\mathcal{M}_{\rm c}}
\newcommand{\chirpmassdet}{\mathcal{M}_{\rm c}^{\rm{det}}}
\newcommand{\chieff}{\chi_{\rm{eff}}}
\newcommand{\precspin}{\chi_{\rm{p}}}
\newcommand{\bayesfactor}{\mathcal{B}_{\rm C}^{\rm E}}
\newcommand{\logbayesfactor}{\log_{10} \bayesfactor{}}

\newcommand{\esigmahm}{\texttt{ESIGMAHM}}

\newcommand{\imresigma}{\texttt{IMRESIGMA}}
\newcommand{\nrsur}{\texttt{NRSur7dq4}}
\newcommand{\esigma}{\texttt{ESIGMA}}
\newcommand{\imrphenomxphm}{\texttt{IMRPhenomXPHM}}
\newcommand{\seobnrvfourphm}{\texttt{SEOBNRv4PHM}}

\newcommand{\inspiralesigmahm}{\texttt{InspiralESIGMAHM}}
\newcommand{\imresigmahm}{\texttt{IMRESIGMAHM}}

\newcommand{\bilby}{\texttt{bilby}}

\begin{document}

\title{Uncovering Orbital Eccentricity in GWTC-3 with \imresigmahm{}: New Evidence from GW191204\_171526}

\author{Akash Maurya~\orcidlink{0009-0006-9399-9168}}\email{akash.maurya@icts.res.in}\affiliation{\ICTS}
\author{Anuj Mishra~\orcidlink{0000-0002-2580-2339}}\affiliation{\ICTS}
\author{Kaushik Paul~\orcidlink{0000-0002-8406-6503}}\affiliation{\NIKHEF}\affiliation{\ICTS}
\author{Prayush Kumar~\orcidlink{0000-0001-5523-4603}}\affiliation{\ICTS}
\author{Samanwaya Mukherjee~\orcidlink{0000-0002-9055-5784}}\affiliation{\ICTS}
\author{Chandra Kant Mishra~\orcidlink{0000-0002-8115-8728}}\affiliation{\CSGC}\affiliation{\IITM}

\begin{abstract}
    Orbital eccentricity is among the cleanest gravitational-wave (GW) signatures of dynamical binary black hole (BBH) formation. We present a systematic Bayesian analysis of \NumEvents{} BBH events from the third LIGO-Virgo-KAGRA (LVK) gravitational-wave transient catalog (GWTC-3) using \imresigmahm{}, an aligned-spin, eccentric inspiral-merger-ringdown waveform model incorporating higher-order spherical harmonic modes. Across the catalog, our inferred source parameters are broadly consistent with the public quasicircular LVK analyses. Evaluating eccentric-to-quasicircular $\log_{10}$ Bayes factors ($\log_{10}\mathcal{B}^{\rm E}_{\rm C}$), we identify five systems with substantial to decisive support for eccentricity ($\log_{10}\mathcal{B}^{\rm E}_{\rm C} \gtrsim 0.5$): GW200129\_065458 ($3.57^{ \pm 0.15}$), GW191204\_171526 ($1.06^{ \pm 0.14}$), GW200208\_222617 ($0.74^{ \pm 0.11}$), GW190620\_030421 ($0.61^{ \pm 0.11}$), and GW190701\_203306 ($0.48^{ \pm 0.13}$). 
    In particular, we report the first substantial Bayesian evidence for eccentricity in GW191204\_171526 ($e_{10} = 0.14^{+0.05}_{-0.07}$), a low-mass binary ($M \simeq 20\, \rm M_\odot$) whose long inspiral accumulates many cycles in the sensitive band while eccentricity remains appreciable, making it particularly well suited for eccentricity inference.
    Complementary analyses with the eccentric, spin-precessing model \texttt{TEOBResumS-Dal\'i} confirm that this support for eccentricity persists in the presence of spin precession, while leaving open the possibility of a mildly precessing, eccentric system.
    For GW200129\_065458, however, the evidence for eccentricity is largely driven by LIGO Livingston data below $50~$Hz, a frequency band affected by an overlapping instrumental glitch, undermining the robustness of the eccentricity evidence.
    We also report a significant effect of the choice of reference frequency of measurement of mean anomaly on its inference in eccentric analyses.
    We find that the mean anomaly is largely unconstrained at $10~$Hz but is well measured when posterior samples are evolved to higher reference frequencies, highlighting the sensitivity of its inference to this choice. 
    By investigating data-quality issues, prior sensitivity, consistency of eccentricity inference across the detector band, and waveform model limitations, we conclude that each of these events remains an interesting BBH candidate with a potentially dynamical astrophysical origin. Our findings highlight the importance of independent waveform-model analyses and careful treatment of waveform systematics and data quality in searches for eccentric compact binaries.
\end{abstract}

\date{December 15, 2026}
\maketitle

\section{Introduction}
Over the past decade, the LIGO--Virgo--KAGRA (LVK) Collaboration~\citep{KAGRA:2013rdx, LIGOScientific:2014pky, Capote:2024rmo, LIGO:2024kkz, PhysRevD.102.062003, Tse:2019wcy, Abbott:2016xvh, LIGOScientific:2016emj, Harry:2010zz, VIRGO:2014yos, VIRGO:2026okv, Virgo:2022kwz, Virgo:2022ysc, Virgo:2019juy, KAGRA:2020tym, Aso:2013eba, Somiya:2011np} has reported numerous gravitational-wave (GW) detections from compact binary coalescences (CBCs)~\citep{LIGOScientific:2018mvr, LIGOScientific:2020ibl, LIGOScientific:2021usb, KAGRA:2021vkt, LIGOScientific:2025slb, LIGOScientific:2026wfs, LIGOScientific:2019lzm, KAGRA:2023pio, LIGOScientific:2025snk, LIGOScientific:2026jgl}.
With advances in GW data-analysis techniques and waveform modeling, the properties of these sources can now be measured with increasing precision, revealing a diverse population of merging binary black holes (BBHs). This diversity, together with population-level analyses, suggests that the observed BBH population may arise from multiple formation pathways rather than a single dominant channel~\citep{Zevin:2021rtf, Bouffanais:2021wgt, Wong:2020qgl, LIGOScientific:2018jsj, LIGOScientific:2020kqk, KAGRA:2021duu, LIGOScientific:2025pvj, LIGOScientific:2026ctl}. These proposed channels encompass the isolated evolution of massive stellar binaries~\citep{Belczynski:2016obo}, dynamical assembly in dense stellar environments such as globular and nuclear star clusters~\citep{Rodriguez:2016kxx, Antonini:2015zsa}, gas-assisted formation and evolution in active galactic nucleus (AGN) disks~\citep{McKernan:2014oxa, Bartos:2017ggb, Stone:2016wvy, Li:2023yyt, Li:2025iux}, and primordial black hole (PBH) binaries formed in the early Universe~\citep{Bird:2016dcv, Sasaki:2016jop, Clesse:2016ajy}. However, the relative contributions of these channels to the observed population and their distinguishing observational signatures remain uncertain~\citep{LIGOScientific:2018jsj, LIGOScientific:2020kqk, KAGRA:2021duu, LIGOScientific:2025pvj, LIGOScientific:2026ctl, LIGOScientific:2023lpe}.

Binaries formed in isolation in galactic fields are expected to be nearly circular by the time they enter the sensitivity band of ground-based detectors, since the energy and angular momentum loss due to GW emission damps orbital eccentricity over the long inspiral~\citep{PhysRev.136.B1224, Postnov:2014tza}. In contrast, dynamical formation can produce binaries with appreciable eccentricity in the detector band. In dense environments such as globular clusters and galactic nuclei, binaries can be assembled or hardened through close encounters, and in hierarchical triples through Kozai--Lidov oscillations. These processes can place binaries on orbits tight enough to merge before GW emission has substantially circularized their orbits, allowing them to enter the detector band with measurable eccentricity~\citep{Gultekin:2005fd, Samsing:2013kua, Antonini:2015zsa, Samsing:2017rat, Rodriguez:2017pec, Zevin:2018kzq, Samsing:2020tda, Fabj:2024jns, Samsing:2024syt, Rozner:2026jtj, Kozai:1962zz, Lidov:1962wjn}. Therefore, even a handful of confidently identified eccentric binaries would provide evidence for a contribution from \textit{the dynamical formation channel}~\citep{Postnov:2014tza, Zevin:2021rtf}, making
\textit{orbital eccentricity} a particularly useful parameter to investigate BBH formation pathways.

Several studies have reported evidence for eccentricity in individual GW events~\citep{Wu:2020zwr, Lenon:2020oza, Romero-Shaw:2021ual, Romero-Shaw:2022xko, Romero-Shaw:2020thy, Gayathri:2020coq, Gamba:2021gap, Gupte:2024jfe, Planas:2025jny, Morras:2025xfu, Planas:2025plq, Romero-Shaw:2025vbc, McMillin:2025hof, Kacanja:2025kpr, Jan:2025fps, LIGOScientific:2025brd, Phukon:2025cky, Xu:2025ajj, Zeeshan:2026pga, Gupte:2026whi, Malagon:2026uev, Lange:2026eqx, Pompili:2026yxq, Zeeshan:2026vsi, Wang:2026lur, McMillin:2026qiq}. However, the evidence remains inconclusive, and these findings continue to be scrutinized~\citep{Romero-Shaw:2019itr, OShea:2021faf, Iglesias:2022xfc, Ramos-Buades:2023yhy, Jan:2025zcm, Clarke:2026cuw, Lange:2026eqx, McMillin:2026qiq, Li:2026wel}. The prospects for identifying eccentric binaries are expected to improve substantially with the planned third-generation (3G) detectors~\citep{2017arXiv170200786A, Babak:2021mhe, Punturo:2010zz, Hild:2011np, LIGOScientific:2016wof, Reitze:2019iox}. In particular, their superior low-frequency sensitivity will provide access to much longer inspirals, while the increased number of high signal-to-noise ratio (SNR) detections will improve the prospects for identifying binaries with smaller eccentricities, making them well suited to uncovering an eccentric sub-population of CBCs~\citep{Saini:2023wdk}.

However, accurate interpretation of GW observations requires high-fidelity waveform models that incorporate all relevant physical effects, such that systematic biases remain subdominant to statistical uncertainties.
Realizing reliable measurements of orbital eccentricity therefore requires accurate and efficient eccentric waveform models. Many inspiral-only~\citep{Yunes:2009yz, Cornish:2010cd, ShapiroKey:2010cnz, Huerta:2014eca, Tanay:2016zog, Loutrel:2017fgu, Tiwari:2019jtz, Tiwari:2020hsu, Moore:2018kvz, Moore:2019xkm, Sridhar:2024zms, Klein:2018ybm, Klein:2021jtd, Morras:2025nlp, Morras:2025nbp, Morras:2026fho, Alvaro-Diaz:2026acu}, and inspiral-merger-ringdown (IMR) eccentric waveform models~\citep{Huerta:2016rwp, Huerta:2017kez, Chen:2020lzc, Paul:2024ujx, Hinder:2017sxy, Chattaraj:2022tay, Manna:2024ycx, Manna:2026hzd, Ramos-Buades:2021adz, Gamboa:2024hli, Gamboa:2026jht, Gamboa:2026ybr, Chiaramello:2020ehz, Nagar:2021gss, Gamba:2024cvy, Nagar:2024dzj, Nagar:2024oyk, Albanesi:2025txj, Gamba:2025qfg, Cao:2017ndf, Liu:2019jpg, Liu:2021pkr, Liu:2023dgl, Planas:2025feq, Ramos-Buades:2026kbq, Setyawati:2021gom, Wang:2023ueg, Islam:2024tcs, Islam:2024bza, Islam:2024zqo, Yun:2021jnh, Shi:2025paa, Islam:2025llx, Islam:2025rjl, Maurya:2025shc, Islam:2026zob, Islam:2021mha, Nee:2025nmh, Islam:2026blk} are now available in the literature.
These include \texttt{ENIGMA}/\texttt{ESIGMA} family of models with an eccentric inspiral piece attached to a quasicircular merger-ringdown piece \citep{Huerta:2016rwp, Huerta:2017kez, Chen:2020lzc, Paul:2024ujx, Hinder:2017sxy, Chattaraj:2022tay, Manna:2024ycx, Manna:2026hzd}, effective-one-body (EOB) models \citep{Ramos-Buades:2021adz, Gamboa:2024hli, Gamboa:2026jht, Gamboa:2026ybr, Chiaramello:2020ehz, Nagar:2021gss, Gamba:2024cvy, Nagar:2024dzj, Nagar:2024oyk, Albanesi:2025txj, Cao:2017ndf, Liu:2019jpg, Liu:2021pkr, Liu:2023dgl}, phenomenological models~\citep{Planas:2025feq, Ramos-Buades:2026kbq}, and eccentric surrogate models~\citep{Yun:2021jnh, Shi:2025paa, Islam:2025llx, Islam:2025rjl, Maurya:2025shc, Islam:2026zob}.
Eccentric NR surrogate models have also been developed, which extend the modeling to binaries that retain eccentricity through merger and ringdown~\citep{Islam:2021mha, Nee:2025nmh, Islam:2026blk}.

Even with an accurate waveform model that includes eccentricity as a parameter, its interpretation is not straightforward because other physical effects can produce waveform modulations that resemble those associated with eccentricity. In particular,
spin-induced precession of the binary orbits~\citep{Romero-Shaw:2022fbf, Xu:2022zza, Divyajyoti:2023rht, Divyajyoti:2025cwq, Jan:2025zcm, Tibrewal:2026jci}, microlensing of GWs~\citep{Mishra:2025dpa}, as well as hyperbolic encounters or dynamical captures~\citep{CalderonBustillo:2020xms, Gamba:2021gap, Lange:2026eqx} can introduce notable degeneracies with eccentricity.
Moreover, ignoring eccentricity can produce significant systematic biases in the inferred source parameters~\citep{Favata:2013rwa, Romero-Shaw:2020thy, Ramos-Buades:2019uvh, Favata:2021vhw, OShea:2021faf, Romero-Shaw:2022fbf, Cho:2022cdy, Divyajyoti:2023rht, Gupte:2024jfe, Das:2024zib, Divyajyoti:2025cwq}, and can also lead to spurious evidence for deviations from general relativity (GR)~\citep{ Gupta:2024gun, Saini:2022igm, Bhat:2022amc, Narayan:2023vhm, Saini:2023rto, Shaikh:2024wyn, Bhat:2024hyb, DuttaRoy:2024aew}. 
The inferred eccentricity can also depend on the choice of waveform model, since differences in their modeling approach and physics content (e.g., spins, orbital precession, subdominant GW modes) can shift the posteriors and the resulting evidence~\citep{OShea:2021faf, Jan:2025zcm, Pompili:2026yxq, Zeeshan:2026vsi, Tibrewal:2026shx}. Reliable inference of orbital eccentricity must therefore account for both parameter degeneracies and modeling systematics.

Analyzing the Gravitational-Wave Transient Catalog (GWTC) with different eccentric waveform models is well motivated.
As discussed above, existing eccentric models differ in modeling strategies and also in their physical content, which can leave their own imprints on the inferred eccentricity.
Consequently, analyses of the same events with different models can reach different conclusions about the presence and magnitude of eccentricity~\citep{OShea:2021faf, Jan:2025zcm, Pompili:2026yxq, Zeeshan:2026vsi, Tibrewal:2026shx}. 
A comprehensive picture of eccentricity in the observed GW population therefore relies on comparisons across different waveform models and analyses. Analyzing the full catalog with an independent model built with a different modeling approach provides an important cross-check on the robustness of earlier claims---signals that are recovered as eccentric across models are more credible, while those that do not may hint at modeling systematics. Furthermore, together with the existing results, they also allow us to better quantify the systematic uncertainty in eccentricity measurements in the current GW events. 

In this paper, we present an analysis of \NumEvents{} BBH events from the third LVK GW transient catalog (GWTC-3)~\citep{LIGOScientific:2018mvr, LIGOScientific:2020ibl, LIGOScientific:2021usb, KAGRA:2021vkt, LIGOScientific:2019lzm, KAGRA:2023pio} using an aligned-spin eccentric IMR waveform model with higher-order modes (HMs), \imresigmahm{}~\citep{Paul:2024ujx, esigmapy}. This model incorporates recent results from post-Newtonian theory, self-force, and black hole perturbation theory in its inspiral part, with state-of-the-art quasicircular numerical relativity (NR) surrogate model \nrsur{}~\citep{Varma:2019csw} used for the plunge-merger-ringdown (PMR) part. \imresigmahm{} provides the subdominant $(\ell, |m|) \in \{(2,1),\,(3,3),\,(3,2),\,(4,4),\,(4,3)\}$ spherical harmonic GW modes in addition to the dominant $(2,\pm 2)$ modes, and is restricted to binaries with mass ratios $q \coloneq m_2/m_1 \ge 1/6\,$ due to the domain of validity of its PMR model \nrsur{}.

Our results are largely consistent with recent analyses utilizing aligned-spin eccentric IMR models~\citep{Romero-Shaw:2021ual, Romero-Shaw:2022xko, Romero-Shaw:2020thy, Gupte:2024jfe, Planas:2025jny, Romero-Shaw:2025vbc, Pompili:2026yxq}.
We find substantial indications of eccentricity in {\bf GW200129\_065458} (hereafter GW200129), {\bf GW191204\_171526} (hereafter GW191204\_17), {\bf GW200208\_222617} (hereafter GW200208\_22), {\bf GW190620\_030421} (hereafter GW190620), {\bf GW190701\_203306} (hereafter GW190701)\footnote{Throughout this paper, we use abbreviated designations for all \NumEvents{} analyzed events for brevity; their full official LVK catalog names are listed in Table~\ref{tab: properties} of Appendix~\ref{app:event_properties_summary}.}.
We infer the strongest evidence of eccentricity in GW200129 and GW191204\_17, followed by GW200208\_22, GW190620, and GW190701.
In particular, GW191204\_17 has received little attention in previous eccentric analyses~\citep{Wang:2025yac, Zeeshan:2026pga, Malagon:2026uev}. \textit{Our work presents the first detailed Bayesian investigation of GW191204\_17, finding substantial evidence for eccentricity}. While this work was being finalized, we were made aware of an independent investigation that has also identified this event as an eccentric candidate~\cite{Unai2026}, thus further increasing overall confidence in the nature of this event.
In addition to these five events, our analyses also identify 12 additional events which show hints of orbital eccentricity in their posterior, but for whom our Bayes factors remain between -0.5 and 0.5, interpreted as inconclusive. None of these 12 have been identified as eccentric candidates in literature before, and therefore could hint at an undiscovered eccentric subpopulation.

Our work establishes these five events as compelling eccentric candidates, and underscores the growing sensitivity of eccentric IMR analyses. 
Each system also illustrates distinct challenges and opportunities for further developments in GW data analysis and waveform modeling.
In particular, GW200129 shows strong eccentric support that improved glitch mitigation may help disentangle from known data-quality issues. In contrast, GW191204\_17 stands out as a particularly compelling new candidate, with its eccentricity inference remaining consistent across different frequency bands, and robust to different prior assumptions and inclusion of spin-precession.
For GW200208\_22, extending \imresigmahm{} beyond its current mass-ratio bound of $q = 1/6$ will enable a more complete characterization of the source.
Finally, owing to their relatively high masses and inferred eccentricities, GW190620 and GW190701 serve as valuable probes of a regime where the quasicircular merger-ringdown (MR) prescription in \imresigmahm{} reaches the limits of its validity\footnote{Note that the lack of eccentricity parametrization in the MR regime remains a limitation of all currently existing eccentric IMR waveform approximants.}, rendering the inference uninformative when those parameter-space regions are excluded, and directly motivate incorporating eccentricity into the MR phase of next-generation approximants. 

The paper is organized as follows. 
Section~\ref{sec: data} discusses the events and the data selected for the study. 
Section~\ref{sec: waveform} describes the \imresigmahm{} waveform model used for the study. 
Section~\ref{sec: bayesian-pe-theory} presents an overview of Bayesian parameter estimation (PE) and hypothesis testing. Section~\ref{sec: pe-setup} discusses the Bayesian parameter inference setup used in this study.
Section~\ref{sec: results} reports the results: Section~\ref{sec: injections} discusses results from controlled synthetic injection-recovery tests, and Section~\ref{sec: gwtc} presents inference results for the catalog as a whole, identifying some potentially eccentric candidates. These are then discussed in more detail in Section~\ref{sec: special-events}, also including discussion of events with eccentric posteriors but inconclusive eccentric Bayesian evidence (Sec.~\ref{sec: inconclusive-eccentric}), as well as complementary analyses of GW200129 and GW191204\_17 with the eccentric--spin-precessing EOB waveform model \texttt{TEOBResumS-Dal\'i} (Sec.~\ref{sec:teobresums}).
Section~\ref{sec: mean-anomaly-measurement} reports on the significant effect of the choice of reference frequency on the measurement of mean anomaly (an orbital element of eccentric binaries) in eccentric analyses.
Finally, Section~\ref{sec: conclusion} concludes the paper with a summary of the results, their astrophysical implications, and possible future research directions. 
Appendices~\ref{app:event_properties_summary}--\ref{sec: catalog-figure-technical-notes} provide a tabulated summary of the full catalog, and miscellaneous technical details.

Throughout the paper, we denote the source-frame component masses by $m_1$ and $m_2$ ($m_1 \geq m_2$), mass ratio by $q \coloneq m_2/m_1 \leq 1$, total mass by $M=m_1+m_2$, and the source-frame chirp mass by $\chirpmass{} \coloneq (m_1 m_2)^{3/5}/(m_1+m_2)^{1/5}$. On the other hand, we denote the detector-frame or redshifted quantities~\citep{KrolakSchutz1987} with a ``det" superscript such as $m_1^{\rm{det}}$, $m_2^{\rm{det}}$, $M^{\rm det}$, and $\chirpmassdet$. We define $e_f$ and $l_f$ as the eccentricity and mean anomaly, respectively, measured at a detector-frame (or redshifted) orbit-averaged (2,2)-mode frequency of $f~$Hz.
We also denote the corresponding gauge-independent eccentricity values at $10$~Hz obtained using \texttt{gw\_eccentricity}~\citep{Shaikh:2023ypz, Shaikh:2025tae} by $e_{10}^{\rm gw}$.
We denote the spin angular momenta of the black holes by $\bm{S}_1$ and $\bm{S}_2$, and define their corresponding dimensionless spins as $\bm{\chi}_i \coloneq \bm{S}_i/m_i^2; \, i= \lbrace 1,2 \rbrace$. Furthermore, we define the effective spin (or effective inspiral spin) as~\citep{Ajith:2009bn, Santamaria:2010yb}
\begin{equation}
\chieff{} \coloneq \frac{m_1 \chi_1^\parallel + m_2 \chi_2^\parallel}{m_1+m_2},
\label{eq:chi_eff}
\end{equation}
and the effective precession spin as~\citep{Hannam:2013oca, Schmidt:2014iyl}
\begin{equation}
\precspin{} \coloneq \max \left( A_1 S_1^\perp, A_2 S_2^\perp \right),
\label{eq:chi_p}
\end{equation}
where $A_1 = 2+ 3q/2$ and $A_2 = 2 + 3/(2q)$, and ``$\parallel$" and ``$\perp$" superscript in the quantities denote their projected values parallel and perpendicular to the orbital angular momentum ($\bm{L}$) of the binary, respectively.

We quote the median as the central value and use the bounds of the $90\%$ credible interval to represent the uncertainties on all inferred quantities. The uncertainties on Bayes factors are an exception, as the PE pipeline computes them internally (cf. Sec.~\ref{Sec: Software}).

\section{Methodology}
\label{sec: methodology}
\subsection{GWTC Data}
\label{sec: data}
\begin{figure}
    \centering
    \includegraphics[width=\columnwidth]{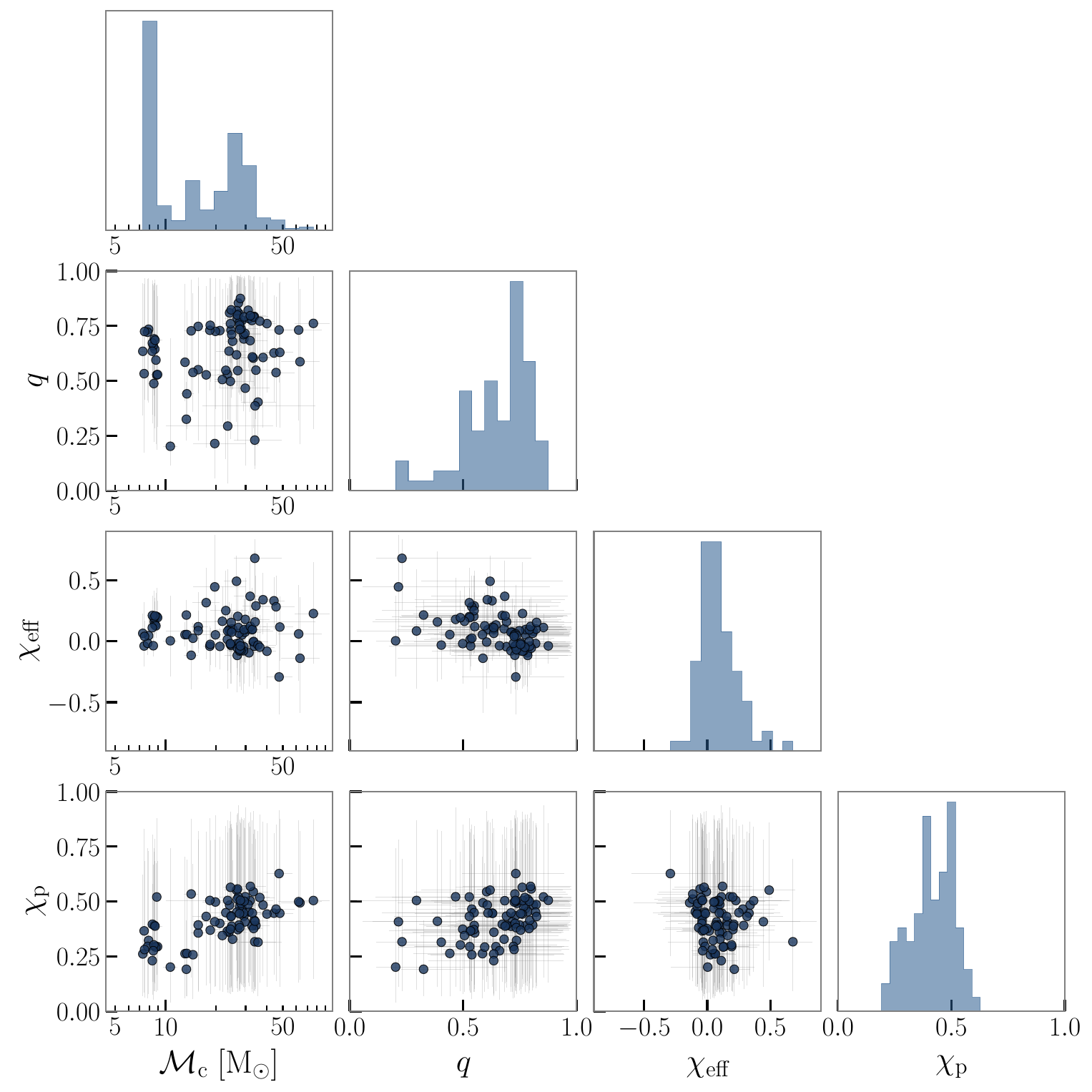}
    \caption{
     Posterior medians and $90\%$ credible intervals for the BBH events analyzed in this study 
     (cf. Figs.~\ref{fig: events-summary1} \& ~\ref{fig: events-summary2}, and Table~\ref{tab: properties}),
     extracted from the \texttt{C01:Mixed} posterior samples of the official LVK data release ~\citep{ligo_scientific_collaboration_and_virgo_2022_6477076, ligo_scientific_collaboration_and_virgo_2021_5546680}. Scatter points in the off-diagonal panels indicate the posterior medians of individual events, with error bars representing the corresponding $90\%$ credible intervals. Diagonal panels show one-dimensional histograms of the median values for source chirp mass $\chirpmass{}$, mass ratio $q$, effective spin $\chieff{}$, and effective precession spin $\precspin{}$.
    }
    \label{fig: events-summary-scatter}
\end{figure} 
We study \NumEvents{} BBH events of the 90 confident GW candidates from the third LVK GW transient catalog (GWTC-3)~\citep{LIGOScientific:2018mvr, LIGOScientific:2020ibl, LIGOScientific:2021usb, KAGRA:2021vkt, LIGOScientific:2019lzm, KAGRA:2023pio}. 
Given that our focus is on measuring orbital eccentricity and our templates do not account for tidal effects, we exclude events with neutron stars being one of the confirmed or potential
binary components, namely GW170817~\citep{LIGOScientific:2017vwq}, GW190425~\citep{LIGOScientific:2020aai}, GW200105~\citep{LIGOScientific:2021qlt}, GW200115~\citep{LIGOScientific:2021qlt}, GW190814~\citep{LIGOScientific:2020zkf}, GW190917~\citep{LIGOScientific:2021usb}, GW191219~\citep{KAGRA:2021vkt}, and GW200210~\citep{KAGRA:2021vkt}. 
Of the remaining 83 confident BBH detections, our analyses for GW190924 did not converge in reasonable wall-clock time, and so we omit it from this study. Figure~\ref{fig: events-summary-scatter} visually summarizes the distribution of the properties of these \NumEvents{} events.

The strain data for all \NumEvents{} events were obtained from the LVK public data release of GWTC-3~\citep{LIGOScientific:2018mvr, LIGOScientific:2020ibl, LIGOScientific:2021usb, KAGRA:2021vkt, LIGOScientific:2019lzm, KAGRA:2023pio}. Specifically, we used strain data sampled at 16 kHz, which was downsampled by the PE pipeline (cf. Sec.~\ref{Sec: Software}) to a lower sampling rate on a per-event basis. For the events affected by glitches (i.e., transient non-Gaussian noise artifacts)~\citep{Nuttall_2018, LIGO:2021ppb, Virgo:2022ysc, Glanzer:2022avx}, we used the corresponding de-glitched strain data from the public LVK data release~\citep{ligo_scientific_collaboration_and_virgo_2022_6477076, ligo_scientific_collaboration_and_virgo_2021_5546680}. The calibration uncertainty data for the detectors and their noise power spectral densities (PSDs) were extracted from the public PE data releases~\citep{ligo_scientific_collaboration_and_virgo_2022_6513631, ligo_scientific_collaboration_and_virgo_2023_8177023}. Additionally, the GPS times of GW events, the duration of the strain data to analyze around them, the sampling rate to which the strain data was downsampled, along with the resampling and tapering configurations used, as well as the minimum and maximum frequencies within which the data in each detector was analyzed, were also taken from the LVK PE data releases of these events~\citep{ligo_scientific_collaboration_and_virgo_2022_6477076, ligo_scientific_collaboration_and_virgo_2021_5546680}\footnote{For GW190720, we found that a portion of the data in the GPS time range $1247616519.0$-$1247616523.0$ was missing for Virgo. With a coalescence GPS time of 1247616534.7 and an analysis duration of 16 seconds, a portion of this missing data falls within the analysis duration. Therefore, we analyze this event through the two LIGO detectors only and discard Virgo data altogether.}. 

\subsection{Eccentric Waveform Model: \esigmahm{}} \label{sec: waveform} 
We briefly describe the \esigmahm{}~\citep{Paul:2024ujx, esigmapy} waveform model, the IMR variant of which is used for PE in this work. Based on the \esigma{} framework, \esigmahm{} is a time-domain eccentric, aligned-spin model with higher-order modes (HMs). \esigmahm{} has two variants: the inspiral-only version is called \inspiralesigmahm{}, whereas the full IMR version is named \imresigmahm{}. The inspiral part of the model relies on analytical results from post-Newtonian (PN) theory~\citep{Blanchet:2013haa, Hinder:2008kv, Mishra:2015bqa, Paul:2022xfy, Henry:2023tka}, and self-force~\citep{Pound:2021qin, Huerta:2016rwp, Fujita:2012cm} approaches. These are incorporated in the model in two ways. First, the evolution of orbital variables such as eccentricity $e$, PN parameter $x=\langle M \Omega \rangle^{2/3}$,\footnote{Here, $\Omega$ is the GW half-frequency of the binary which coincides with the orbital frequency $(\omega)$ up to 3.5PN order as pointed out in Eq. 8 of Ref.~\citep{Blanchet:2023bwj}. $M$ is the total mass of the binary.} orbital phase $\phi$ and relativistic mean anomaly $l$ that describe the dynamical evolution of the binary. Second, in the form of spherical harmonic multipoles $(h^{\ell m})$ of the gravitational waveform from which the GW strain is obtained. In quasi-Keplerian representation~\citep{damour-1985,Memmesheimer:2004cv}, the relative separation of the binary $r$ can be written in terms of orbital elements as,
\begin{align}
    \label{eq:rel_sep}
    \frac{r}{M}&= \frac{1-e\,\cos u}{x} + \sum_{i=1}^{3}a_{i}x^{i-1}\,, \\
    \label{eq:mean_ano}
    l &= u -e\, \sin u + \sum_{i=2}^{3} b_{i}x^{i}\,,
\end{align}
where, $e$, $l$, $M$ are as defined earlier, $u$ is the eccentric anomaly (an angular parameter that tracks the binary's orbital position from periapsis, $u=0$, to apoapsis, $u=\pi$, and maps the elliptical orbit onto an auxiliary circumscribed circle)~\cite{goldstein2002classical}, $a_{i}$, $b_{i}$ are the PN coefficients up to 3PN~\citep{Huerta:2017kez, Chen:2020lzc, Henry:2023tka}, and index $i$ can take half-integer values. The conservative dynamics of the binary are obtained by the evolution equations of $\phi$ and $l$. In structural notation, they take the following form,
\begin{align}
\label{eq:con_dyn}
M \dot{\phi}&= x^{3/2}\bigg[\sum_{i=0}^{3}c_{i}x^{i}+\mathcal{O}\Big(x^{4 }\Big)\bigg]\,, \\
M\dot{l}&=x^{3/2}\bigg[1+\sum_{i=1}^{3}d_{i}x^{i}+\mathcal{O}\Big(x^{4}\Big)\bigg]\,,
\end{align} 
where, the PN coefficients $c_i$ and $d_i$ are given in Refs.~\citep{Hinder:2008kv, Henry:2023tka}. Further, the radiative dynamics are governed by the evolution equations of $x$ and $e$, and the structural form of these is given by
\begin{align}
   \label{eq:rad_dyn}
    M\dot{x} &= x^5\,\bigg[\sum_{i=0}^{4} y_{i}x^{i} +\mathcal{O}\Big(x^{9/2}\Big)\bigg]\,, \\
    M\dot{e}&=x^{4} \bigg[\sum_{i=0}^{3}z_{i}x^{i} + \mathcal{O}\Big(x^4\Big)\bigg] \,.
\end{align}
Here, the PN coefficients $y_{i}$ and $ z_{i}$ to 3PN order are provided in Refs.~\citep{Hinder:2008kv, Huerta:2016rwp, Henry:2023tka}.
The GW strain is obtained from spherical harmonic modes using the following relation,
\begin{align}
    h\left(t;\vec{\theta}, \iota, \phi_c\right)  = \sum_{\ell=2}^{\infty}\sum_{m=-\ell}^{+\ell}h^{\ell m}\left(t; \vec{\theta}\right) Y^{\ell m}_{-2}\Big(\Theta,\Phi\Big)\,,
    \label{eqn: GW-modes}
\end{align}
where $\vec{\theta}$ comprises the dynamical evolution as obtained above, $Y^{\ell m}_{-2}$ is the $-2$ spin-weighted spherical harmonics and the angles $\iota, \phi_c$ denote the binary's orientation with respect to the observer at a reference time. The PN accuracy of the evolution equations and spherical harmonic mode expressions are summarized in Table I of Ref.~\citep{Paul:2024ujx}.

\imresigmahm{} assumes the binary has radiated away most of its eccentricity by the time it reaches the plunge phase, and transitions from its inspiral prescription to the quasicircular numerical relativity model \texttt{NRSur7dq4}~\citep{Varma:2019csw} to capture the plunge and merger-ringdown. This naturally restricts the initial orbital eccentricity the model supports to low-moderate values. 
We defer the reader to Paul \textit{et al.}~\citep{Paul:2024ujx} for further details of the model.

\subsection{Bayesian Parameter Estimation}
\label{sec: bayesian-pe-theory}
\paragraph{Bayesian inference.}
When analyzing data from one or multiple GW observatories under a given hypothesis $\mathcal{H}_{\mathrm{a}}$, we employ Bayesian inference to characterize the source properties~\citep{Thrane:2018qnx, Christensen:2022bxb}. Given a waveform model parameterized by $\theta$, the posterior probability distribution $p(\theta|d, \mathcal{H}_{\mathrm{a}})$ conditioned on the observed strain data $d$ is given by Bayes' theorem,
\begin{equation}
    p(\theta|d,\mathcal{H}_{\mathrm{a}})=\frac{\mathcal{L}(d|\theta, \mathcal{H}_{\mathrm{a}})\pi(\theta| \mathcal{H}_{\mathrm{a}})}{\mathcal{Z}_{\mathrm{a}}}\,,
\end{equation}
where $\mathcal{L}(d|\theta, \mathcal{H}_{\mathrm{a}})$ is the \textit{likelihood}, $\pi(\theta|\mathcal{H}_{\mathrm{a}})$ is the \textit{prior} probability distribution, and $\mathcal{Z}_{\mathrm{a}}$ is the Bayesian \textit{evidence} (or marginalized likelihood),
\begin{equation}
    \mathcal{Z}_{\mathrm{a}}=\int \mathcal{L}(d|\theta, \mathcal{H}_{\mathrm{a}})\pi(\theta |\mathcal{H}_{\mathrm{a}})\, d\theta\,.
\end{equation}
Assuming stationary, Gaussian detector noise with one-sided power spectral density (PSD) $S_{k,n}(f)$ in the $k$th detector, the data take the form $d_k = n_k + h_k(\theta)$, where $h_k(\theta)$ is the predicted template strain projected onto detector $k$. Under this assumption, the network likelihood is
\begin{equation}
    \mathcal{L}(d|\theta, \mathcal{H}_{\mathrm{a}}) \propto \exp\left[-\frac{1}{2}\sum_{k}\big\langle d_k - h_k(\theta)\,\big|\, d_k - h_k(\theta)\big\rangle\right]\,,
    \label{eqn: likelihood}
\end{equation}
with the noise-weighted inner product defined as
\begin{equation}
    \langle a|b\rangle = 4\,\mathrm{Re}\int_{f_{\mathrm{low}}}^{f_{\mathrm{high}}} \frac{\tilde{a}(f)\,\tilde{b}^{*}(f)}{S_{k,n}(f)}\, df\,,
    \label{eqn: inner-product}
\end{equation}
where tildes denote Fourier transforms and $f_{\mathrm{low}}$ and $f_{\mathrm{high}}$ denote the lower and upper analysis cutoff frequencies, respectively (specified for each analysis in Sec.~\ref{sec: data}).

\paragraph{Model comparison.}
The Bayesian evidence enables quantitative comparison between two competing hypotheses, $\mathcal{H}_1$ and $\mathcal{H}_2$. Under equal prior odds, $p(\mathcal{H}_1) = p(\mathcal{H}_2)$, the posterior odds ratio $p(\mathcal{H}_1|d)/p(\mathcal{H}_2|d)$ is equal to the Bayes factor $\mathcal{Z}_1/\mathcal{Z}_2$~\citep{Thrane:2018qnx}. To test for orbital eccentricity, we therefore compare the eccentric hypothesis $\mathcal{H}_{\mathrm{E}}$ against the quasicircular hypothesis $\mathcal{H}_{\mathrm{C}}$ using the log Bayes factor~\citep{Gupte:2024jfe},
\begin{equation}
    \label{eqn: bayes-factor}
    \logbayesfactor{} = \log_{10}\mathcal{Z}_{\mathrm{E}} - \log_{10}\mathcal{Z}_{\mathrm{C}}\,,
\end{equation}
which we report throughout this work.
In addition, for events showing initial support for eccentricity, we evaluate the maximum log-likelihood difference between the eccentric and quasicircular models, 
\begin{equation}
    \label{eqn: likelihood-difference}
    \Delta \log_{10}\mathcal{L}_{\max} \equiv \log_{10}\mathcal{L}_{\max}^{\mathrm{E}} - \log_{10}\mathcal{L}_{\max}^{\mathrm{C}}.    
\end{equation}
Unlike $\logbayesfactor{}$, $\Delta \log_{10}\mathcal{L}_{\max}$ is independent of the prior weighting, provided the prior choices leave the parameter-space support unchanged\footnote{Different prior densities can still lead to different sampling efficiencies and different exploration of multimodal likelihood surfaces.}. It therefore provides a direct diagnostic of the peak goodness-of-fit improvement, allowing us to separate genuine likelihood gains from Occam-factor penalties across different prior choices.

\paragraph{Significance of Bayes factors.}
To interpret $\logbayesfactor{}$, we follow the Jeffreys scale~\citep{Jeffreys:1939xee}, where $\log_{10}\mathcal{B} \ge 0.5$ marks the onset of ``substantial'' support for the alternative hypothesis ($\mathcal{H}_{\mathrm{E}}$) over the null hypothesis ($\mathcal{H}_{\mathrm{C}}$). Here, we use $\logbayesfactor{} = 0.5$ strictly as an initial threshold to select candidates for detailed follow-up, rather than as a standalone criterion for claiming orbital eccentricity. A formal frequentist interpretation of the observed $\logbayesfactor{}$ requires measuring the background distribution of Bayes factors from quasicircular injections into representative real detector noise, while also accounting for the trials factor across the analyzed catalog. Because such large-scale background injection studies are computationally expensive and beyond the scope of this work, we instead evaluate the candidates with $\logbayesfactor{} \gtrsim 0.5$ using prior-sensitivity tests, single- and multi-detector analyses, glitch-sensitivity checks, and the Eccentricity Evolution Consistency Test (EECT) described below.

\subsection{Parameter Estimation setup}
\label{sec: pe-setup}
\subsubsection{Software and settings}\label{Sec: Software}
The analyses were done using \texttt{bilby-2.2.2.1}~\citep{bilby_paper} and \texttt{bilby\_pipe-1.4.0}~\citep{bilby_pipe_paper}.  
We use the nested sampler \texttt{dynesty}~\citep{2020MNRAS.493.3132S} with the $\texttt{acceptance-walk}$ sampling scheme with $\texttt{naccept}=60$. Unless stated otherwise, we perform $6$ independent runs for every event with $512$ live points each. These choices ensured more than $\sim10,000$ total posterior samples for most of the analyses. The analyses were performed with distance and time marginalization~\citep{bilby_paper, bilby_pipe_paper}. 
We use the \imresigmahm{} waveform model (cf. Sec.~\ref{sec: waveform}) for template waveforms. Unless stated otherwise, we include $(\ell, |m|) = \{(2, 2), (2, 1), (3, 3), (3, 2), (4, 4), (4, 3)\}$ spherical harmonic GW modes (cf. Eq.~\eqref{eqn: GW-modes}) in the template waveforms. 
The templates were initialized from an orbit-averaged (2,2)-mode frequency of $10~$Hz in order to capture the frequency content of the $(4, 4)$-mode from the analysis frequency of $f_{\rm{low}}=20~$Hz.

\subsubsection{Priors}
\label{sec: priors}
\begin{table}
\caption{Prior distributions adopted on the binary parameters in this paper. Prior names refer to
the corresponding \texttt{bilby}~\citep{bilby_paper, bilby_pipe_paper} classes. 
}
\label{tab: prior-names}
\begin{ruledtabular}
\begin{tabular}{@{}lll@{}}
\multicolumn{2}{@{}l}{Parameter}     & Prior \\
\hline
\wrapcell{Detector-frame chirp\\mass} & $\chirpmassdet{}$ & \texttt{\wrapcell{UniformInComponentsChirp\\Mass}} \\
Mass ratio           & $q$             & \texttt{\wrapcell{UniformInComponentsMass\\Ratio}} \\
Primary $z$-spin     & $\chi_{1z}$     & \texttt{Uniform} or \texttt{AlignedSpin} \\
Secondary $z$-spin   & $\chi_{2z}$     & \texttt{Uniform} or \texttt{AlignedSpin} \\
Eccentricity         & $e_{10}$             & \texttt{Uniform} or \texttt{LogUniform} \\
Mean anomaly         & $l_{10}$             & \texttt{Uniform} \\
Luminosity distance  & $d_{\rm L}$           & \texttt{UniformSourceFrame} \\
\wrapcell{Inclination angle w.r.t.\\total angular momentum} & $\theta_{JN}$ & \texttt{Sine} \\
Polarization angle   & $\psi$          & \texttt{Uniform} \\
Coalescence phase    & $\phi_c$        & \texttt{Uniform} \\
Coalescence time     & $t_c$           & \texttt{Uniform} \\
Azimuth              & --             & \texttt{Uniform} \\
Zenith               & --             & \texttt{Sine} \\
\end{tabular}
\end{ruledtabular}
\end{table}
We choose prior distributions on the detector-frame chirp mass ($\chirpmassdet{})$ and mass ratio ($q$) such that it ensures a uniform distribution in the detector-frame component masses $m_1^{\rm{det}}$ and $m_2^{\rm{det}}$ individually. As \imresigmahm{} uses \nrsur{} as its merger-ringdown piece (cf. Sec. \ref{sec: waveform}), which supports waveforms for BBHs with mass ratios $q \geq 1/6$~\citep{Varma:2019csw}, we restrict our analyses to $q \in [1/6, 1]$. Unless stated otherwise, we use uniform priors for the $z$-component of the spins $\chi_{1_z}$ and $\chi_{2_z}$ (i.e., the component along the orbital angular momentum of the binary) in the range $[-0.99, 0.99]$. However, for some analyses, we also place priors on $\chi_{1_z}$ and $\chi_{2_z}$ corresponding to the $z$-projection of isotropically distributed spin vectors with magnitudes uniform in $[0, 0.99]$. We will refer to this latter prior as the ``isotropic spin prior".

We use uniform priors on eccentricity ($e_{10}$) and mean anomaly ($l_{10}$), which are measured at a reference detector-frame orbit-averaged (2,2)-mode frequency of $10~$Hz. For selected analyses indicated in the paper, we adopt log-uniform priors on eccentricity. For the remaining parameters, we use the standard priors used by the LVK Collaboration (e.g., \cite{KAGRA:2021vkt}). That is, we adopt priors in luminosity distance ($d_{\rm L}$) corresponding to a uniform merger rate in comoving volume and
time, assuming the cosmology model of~\cite{Planck:2015fie}, isotropic in sky location and binary orientation, and uniform in merger time, coalescence phase, and polarization angle. All these priors, as they are named in \bilby{}, are listed in Table~\ref{tab: prior-names}.

The prior ranges for the chirp mass and luminosity distance were selected for each event separately, ensuring they are wide enough to span the region of parameter space where the posterior distribution has support, but compact enough to ensure reasonable analysis times. Similarly, while the prior range for eccentricity is chosen as $e_{10} \in [0, 0.45]$ for most of the events, we adjust the upper limit of the eccentricity prior for a few events to prevent posterior distributions from railing against the prior boundary. 
The chosen prior ranges for chirp mass, luminosity distance, and eccentricity for the analyzed events can be seen in Figures~\ref{fig: events-summary1} and~\ref{fig: events-summary2}.
%

\section{Results}
\label{sec: results}
\subsection{Synthetic Signals}
\label{sec: injections}
\begin{table}
    \caption{Parameters of the synthetic eccentric--spinning \imresigmahm{} injection.}
    \label{tab: injection-parameters}
    \begin{ruledtabular}
    \begin{tabular}{@{}lll@{}}
    \multicolumn{2}{@{}l}{Parameter}             & Injected value \\
    \hline
    Detector-frame primary mass               & $m_1^{\rm{det}}$        & $45\,\mathrm{M}_\odot$ \\
    Detector-frame secondary mass               & $m_2^{\rm{det}}$        & $30\,\mathrm{M}_\odot$ \\
    Primary $z$-spin         & $\chi_{\rm 1z}$            & $0.20$ \\
    Secondary $z$-spin       & $\chi_{\rm 2z}$            & $0.40$ \\
    Eccentricity at 10\,Hz   & $e_{10}$               & $0.10$ \\
    Mean anomaly at 10\,Hz   & $l_{10}$               & $0.80\,\mathrm{rad}$ \\
    Luminosity distance      & $d_{\rm L}$                  & $1.2\,\mathrm{Gpc}$ \\
    Inclination angle      & $\theta_{\rm JN}$                  & $2.7\,\mathrm{rad}$ \\
    Polarization angle      & $\psi$                  & $1.4\,\mathrm{rad}$ \\
    Phase at coalescence     & $\phi_{\rm c}$                  & $3.3\,\mathrm{rad}$ \\
    GPS time of coalescence      & $t_{\rm c}$                  & $1126259462.4\,\mathrm{s}$ \\
    Right ascension          & $\alpha$ & $2.0\,\mathrm{rad}$ \\
    Declination          & $\delta$ & $-1.2\,\mathrm{rad}$ \\
    \end{tabular}
    \end{ruledtabular}
\end{table}
\begin{figure*}
    \centering
    \includegraphics[width=\textwidth]{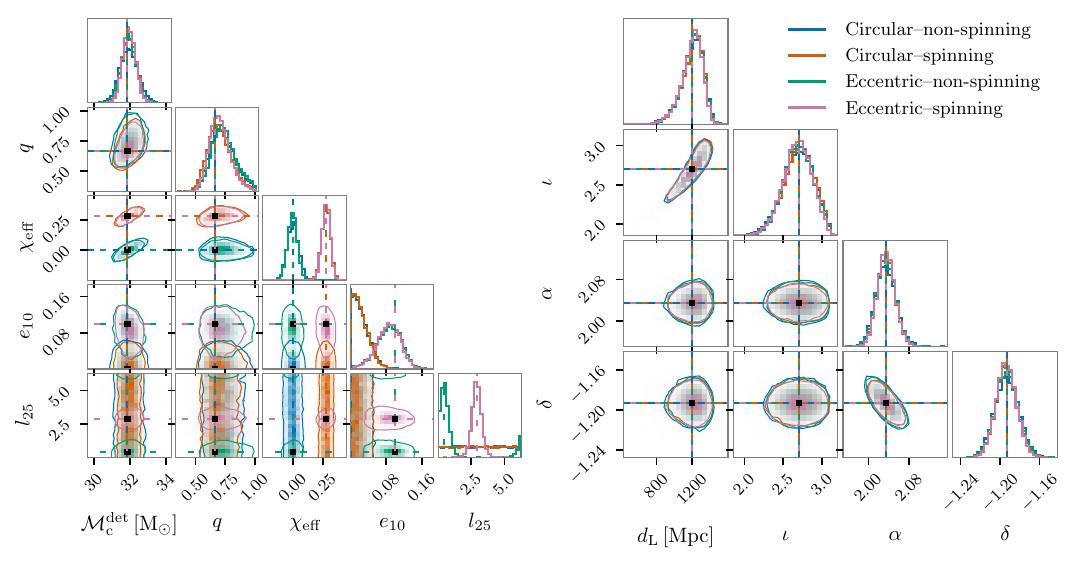}
    \caption{Posterior distributions obtained for quasicircular--nonspinning, quasicircular--spinning, eccentric--nonspinning, and eccentric--spinning zero-noise \imresigmahm{} injections. 
    The \textit{left panel} shows the intrinsic binary parameters detector-frame chirp mass ($\chirpmassdet{}$), mass ratio ($q$), effective spin ($\chieff{}$), and eccentricity ($e_{10}$) measured at a reference frequency of $10~$Hz. The mean anomaly ($l_{25}$), however, is shown at $25~\rm Hz$, where it is significantly better constrained for the eccentric injections than at $10~\rm Hz$ (cf. Sec.~\ref{sec: mean-anomaly-measurement}). For the quasicircular injections, the mean anomaly remains unconstrained at all frequencies.
    The \textit{right panel} shows the extrinsic binary parameters luminosity distance ($d_{\rm L}$), inclination angle ($\iota$), right ascension ($\alpha$), and declination ($\delta$). The \textit{contours} indicate the 90\% credible regions, while the \textit{dashed lines} indicate the injected values of the parameters (cf. Table~\ref{tab: injection-parameters}). All the injected values lie within the 90\% credible regions, signifying a successful recovery.
    }
    \label{fig: injections}
\end{figure*}

To illustrate the use of \imresigmahm{} for PE of GW signals, we start with a few controlled synthetic injection-recovery analyses. We inject a quasicircular--nonspinning, a quasicircular--spinning, an eccentric--nonspinning, and an eccentric--spinning synthetic signal in zero-noise data corresponding to a network of the Hanford, Livingston, and Virgo GW detectors. We use their projected O4 sensitivities~\citep{KAGRA:2013rdx, LIGO-T2000012}, and recover the source parameters for these synthetic signals using eccentric--spinning \imresigmahm{} templates.
The injected parameters for the eccentric--spinning \imresigmahm{} injection are listed in Table~\ref{tab: injection-parameters}, while the spins, eccentricity, and mean anomaly were set to zero, as appropriate, for the nonspinning and/or quasicircular injections. The resulting matched-filter network SNRs of injections are $34$ and $31$ for the eccentric and quasicircular injections, respectively.

The left panel of Figure~\ref{fig: injections} shows the posterior distributions for the five intrinsic binary parameters $\{\chirpmassdet{}, q, \chieff{}, e_{10}, l_{25} \}$ recovered for these four injections, along with their corresponding true values. We show the mean anomaly $l_{25}$ measured at $25$ Hz rather than $l_{10}$ measured at 10 Hz, since it remains completely unconstrained at $10$~Hz, but is significantly better constrained at $25$ Hz for the two eccentric injections (cf. Sec.~\ref{sec: mean-anomaly-measurement}). For the quasicircular injections, the mean anomaly remains unconstrained at all frequencies.
The right panel shows the posterior distributions of the extrinsic binary parameters: luminosity distance ($d_{\rm L}$), inclination angle ($\iota$), right ascension ($\alpha$), and declination ($\delta$). Solid contours indicate the 90\% credible regions, while dashed lines indicate the injected values of the parameters. 
Across all four injections, every injected parameter lies within the 90\% credible region of its recovered posterior, confirming unbiased parameter recovery with \imresigmahm{}. 

\subsection{Real Event Analysis from GWTC-3}
\label{sec: gwtc}
\begin{figure*}
    \centering
    \includegraphics[width=\textwidth]{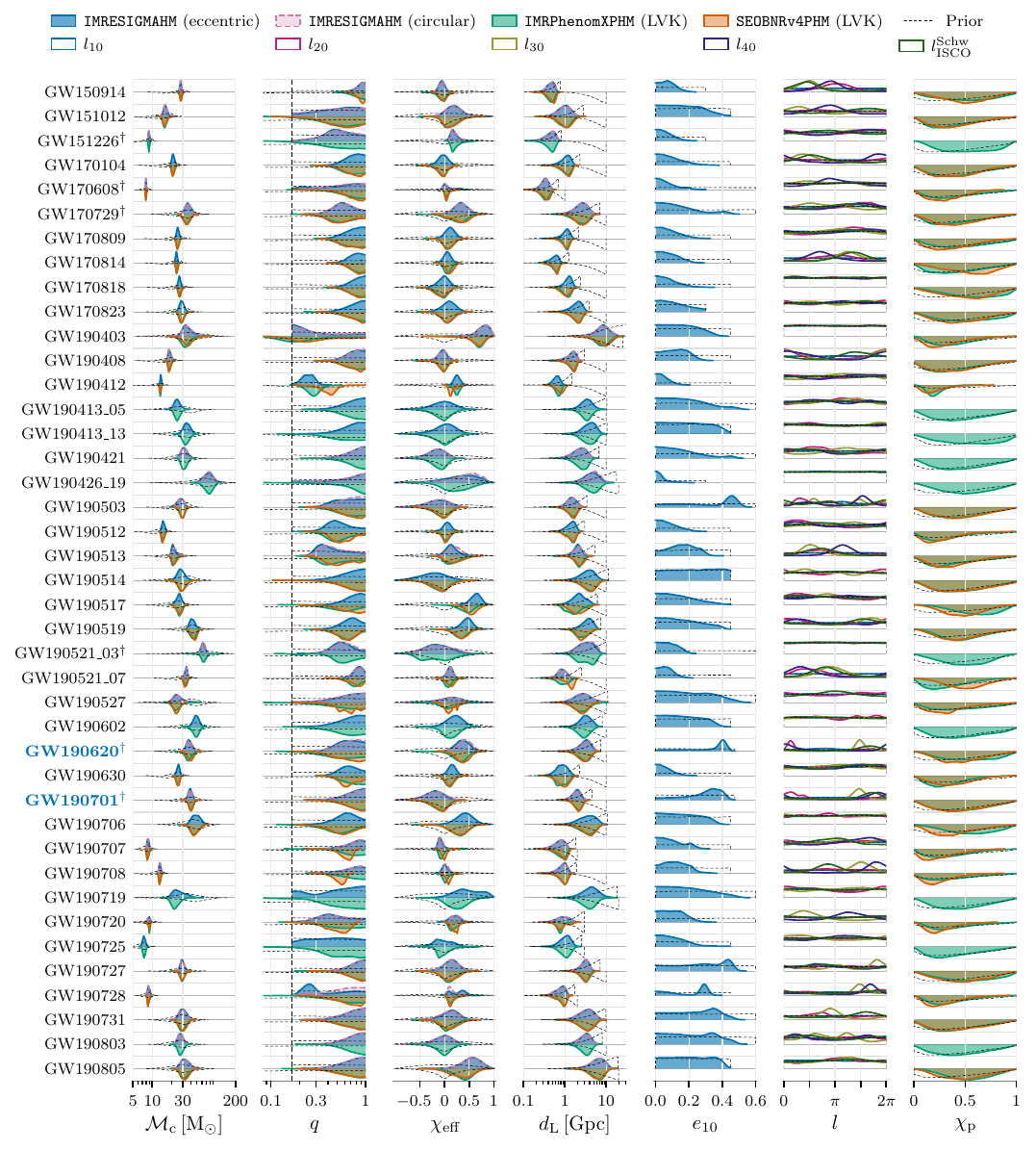}
    \caption{Results from the analysis of \NumEvents{} BBH events from GWTC-3 using the eccentric aligned-spin IMR waveform model \imresigmahm{} (\textit{upright distributions}), compared with the public quasicircular LVK results (\textit{inverted distributions}).
    We show the posterior distributions of the source-frame chirp mass ($\chirpmass{}$), mass-ratio ($q$), effective spin ($\chieff{}$), and luminosity distance ($d_{\rm L}$) obtained from the \imresigmahm{} analyses (\textit{blue distributions}) and from the public, cosmologically reweighted LVK results~\citep{ligo_scientific_collaboration_and_virgo_2022_6477076, ligo_scientific_collaboration_and_virgo_2021_5546680} with the quasicircular, spin-precessing models \imrphenomxphm{}~\citep{Pratten:2020ceb} (\textit{green distributions}) and \seobnrvfourphm{}~\citep{Ossokine:2020kjp} (\textit{orange distributions}; their results are not available for a few events).   
    We also show the eccentricity ($e_{10}$) at $10~$Hz from the \imresigmahm{} analyses, and the effective precession spin ($\precspin{}$) from the LVK analyses. 
    The mean anomaly ($l$) column shows $l_{10}$ at $10~$Hz, together with $l_{20}, l_{30}, l_{40}$ and $l_{\rm ISCO}^{\rm Schw}$ (\textit{colored curves}), obtained by evolving each posterior sample to $20, 30$ and $40~$Hz, and to the Schwarzschild ISCO frequency ($f = 1/(6 \sqrt{6} \, \pi \, M^{\rm det})$), respectively. The mean anomaly is constrained better at higher frequencies, by an amount that varies between events    (cf. Sec.~\ref{sec: mean-anomaly-measurement}). 
    Abbreviated event names are used throughout; see Table~\ref{tab: properties} in Appendix~\ref{app:event_properties_summary} for full LVK designations.
    \textit{(Continued on next page.)}
}
    \label{fig: events-summary1}
\end{figure*}             
\begin{figure*}
    \centering
    \includegraphics[width=\textwidth]{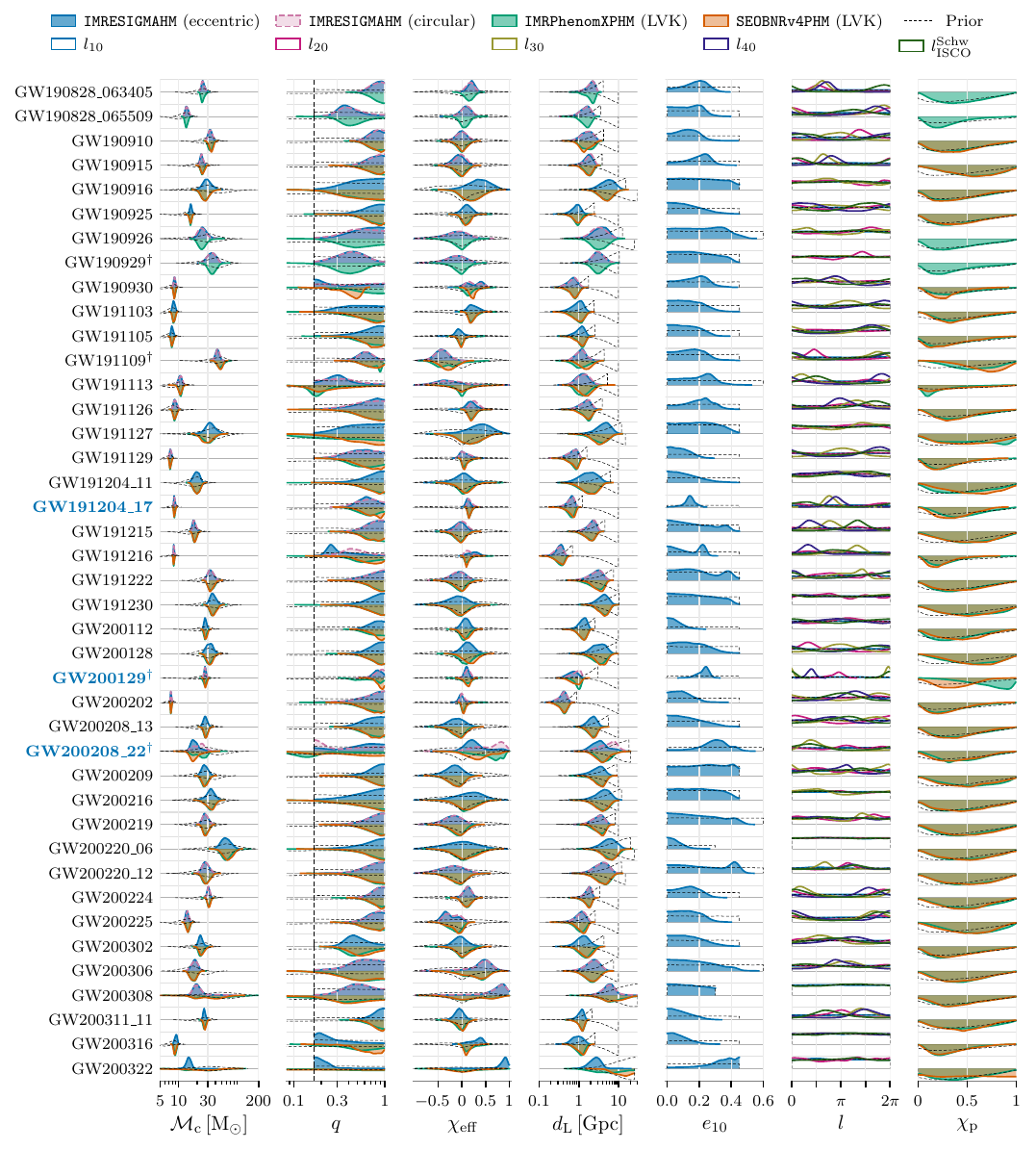}
    \caption{(\textit{Continued.})
    For a subset of these events whose posteriors hint at eccentricity, we also performed quasicircular \imresigmahm{} analyses (\textit{pink distributions with dashed outline}), which are later used to compute Bayes factors ($\bayesfactor{}$) to quantify how much better an eccentric--aligned-spin binary explains the data than a quasicircular--aligned-spin one (cf. Eq.~\eqref{eqn: bayes-factor} and Fig.~\ref{fig: bayes-factors}). The events in which we find evidence for eccentricity ($\logbayesfactor{} \geq 0.5$) are indicated in \textit{blue boldface} font. Events claimed to be eccentric in earlier analyses~\citep{Wu:2020zwr, Romero-Shaw:2021ual, Romero-Shaw:2022xko, Romero-Shaw:2020thy, Gayathri:2020coq, Gamba:2021gap, Gupte:2024jfe, Planas:2025jny, Romero-Shaw:2025vbc, McMillin:2025hof, Zeeshan:2026pga, Malagon:2026uev, Lange:2026eqx, Pompili:2026yxq, McMillin:2026qiq} are marked with a \textit{dagger} ($^\dagger$). 
    The \textit{dashed black curves} show the priors of \imresigmahm{} and the LVK \imrphenomxphm{} analyses, and the \textit{vertical dashed black line} marks the mass-ratio limit $q = 1/6$ of \imresigmahm{}.
    Note that the \imresigmahm{} analyses shown here use a uniform prior on z-components of the spins, whereas the LVK analyses place an isotropic spin prior on the full spin vectors. Additional technical details on these figures are given in Appendix~\ref{sec: catalog-figure-technical-notes}.}
    \label{fig: events-summary2}
\end{figure*}             
\begin{figure*}
    \centering
    \includegraphics[width=\textwidth]{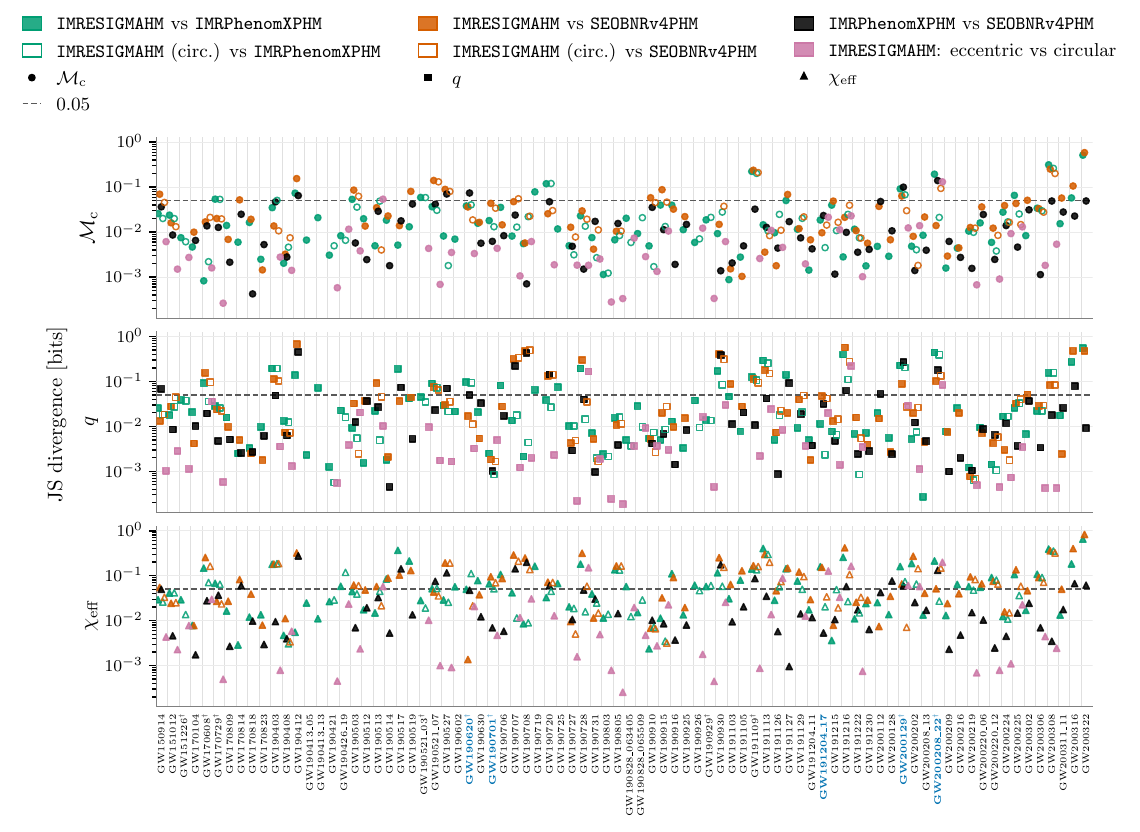}
    \caption{
    Jensen-Shannon (JS) divergences between the one-dimensional marginal posterior distributions of the source-frame chirp mass ($\chirpmass{}$; \textit{top panel}, \textit{circle markers}), mass ratio ($q$; \textit{middle panel}, \textit{square markers}), and effective spin ($\chieff{}$; \textit{bottom panel}, \textit{triangle markers}) for the \NumEvents{} events analyzed in this study for different pairs of analyses.
    \textit{Filled green (orange)} markers compare the eccentric \imresigmahm{} posteriors with the LVK \imrphenomxphm{} (\seobnrvfourphm{}) posteriors, and the corresponding \textit{hollow markers} compare the quasicircular \imresigmahm{} posteriors with them.
    \textit{Black markers} compare the two LVK analyses with each other, while pink markers compare the eccentric and quasicircular \imresigmahm{} analyses.
    Comparisons involving \seobnrvfourphm{} or the quasicircular \imresigmahm{} analyses are shown only for the events for which these results are available.
    The \textit{dashed horizontal line} marks $0.05$ bits, which we adopt as an indicative threshold for noticeable differences.
    Event name formatting is similar to Figures~\ref{fig: events-summary1} and~\ref{fig: events-summary2}.
    }
    \label{fig: js-divergence}
\end{figure*}
We analyze here nearly all (\NumEvents{}) of the confidently detected BBH events from GWTC-3~\citep{LIGOScientific:2018mvr, LIGOScientific:2020ibl, LIGOScientific:2021usb, KAGRA:2021vkt, LIGOScientific:2019lzm, KAGRA:2023pio} using \imresigmahm{}, details of which are presented in Sec.~\ref{sec: data}.
Figures~\ref{fig: events-summary1} and ~\ref{fig: events-summary2} summarize our results, comparing~\imresigmahm{} analyses (upright distributions) with the public LVK results (inverted distributions) for these events. 
We show the posterior distributions of the $\{\chirpmassdet{}, q, \chieff{}, d_{\rm L} \}$ obtained from \imresigmahm{} (blue distributions), and from the public, cosmologically reweighted LVK results~\citep{ligo_scientific_collaboration_and_virgo_2022_6477076, ligo_scientific_collaboration_and_virgo_2021_5546680} with the quasicircular, precessing-spin waveform models \imrphenomxphm{}~\citep{Pratten:2020ceb} (green distributions) and \seobnrvfourphm{}~\citep{Ossokine:2020kjp} (orange distributions). 
We also show the eccentricity ($e_{10}$) at $10~$Hz from the \imresigmahm{} analyses, and the effective precession spin ($\precspin{}$) from the LVK analyses. 
The mean anomaly ($l$) column shows $l_{10}$ at $10~$Hz, together with $l_{20}, l_{30}, l_{40}$ and $l_{\rm ISCO}^{\rm Schw}$ (colored curves), obtained by evolving each posterior sample to $20, 30$ and $40~$Hz, and to the Schwarzschild ISCO frequency $\left( f = 1/\left(6 \sqrt{6} \, \pi \, M^{\rm det} \right) \right)$, respectively. The mean anomaly remains largely unconstrained at $10$~Hz for all the events, but is constrained significantly better at higher frequencies, by an amount that varies between events; we discuss this further in Section~\ref{sec: mean-anomaly-measurement}.

\begin{figure*}
    \centering
    \includegraphics[width=\textwidth]{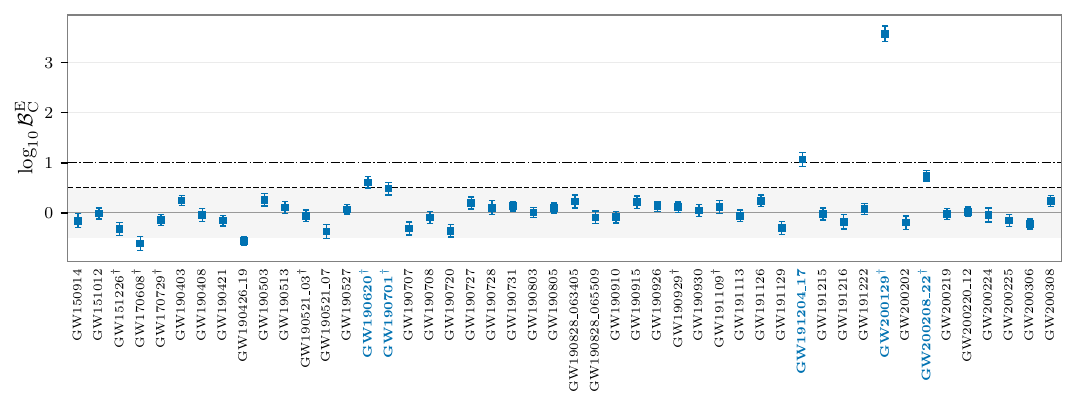}
    \caption{Eccentric aligned-spin to quasicircular aligned-spin log Bayes factors $(\logbayesfactor{})$ (cf. Eq.~\eqref{eqn: bayes-factor}) obtained from the eccentric and quasicircular \imresigmahm{} analyses.
    The quasicircular \imresigmahm{} analyses used to compute these Bayes factors were performed for a subset of events which hinted at eccentricity in their posteriors (cf. Figs.~\ref{fig: events-summary1} and~\ref{fig: events-summary2}).
    The \textit{dashed} and \textit{dash-dotted horizontal lines} correspond to log Bayes factors of 0.5 and 1.0, respectively. GW200129 and GW191204\_17 have $\logbayesfactor{} \geq 1$, indicating decisive and strong evidence for eccentricity, respectively, while GW200208\_22 and GW190620 have $0.5 \leq \logbayesfactor{} < 1$, indicating substantial evidence~\citep{Jeffreys:1939xee}, with GW190701 lying at the threshold.
    These events are set in \textit{blue boldface font}, and the events previously found to be eccentric~\citep{Wu:2020zwr, Romero-Shaw:2021ual, Romero-Shaw:2022xko, Romero-Shaw:2020thy, Gayathri:2020coq, Gamba:2021gap, Gupte:2024jfe, Planas:2025jny, Romero-Shaw:2025vbc, McMillin:2025hof, Zeeshan:2026pga, Malagon:2026uev, Lange:2026eqx, Pompili:2026yxq, McMillin:2026qiq} are marked with a \textit{dagger} ($^\dagger$).
    The light gray band denotes the region of $\logbayesfactor{} \in [-0.5, 0.5]$. Events falling in this region do not show support for either the eccentric or the quasicircular hypothesis.  
    }
    \label{fig: bayes-factors}
\end{figure*}

For a subset of these events that hinted at eccentricity in their posteriors, as well as notable events with dedicated studies in the literature (such as GW150914, GW190521\_03, etc.), we also performed quasicircular \imresigmahm{} analyses (pink distributions with dashed outline), in which the eccentricity and mean anomaly of the model are fixed to zero. 
These are used below to compute Bayes factors ($\bayesfactor{}$; cf. Eq.~\eqref{eqn: bayes-factor} and Fig.~\ref{fig: bayes-factors}), which quantify the relative support in the data for an eccentric--aligned-spin BBH model over its quasicircular counterpart. 
The events for which we find substantial evidence for eccentricity (having $\logbayesfactor{} \geq 0.5$) are marked in blue boldface font. Additionally, we indicate the events which have been claimed to be eccentric in previous analyses~\citep{Wu:2020zwr, Romero-Shaw:2021ual, Romero-Shaw:2022xko, Romero-Shaw:2020thy, Gayathri:2020coq, Gamba:2021gap, Gupte:2024jfe, Planas:2025jny, Romero-Shaw:2025vbc, McMillin:2025hof, Zeeshan:2026pga, Malagon:2026uev, Lange:2026eqx, Pompili:2026yxq, McMillin:2026qiq} with a dagger ($^\dagger$).
Finally, we also show the prior distributions (dashed black curves) used for the \imresigmahm{}\footnote{The eccentric and quasicircular \imresigmahm{} analyses use the same priors on the non-eccentric binary parameters.} and the LVK \imrphenomxphm{} analyses, with the vertical dashed black line marking the $q = 1/6$ mass-ratio limit of \imresigmahm{}. 
We also note that the two sets of analyses adopt different priors on spins: the \imresigmahm{} analyses use a uniform prior on the $z$-components of the dimensionless spins, whereas the LVK analyses place an isotropic prior on the full spin vectors.

\paragraph{Overall consistency:}
The eccentric \imresigmahm{} results remain broadly consistent with the quasicircular LVK results, as well as the quasicircular \imresigmahm{} results, for the majority of events.
We quantify this further through Figure~\ref{fig: js-divergence}, which shows the Jensen-Shannon (JS) divergences~\citep{61115} between the one-dimensional marginal posteriors of $\chirpmass{}$, $q$, and $\chieff{}$ for different pairs of analyses. We adopt $0.05$ bits as the threshold for noticeable differences, chosen through a visual inspection of the posteriors~\cite{LIGOScientific:2018mvr}. 
We note that the chirp mass posteriors remain the most consistent, followed by the mass ratio and effective spin. 
This is expected, as chirp mass is the most well-measured parameter in GW analyses, followed by mass ratio and effective spin, which affect the waveform at higher post-Newtonian orders~\citep{Blanchet:2013haa, Cutler:1994ys, Poisson:1995ef}.
We also find that \textit{most of the events with a divergence above 0.05 bits also exhibit it between the two LVK results (black filled markers) in at least one of the parameters, potentially indicating waveform systematics at play.}

We also compare the eccentric and quasicircular \imresigmahm{} analyses (pink markers), finding good agreement across the catalog. Moreover, the quasicircular \imresigmahm{} posteriors differ from the LVK ones by about as much as the eccentric ones do (open vs. filled markers). The close agreement between the eccentric and quasicircular \imresigmahm{} posteriors indicates that, {\it for most events, allowing for orbital eccentricity neither introduces systematic biases in the inferred source properties nor leads to a substantial increase in their statistical uncertainties.}

\begin{figure*}
    \centering
    \includegraphics[width=\textwidth]{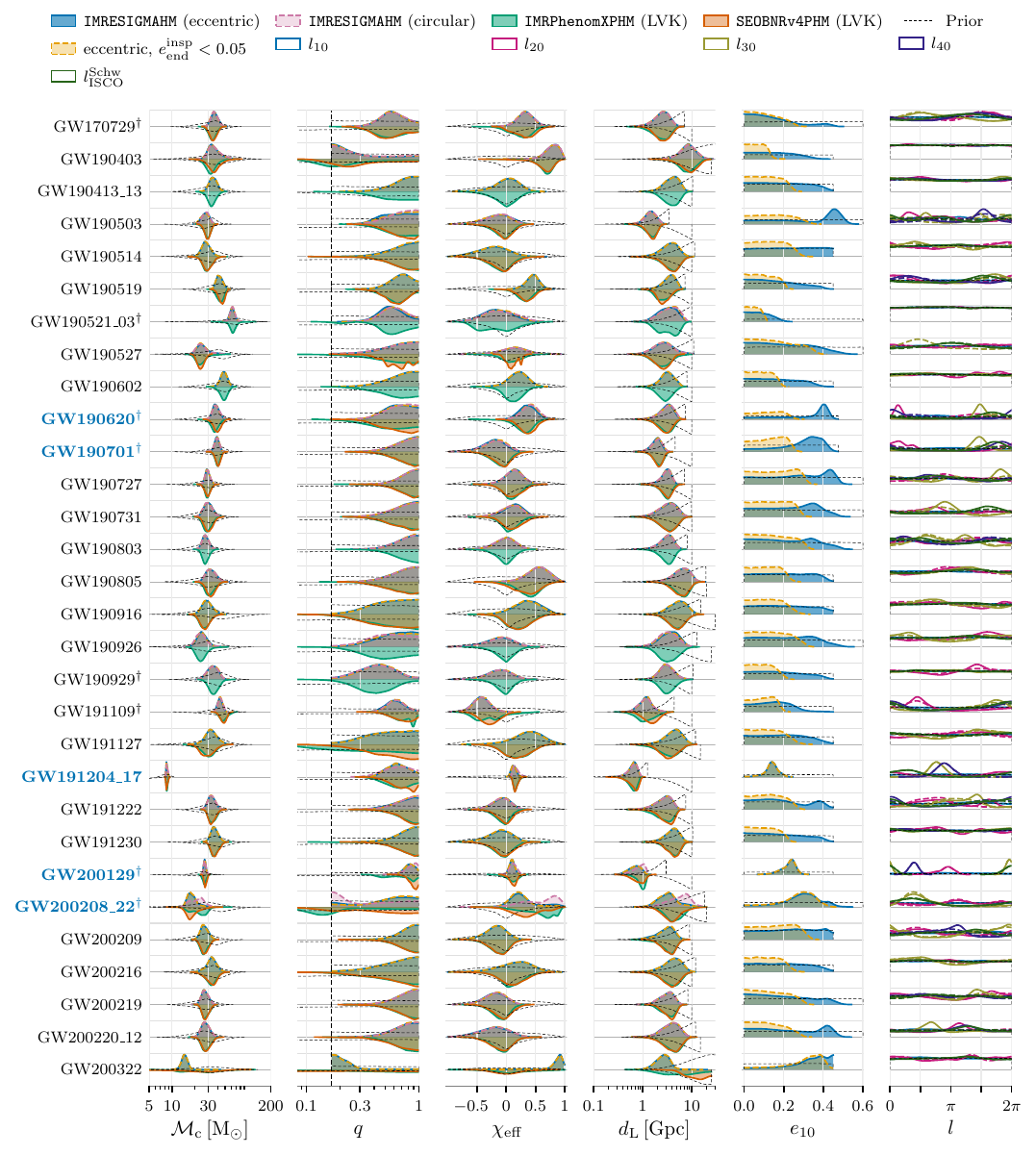}
    \caption{Figures similar to Figures~\ref{fig: events-summary1} and~\ref{fig: events-summary2}, additionally showing eccentric \imresigmahm{} posteriors with high ending-inspiral eccentricity sample points removed (\textit{light orange distributions with dashed outlines}). 
    Only the samples for which the eccentricity at the end of the inspiral ($e_{\rm end}^{\rm insp}$) in \imresigmahm{} remains below 0.05 are kept to justify a quasicircular plunge-merger-ringdown thereafter (cf. Sec.~\ref{sec: waveform}).  
    The resulting mean anomaly posteriors at different frequencies are also shown with their corresponding dashed curves.
    The results are shown for the subset of events that show significant differences in their eccentricity posteriors. We additionally include the five significant eccentric candidates found in this study (\textit{blue boldface events}). 
    Of these eccentric candidates, GW200129 and GW191204\_17 retain all their samples, while GW200208\_22 retains 82.9\% (18892 samples) of them. GW190620 and GW190701, however, retain only 26.5\% (7095 samples), and 26.1\% (5566 samples) of their samples, respectively, with their eccentricity posteriors no longer exhibiting considerable support for non-zero eccentricity.}
    \label{fig: events-summary-ecc-trunc}
\end{figure*}

\paragraph{Cases with differences:}
Next, we consider the cases showing differences between the analyses. 
We first discuss the events for which \imresigmahm{} analyses rail against its $q=1/6$ mass ratio limit (cf. Fig.~\ref{fig: events-summary1} and Fig.~\ref{fig: events-summary2}), potentially biasing their inference and leading to appreciable deviations from the LVK results.
These include GW190403, GW190719, GW190725, GW190930, GW191113, GW200208\_22, GW200316 and GW200322. Out of these 8 events, GW190403, GW190719, GW191113, and GW200208\_22 are low-SNR events ($\text{SNR}\simeq8$).
GW200316 and GW200322 were also reported with very low SNRs ($\simeq 5$) in the LVK analyses, exhibiting significantly multimodal posteriors that are potentially sensitive to prior choices~\citep{KAGRA:2021vkt}; their \imresigmahm{} analyses likewise rail against the upper eccentricity prior boundary\footnote{GW190514, GW190916, and GW200209 also rail in eccentricity, and attempts to run analyses with higher eccentricity prior ranges failed due to waveform generation failures. However, as shown later in Figure~\ref{fig: events-summary-ecc-trunc}, their posteriors smoothly taper away upon removing sample points corresponding to high residual eccentricity at the end of inspiral in \imresigmahm{} waveforms, where its transition to a quasicircular plunge-merger-ringdown thereafter is unjustified.}.
For these events, \imresigmahm{} infers near-maximal effective spins with chirp mass posteriors that are much narrower than the broad, multimodal LVK posteriors, resulting in the largest JS divergences against the LVK results ($\gtrsim 0.2$ bits for $\chirpmass{}$ and $\chieff{}$).

The adoption of different spin priors may also lead to differences between \imresigmahm{} and LVK results. Compared to an isotropic prior on the spin vectors used by the LVK analyses, which concentrates the prior on $\chieff{}$ around zero, a uniform prior on the $z$-components of the spins used by our \imresigmahm{} analyses places substantially more weight at large $|\chieff{}|$ (cf. Fig.~\ref{fig: events-summary1} and~\ref{fig: events-summary2}).
The fact that $\chieff{}$ exhibits the highest JS divergences among the three parameters considered supports this interpretation.
When the data are only weakly informative, the \imresigmahm{} posteriors on $\chieff{}$ are broader and extend to larger $|\chieff{}|$ (e.g., GW170608, GW190426\_19, GW190517, GW190519, GW190706, GW190805, GW190916, GW191127, GW200216, and GW200225), which can in turn affect the inferred mass ratio and chirp mass through the well-known degeneracies between the masses and spins~\citep{Cutler:1994ys, Poisson:1995ef, Baird:2012cu, Farr:2015lna}.

A handful of events also show noticeable differences between the eccentric and quasicircular \imresigmahm{} posteriors, most prominently in GW190513, GW190728, GW191216, and GW200208\_22. 
Of these, GW190728 ($M \simeq 20\,\mathrm{M}_\odot$) and GW191216 ($M \simeq 24\,\mathrm{M}_\odot$) are low-mass systems whose signals spend many cycles in band, and both yield bimodal eccentricity posteriors. In addition to a primary mode consistent with the quasicircular \imresigmahm{} and LVK results, a secondary mode appears at $e_{10} \simeq 0.28$ for GW190728 and at $e_{10} \simeq 0.22$ for GW191216, accompanied by support at lower mass ratios. GW190728 also develops a bimodal posterior for $\chieff{}$, while it remains unimodal but shifted to a higher value for GW191216. The chirp-mass posteriors, however, remain unimodal for both events.
These secondary modes are absent from the quasicircular analyses and reflect the correlations between eccentricity, mass ratio, and spins in the inspiral phasing~\citep{OShea:2021faf, Romero-Shaw:2021ual, Favata:2021vhw}.
Similarly, GW190513 exhibits support for a non-zero mode in its eccentricity posterior, shifting the inferred chirp mass and effective spin relative to the non-eccentric \imresigmahm{} analysis.
Despite this support for non-zero eccentricity, the Bayes factors for these events remain close to unity, i.e., the improvement in the fit offered by the eccentric model does not compensate for the larger prior volume of the eccentric model.
GW200208\_22 shows the opposite behavior. Its quasicircular \imresigmahm{} posteriors, like those obtained by the LVK, are multimodal, with a secondary mode at high effective spin ($\chieff{} \simeq 0.9$) and at the $q = 1/6$ boundary.
The eccentric analysis instead removes this mode in favor of a moderate $\chieff{}$ and $e_{10} \simeq 0.3$, resulting in a unimodal chirp-mass posterior. However, as discussed above, both eccentric and quasicircular \imresigmahm{} analyses for this event rail against the $q = 1/6$ boundary.
We return to this event in Section~\ref{sec: marginal-ecc-events}.

Finally, the LVK analyses identified waveform systematics in GW191109, GW200129, and GW200208\_22~\citep{KAGRA:2021vkt}, which also show some of the larger differences between \imresigmahm{} and the LVK results. We discuss GW200129 and GW200208\_22 later in detail in Section~\ref{sec: special-events}, as we find evidence for eccentricity in both events.
For GW191109, both analyses support $\chieff{} < 0$, but the \imresigmahm{} chirp-mass posterior differs noticeably from the LVK results (JS divergence $\simeq 0.2$ bits). The \seobnrvfourphm{} analysis also shows hints of precession for this event, just as \imrphenomxphm{} does for GW200129. 
Since \imresigmahm{} does not model spin precession, some differences may be expected for such events.

\paragraph{Evidence for eccentricity:}
Figure~\ref{fig: bayes-factors} shows the eccentric-to-quasicircular log Bayes factors ($\logbayesfactor{}$; cf. Eq.~\eqref{eqn: bayes-factor}) for the \NumCircEvents{} events analyzed with both the eccentric and quasicircular \imresigmahm{} models.
For 41 of them, $-0.5 \leq \logbayesfactor{} \lesssim 0.5$ (gray band), 
i.e., the data do not appreciably favor either hypothesis~\citep{Jeffreys:1939xee}, consistent with the agreement between the eccentric and quasicircular posteriors discussed above.
Two events, GW170608 ($\logbayesfactor{} = -0.61 ^{\pm 0.14}$) and GW190426\_19 ($\logbayesfactor{} = -0.56 ^{\pm 0.09}$), favor the quasicircular hypothesis.
The remaining five events show evidence for eccentricity: GW200129 ($\logbayesfactor{} = 3.57 ^{\pm 0.15}$), GW191204\_17 ($1.06 ^{\pm 0.14}$), GW200208\_22 ($0.74 ^{\pm 0.11}$), GW190620 ($0.61 ^{\pm 0.11}$), and GW190701 ($0.48 ^{\pm 0.13}$).
According to Jeffreys' criterion~\citep{Jeffreys:1939xee}, the evidence is decisive for GW200129, strong for GW191204\_17, and substantial for the remaining three.
Their median eccentricities $e_{10}$ ($e_{10}^{\rm gw}$) are $0.23$ ($0.27$), $0.14$ ($0.15$), $0.30$ ($0.35$), $0.38$ ($0.48$), and $0.32$ ($0.42$), respectively (cf. Table~\ref{tab: properties}).

However, Figures~\ref{fig: events-summary1} and~\ref{fig: events-summary2} show several other events with eccentricity posteriors that peak at non-zero values, including GW190503, GW190727, GW190731, and GW200220\_12. The reliability of these features, however, depends on the validity of the waveform model in the corresponding parameter regime. As discussed in Sec.~\ref{sec: waveform}, \imresigmahm{} attaches a quasicircular plunge-merger-ringdown to the eccentric inspiral, an approximation that is justified only when the residual eccentricity at the end of the inspiral ($e_{\rm end}^{\rm insp}$) is sufficiently small.
This condition can be particularly restrictive for massive binaries, which merge at relatively low frequencies and therefore undergo fewer inspiral cycles between the waveform initialization frequency of $10$~Hz and merger. Their eccentricity consequently has less time to decay, so a large value of $e_{10}$ can result in a large $e_{\rm end}^{\rm insp}$. Such samples fall in a regime where the waveform model is less reliable. To assess their impact, Figure~\ref{fig: events-summary-ecc-trunc} shows the posteriors obtained after discarding samples with $e_{\rm end}^{\rm insp} \geq 0.05$. The figure includes the events whose eccentricity posteriors change appreciably under this cut, as well as our five significant eccentric candidates; the posteriors after the cut are shown in light orange with dashed outlines.
For most of these events, the cut removes the high-eccentricity peaks and tails, leaving eccentricity posteriors that taper smoothly to zero around $e_{10} \sim 0.2$--$0.3$, while the posteriors for the other parameters remain essentially unchanged.
We also note that the eccentricity posterior railing of GW190514, GW190916, and GW200209 disappears. 
Among the five eccentric BBH candidates identified in our analysis, GW200129 and GW191204\_17 retain all their samples, and GW200208\_22 retains $82.9\%$ of them; hence their eccentricity posteriors are robust to this cut.
In contrast, GW190620 and GW190701 retain only $26.5\%$ and $26.1\%$ of their samples, respectively, and their eccentricity posteriors no longer show considerable support for non-zero eccentricity.          

Taking into account the robustness of the eccentricity posteriors to the end-of-inspiral eccentricity cut discussed above, we regard GW200129 and GW191204\_17 as our most robust eccentric candidates, followed by GW200208\_22. However, the results for GW200208\_22 warrant some caution due to its low SNR ($\simeq 8$) and the railing of the \imresigmahm{} analyses against the $q = 1/6$ prior boundary (cf. Sec.~\ref{sec: marginal-ecc-events}). By contrast, the eccentric support for GW190620 and GW190701 relies primarily on posterior samples where the circularized merger-ringdown approximation of \imresigmahm{} is not justified, and these candidates should therefore also be treated with caution. 

Of the ten events previously claimed to have support for measurable eccentricity~\citep{Wu:2020zwr, Romero-Shaw:2021ual, Romero-Shaw:2022xko, Romero-Shaw:2020thy, Gayathri:2020coq, Gamba:2021gap, Gupte:2024jfe, Planas:2025jny, Romero-Shaw:2025vbc, McMillin:2025hof, Zeeshan:2026pga, Malagon:2026uev, Lange:2026eqx, Pompili:2026yxq, McMillin:2026qiq}, GW190620, GW190701, GW200129, and GW200208\_22 appear among our eccentric candidates.
The remaining six, GW151226, GW170608, GW170729, GW190521\_03, GW190929, and GW191109, show no support for eccentricity in our analyses ($-0.61 \leq \logbayesfactor{} \leq 0.12$). 
For GW190521\_03~\citep{LIGOScientific:2020iuh, LIGOScientific:2020ufj}, whose signal contains very few inspiral cycles in band, our analysis is largely insensitive to the high-eccentricity interpretations proposed previously~\citep{Romero-Shaw:2020thy, Romero-Shaw:2022xko, Gayathri:2020coq, Gamba:2021gap, Lange:2026eqx, Pompili:2026yxq, McMillin:2026qiq}, 
since \imresigmahm{} models eccentricity only during the inspiral and assumes a quasicircular merger-ringdown.
Conversely, GW191204\_17 has not previously been claimed to be eccentric. While non-zero eccentric features were recently reported for it in Refs.~\citep{Zeeshan:2026pga, Malagon:2026uev}, their resulting Bayes factors for the eccentric hypothesis remain marginally \textit{negative}, providing no decisive evidence for orbital eccentricity. 
Additionally, we also note a few events which retain eccentric posterior modes away from zero but yield inconclusive eccentric-to-quasicircular Bayes factors.
We discuss these events in more detail in Section~\ref{sec: special-events}.

The posterior samples from the eccentric \imresigmahm{} analyses of all the events, as well as from the quasicircular \imresigmahm{} analyses for the subset of events, are publicly available in the data release accompanying this paper~\citep{esigmahmv1-pe-zenodo}. 

\section{Detailed Follow-Up of Eccentric Candidates}
\label{sec: special-events}
\subsection{GW200129}
\label{sec: GW200129}
GW200129 was detected with a network SNR of $\simeq 27$ across the three LIGO--Virgo detectors, making it the highest SNR BBH event in GWTC-3~\cite{KAGRA:2021vkt}. Subsequent studies found some of the strongest evidence to date for spin-induced orbital precession in this event~\citep{Hannam:2021pit, Nitz:2021zwj, Varma:2022pld, Islam:2023zzj, Macas:2023wiw, Kolitsidou:2024vub, Hoy:2024wkc, Colleoni:2024knd, Estelles:2025zah, Cheung:2026myt} with a large recoil (``kick") velocity~\citep{Varma:2022pld, Islam:2023zzj}. However, substantial disagreement remains among different waveform models in the inferred source properties, including the effective precession spin parameter $\precspin{}$ (\citep{KAGRA:2021vkt, Puecher:2023rxw, Ramos-Buades:2023ehm, Hamilton:2025xru, Kumar:2026ckp, Cheung:2026myt}; see also Fig.~\ref{fig: events-summary2}). This event has also emerged as one of the leading eccentric candidates in analyses employing aligned-spin--eccentric waveform models~\citep{Gupte:2024jfe, Planas:2025jny, Chiaramello:2025bhi, Zeeshan:2026pga, Malagon:2026uev, Pompili:2026yxq}. Recent analyses using spin-precessing eccentric waveform models likewise favor the eccentric hypothesis, while leaving $\precspin{}$ weakly constrained~\citep{Chiaramello:2025bhi, Gamboa:2026ybr}, a behavior we also examine in Sec.~\ref{sec:teobresums} using \texttt{TEOBResumS-Dal\'i}.

However, a glitch in the LIGO Livingston detector overlapped with this event and affected the detector-data quality below $50~$Hz~\cite{KAGRA:2021vkt, Davis:2022ird}, prompting continued scrutiny of these claims. \cite{Payne:2022spz} demonstrated that the evidence for orbital precession originates entirely from Livingston data within this affected frequency band. Subsequent analyses using alternative glitch-mitigation methods, however, have reached differing conclusions, with some retaining evidence for precession and others finding it substantially weakened~\citep{Macas:2023wiw, Cheung:2026myt}. 
Data-quality issues and waveform systematics have also been linked to apparent deviations from GR observed for this event~\cite{Maggio:2022hre}. The evidence for eccentricity is likewise subject to debate: the inferred support for eccentricity depends considerably on the glitch-mitigation method, although some analyses continue to favor an eccentric BBH hypothesis~\citep{Gupte:2024jfe, Planas:2025jny, Gamboa:2026ybr}.
\begin{figure}
    \centering
    \includegraphics[width=\columnwidth]{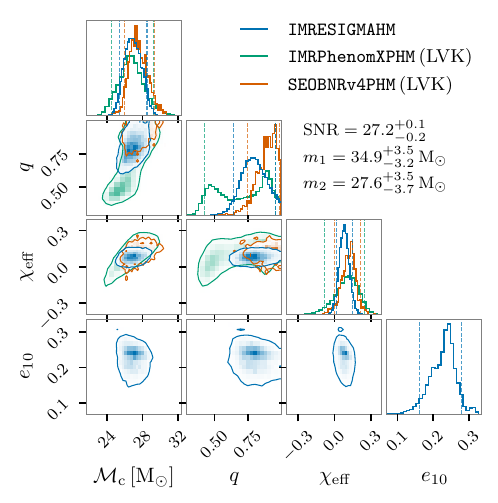}
    \caption{
    Comparison of our eccentric \imresigmahm{} results (\textit{blue}) for GW200129 against the quasicircular \imrphenomxphm{} (\textit{green}) and \seobnrvfourphm{} (\textit{orange}) results from the public LVK release~\citep{ligo_scientific_collaboration_and_virgo_2021_5546680}. 
    An isotropic spin prior was used for the z-component of spins for the \imresigmahm{} analysis (unlike the default uniform spin prior adopted in the paper; cf. Sec.~\ref{sec: priors}) to ensure a fair comparison with the LVK results, which employ the same prior 
    on the full spin vectors. 
    The contours and the dashed lines indicate the 90\% credible regions. The network SNR and source-frame component masses obtained from the ~\imresigmahm{} analysis are also listed.
    }
    \label{fig: GW200129-LVK-comparison}
\end{figure}  
\begin{figure}
    \centering
    \includegraphics[width=\columnwidth]{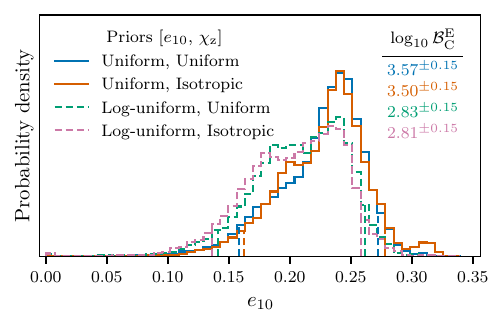}
    \caption{Marginalized eccentricity posteriors for GW200129 using different prior combinations for eccentricity ($e_{10}$) and z-component of dimensionless spins ($\chi_z$). 
    The priors considered for eccentricity are uniform over $e_{10} \in [0, 0.45]$ (\textit{solid histograms}) and log-uniform over $e_{10} \in [4 \times 10^{-4}, 0.45]$ (\textit{dashed histograms}), while uniform and isotropic spin priors are considered for the spins (cf. Sec~\ref{sec: priors}). 
    The \textit{dashed vertical lines} indicate the 90\% credible intervals.
    Also listed are the corresponding eccentric-to-quasicircular log Bayes factors ($\logbayesfactor{}$). 
    We observe that the evidence for eccentricity remains significant in all the cases.
    }
    \label{fig: GW200129-diff-priors}
\end{figure}

Utilizing the public de-glitched data for LIGO Livingston~\citep{ligo_scientific_collaboration_and_virgo_2021_5546680} for all our analyses below, we find the strongest evidence of eccentricity in GW200129 among all analyzed events.
Figure~\ref{fig: GW200129-LVK-comparison} compares our eccentric \imresigmahm{} results (blue) against the quasicircular LVK results from \imrphenomxphm{} (green) and \seobnrvfourphm{} (orange). For a fair comparison with the LVK results, which assume isotropic spin priors on the full spin vectors, we perform the \imresigmahm{} analyses here using the induced isotropic prior on the aligned spin components rather than our fiducial uniform $\chi_{i,z}$ prior (cf. Sec.~\ref{sec: priors}).
As noted in the O3b catalog study~\citep{KAGRA:2021vkt}, waveform systematics affect the LVK analyses: \imrphenomxphm{} yields a bimodal mass-ratio posterior with a high effective precession spin $\precspin{}$, whereas \seobnrvfourphm{} favors a near-equal-mass binary with low $\precspin{}$ (cf. Fig.~\ref{fig: events-summary2}). By contrast, our \imresigmahm{} posteriors remain unimodal, preferring a nearly equal-mass binary ($q=0.79^{+0.16}_{-0.15}$), a small effective-spin ($\chieff{} = 0.08^{+0.07}_{-0.07}$), and non-zero eccentricity $e_{10} = 0.23^{+0.05}_{-0.07}$, yielding an eccentric-to-quasicircular log Bayes factor of $\logbayesfactor{} = 3.50 ^{\pm 0.15}$.

We also perform analyses with different eccentricity and spin priors to assess the prior-sensitivity of eccentricity inference in this event. Specifically, we analyze it using a uniform eccentricity prior over $e_{10} \in [0, 0.45]$ and a log-uniform prior over $e_{10} \in [4 \times 10^{-4}, 0.45]$, paired with either a uniform or an isotropic prior on the z-components of dimensionless spins (cf. Sec~\ref{sec: priors}). For each spin prior, we also perform the corresponding quasicircular \imresigmahm{} analysis to compute the log Bayes factors. The resulting eccentricity posteriors and log Bayes factors across all four prior combinations are shown in Fig.~\ref{fig: GW200129-diff-priors}.

Given the concentration of prior probability mass at low eccentricities under the log-uniform prior, the eccentricity posteriors shift slightly towards lower values, while retaining a prominent peak around $e_{10} \simeq 0.2$. The log Bayes factors drop from $\logbayesfactor{} \simeq 3.5$ under the uniform eccentricity prior to $\logbayesfactor{} \simeq 2.8$ under the log-uniform eccentricity prior, thus still strongly favoring an eccentric merger. Lastly, changing the spin priors has virtually no effect on the eccentricity inference for this event.
Moreover, the maximum log-likelihood difference (cf. Eq.~\eqref{eqn: likelihood-difference}) remains virtually unchanged across all four prior combinations, with $\Delta \log_{10}\mathcal{L}_{\max} \simeq 5.75\text{--}5.84$. This indicates that the runs consistently recover the same best-fit likelihood, and suggests that the $\simeq 0.7$ reduction in $\logbayesfactor{}$ under the log-uniform eccentricity prior is primarily driven by prior-volume suppression near $e_{10} \to 0$.

\begin{figure*}
    \centering
    \includegraphics[width=\columnwidth]{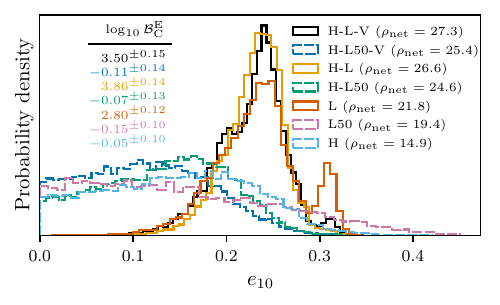}
    \includegraphics[width=\columnwidth]{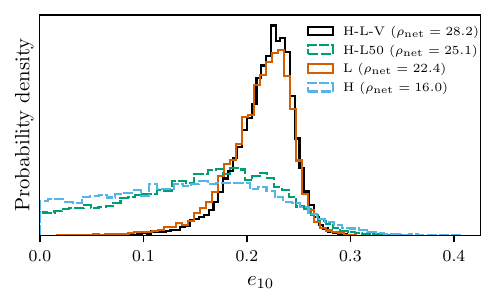}
    \caption{GW200129 analyzed using different combinations of the LIGO Hanford (H), LIGO Livingston (L), and Virgo (V) detectors. We also consider cases where Livingston data is only analyzed above $50$~Hz (L50). The legends also indicate the median network matched filter SNR ($\rho_{\rm{net}}$) for each analysis. All the analyses use the isotropic spin prior (cf. Sec.~\ref{sec: priors}).   
    \textit{Left: } Analysis of GW200129 data. The corresponding eccentric-to-quasicircular log Bayes factors ($\logbayesfactor{}$) are also listed. The evidence of eccentricity hinges on Livingston data, vanishing for cases that exclude its data below $50~$Hz or entirely (\textit{dashed histograms}).
    \textit{Right:} Similar analysis of an eccentric \imresigmahm{} injection. The injection corresponds to the maximum-likelihood parameters of the three-detector ``H-L-V" analysis of the left panel. The eccentricity posteriors again become largely uninformative when Livingston data is excluded below 50 Hz, or not considered at all (\textit{dashed histograms}).
    }
    \label{fig: GW200129-diff-datasets}
\end{figure*}
Further scrutinizing the event, we analyze it across different detector combinations with the isotropic spin prior. Following~\citep{Payne:2022spz}, we include cases where we restrict the de-glitched LIGO Livingston analysis to frequencies above $50\,\mathrm{Hz}$ (denoted ``L50'') to mitigate any potential residual data-quality issues, as well as cases omitting Virgo data entirely, since~\citep{Payne:2022spz} report data-quality issues in Virgo as well. The left panel of Figure~\ref{fig: GW200129-diff-datasets} shows the resulting eccentricity posteriors, along with the corresponding median network matched-filter SNRs ($\rho_{\mathrm{net}}$) and log Bayes factors. Configurations incorporating the full de-glitched Livingston frames--``H-L-V'' ($\rho_{\mathrm{net}} = 27.3$, $\logbayesfactor{} = 3.50 ^{\pm 0.15}$), ``H-L'' ($\rho_{\mathrm{net}} = 26.6$, $\logbayesfactor{} = 3.86 ^{\pm 0.14}$), and ``L'' alone ($\rho_{\mathrm{net}} = 21.8$, $\logbayesfactor{} = 2.80 ^{\pm 0.12}$, which also shows a minor secondary feature near $e_{10} \simeq 0.31$)--all strongly favor the case of an eccentric binary merger. In contrast, {\it all configurations that either restrict Livingston data to frequencies above $50\,\mathrm{Hz}$ (``H-L50-V'', ``H-L50'', ``L50'') or exclude Livingston entirely (``H'', $\rho_{\mathrm{net}} = 14.9$) yield weakly constrained eccentricity posteriors and negligible log Bayes factors} (dashed histograms). This suggests that the Livingston data below $50~$Hz play a critical role in the eccentricity evidence for GW200129, mirroring what was previously found for spin-induced orbital precession~\citep{Payne:2022spz}.

However, unlike spin-precession, the eccentricity of a binary decays rapidly as it inspirals~\citep{PhysRev.136.B1224, Postnov:2014tza}. While discarding Livingston data below $50\,\mathrm{Hz}$ leads to only a modest loss of SNR in the detector ($\Delta \rho = 19.4 - 21.8 = -2.4$), it removes the early, low-frequency inspiral cycles containing the strongest imprints of eccentricity. Furthermore, due to the detector antenna patterns at the time of the event, Livingston observes GW200129 with the highest SNR ($\rho \simeq 22$), compared to Hanford ($\rho \simeq 15$) and Virgo ($\rho \simeq 6$). {\it Therefore, the loss of support for the eccentric hypothesis when discarding low-frequency Livingston data does not by itself imply residual glitch contamination.} 
To test this directly, we perform a zero-noise injection of an \imresigmahm{} waveform using the maximum-likelihood parameters from the three-detector ``H-L-V'' analysis (left panel of Figure~\ref{fig: GW200129-diff-datasets}) and analyze it using the event's PSDs across a subset of the same detector combinations (right panel). Just as with the real data, ``H-L-V'' ($\rho_{\mathrm{net}} = 28.2$) and ``L'' ($\rho_{\mathrm{net}} = 22.4$) accurately recover $e_{10} \simeq 0.23$, whereas ``H-L50'' ($\rho_{\mathrm{net}} = 25.1$) and ``H'' ($\rho_{\mathrm{net}} = 16.0$) yield uninformative posteriors extending down to zero. {\it These injection results confirm that the detector antenna response, coupled with GW-driven circularization, makes the $20$--$50~$Hz Livingston band decisive for eccentricity inference in GW200129}, consistent with the findings of \cite{Gupte:2024jfe}.

Next, to further investigate the eccentric nature of GW200129, we examine whether its inferred eccentricity remains consistent across different frequency bands of the analyzed data. Specifically, we perform a variant of the Eccentricity Evolution Consistency Test (EECT)~\citep[also see  \citealp{Bonino:2022hkj}]{Bhat:2025lri, Tiwari:2025fua}. 
We perform PE analyses by varying the analysis starting frequency ($f_{\mathrm{low}}$; cf. Eqs.~\eqref{eqn: likelihood} and~\eqref{eqn: inner-product}) from $10\,\mathrm{Hz}$ to $40\,\mathrm{Hz}$ in steps of $5\,\mathrm{Hz}$, while keeping the waveform starting and reference frequencies ($f_{\rm ref}$) fixed at $10 \, \rm {Hz}$. We then compare the inferred eccentricity posteriors ($e_{10}$) from each analysis, which uses data above its respective starting analysis frequency ($f_{\mathrm{low}}$), against the posterior obtained with $f_{\mathrm{low}}=10\,\mathrm{Hz}$.
To reduce the computational cost, we use only the dominant $(2,2)$-mode version of \imresigmahm{} (i.e., \imresigma{}) for these analyses\footnote{Given that GW200129 has nearly equal-mass binary components, the contribution of higher GW modes is expected to be minimal.}.
\begin{figure*}
    \centering
    \includegraphics[width=\columnwidth]{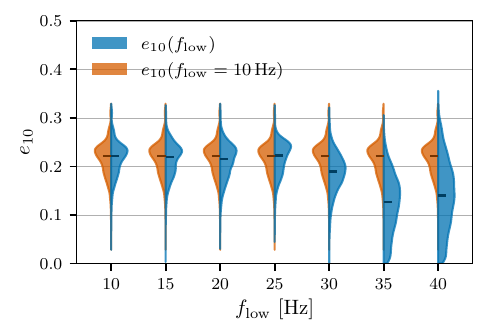}
    \includegraphics[width=\columnwidth]{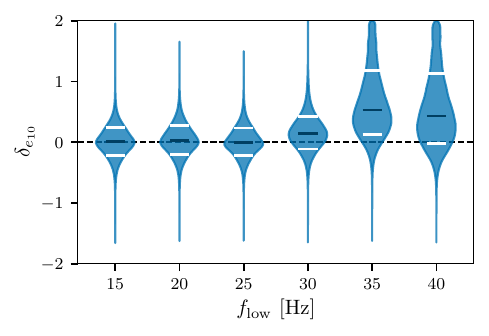}
    \caption{Eccentricity consistency test (ECT) for GW200129 performed by varying the analysis starting frequency $f_{\rm low}$. We successively raise $f_{\rm low}$ from $10\,\mathrm{Hz}$ to $40\,\mathrm{Hz}$ in steps of $5\,\mathrm{Hz}$, while keeping the waveform starting and reference frequencies ($f_{\rm ref}$) fixed at $10\,\mathrm{Hz}$. The priors on all binary parameters are also defined at $10\,\mathrm{Hz}$ and kept identical across all analyses. We use an isotropic spin prior on the aligned-spin components and only the dominant $(2,2)$-mode version of \imresigmahm{} (i.e., \imresigma{}) to reduce the computational cost.
    \textit{Left:} Comparison of the eccentricity posteriors ($e_{10}$) obtained with different analysis starting frequencies $f_{\mathrm{low}}$ (\textit{blue distributions}) against that obtained with $f_{\mathrm{low}} = 10\,\mathrm{Hz}$ (\textit{orange distribution}, repeated for ease of comparison). The \textit{dark lines} within the distributions indicate the median values. \textit{Right:} Posteriors of the deviation parameter $\delta_{e_{10}}$ (cf. Eq.~\eqref{eqn: deviation-parameter}), which quantifies the relative deviation of the eccentricity measured at $10 \,\mathrm{Hz}$ in each analysis from that obtained with $f_{\mathrm{low}}=10 \,\mathrm{Hz}$. The \textit{dark lines} indicate the median values, while the \textit{white lines} denote the $1\sigma$ bounds (16th and 84th percentiles).}
    \label{fig: GW200129-EECT}
\end{figure*}
Denoting the eccentricity measured at $f_0$ inferred in an analysis with starting frequency $f_{\rm low}$ by $e_{f_0}(f_{\rm low})$, we define the deviation parameter~\citep{Bhat:2025lri},
\begin{equation}
    \delta_{e_{f_0}}(f_{\rm low}) = 2\,\frac{e_{f_0}(f_{\rm low}=f_0) - e_{f_0}(f_{\rm low})}{e_{f_0}(f_{\rm low}=f_0) + e_{f_0}(f_{\rm low})}.
    \label{eqn: deviation-parameter}
\end{equation}
By construction, $\delta_{e_{f_0}} \in [-2, 2]$ as $e_{f_0} \geq 0$, and $\delta_{e_{f_0}}=0$ corresponds to identical eccentricity measurements in the two analyses.

For a genuinely eccentric signal that is accurately described by the waveform model, the inferred eccentricity posteriors should remain statistically consistent across the different analyses. 
As the starting analysis frequency increases, the posteriors are expected to broaden owing to the reduced amount of low-frequency data, which lowers the available SNR and removes early inspiral cycles where eccentricity is most prominent.
Nevertheless, the median eccentricity measurements should remain consistent across the analyses. Thus, we expect the deviation parameter $\delta_{e_{f_0}}$ to be consistent with zero.
 
Our approach differs slightly from the traditional EECT~\citep{Bhat:2025lri, Tiwari:2025fua}, in which the waveform reference frequency ($f_{\rm ref}$) is also varied alongside the starting analysis frequency ($f_{\rm low}$). This introduces two complications.
First, since eccentricity evolves (decays) as the binary inspirals~\citep{PhysRev.136.B1224}, the eccentricity posteriors obtained at progressively higher reference frequencies are shifted towards lower values. 
Secondly, the priors on eccentricity are also placed at these varying reference frequencies. 
As a result, comparing the eccentricity inferred in an analysis with $f_{\rm low}>10 \,\mathrm{Hz}$ against that obtained with $f_{\rm low}=10 \,\mathrm{Hz}$ requires evolving the latter's eccentricity posterior to $f_{\rm ref}=f_{\rm low}$ as well as reweighting it to account for the corresponding change in its prior distribution.
We avoid both these complications by keeping $f_{\rm ref}=10 \, \rm Hz$ fixed across all analyses, thereby measuring eccentricity at a common reference frequency and adopting identical priors for all binary parameters. We refer to this formulation as the \textit{eccentricity consistency test} (ECT).

The left panel of Figure~\ref{fig: GW200129-EECT} compares the eccentricity posteriors $e_{10}(f_{\rm low})$ measured at $10~\rm Hz$ for GW200129 using different starting analysis frequencies $f_{\rm low}$ (blue distributions) against the posterior obtained with $f_{\rm low}=10\,\mathrm{Hz}$ (orange distribution), which is repeated for ease of comparison. 
The right panel shows the corresponding distributions of the deviation parameter $\delta_{e_{10}}$, quantifying the relative difference between the eccentricity measurements $e_{10}$ obtained with different starting analysis frequencies and that obtained with $f_{\rm low}=10\,\mathrm{Hz}$. The dark lines within each distribution denote the medians, while the white lines in the right panel indicate the $1\sigma$ bounds (i.e., the 16th and the 84th percentiles). 
We observe a deviation between the eccentricity posteriors at $35\,\mathrm{Hz}$, with the corresponding $\delta_{e_{10}}$ distribution being inconsistent with zero at approximately the $1\sigma$-level, while remaining marginally consistent with zero at $40\,\mathrm{Hz}$. While this could indicate a departure from the expected consistency of the eccentricity measurements, it could also arise from fluctuations in the measured posteriors due to detector noise or residual unmitigated glitch artifacts, potentially resulting in an apparent violation of the ECT.

Finally, to test whether unmodeled spin-precession could mimic orbital eccentricity in our aligned-spin \imresigmahm{} analysis, we also analyze GW200129 using the eccentric, spin-precessing model \texttt{TEOBResumS-Dal\'i} (Sec.~\ref{sec:teobresums}). Including spin-precession leaves both the inferred eccentricity ($e_{10} = 0.25^{+0.05}_{-0.07}$) and the decisive preference over the quasicircular precessing hypothesis  ($\log_{10}\mathcal{B}^{\mathrm{E}}_{\mathrm{C}} = 4.77 ^{\pm 0.15}$) intact, while $\precspin{}$ remains weakly constrained and prior-dominated, confirming that spin precession alone does not account for the observed waveform modulations.
\textit{Taken together, these investigations provide further support for an eccentric BBH merger as the source of GW200129.}

\subsection{GW191204\_17}
\label{sec: GW191204_17}
\begin{figure}
    \centering
    \includegraphics[width=\columnwidth]{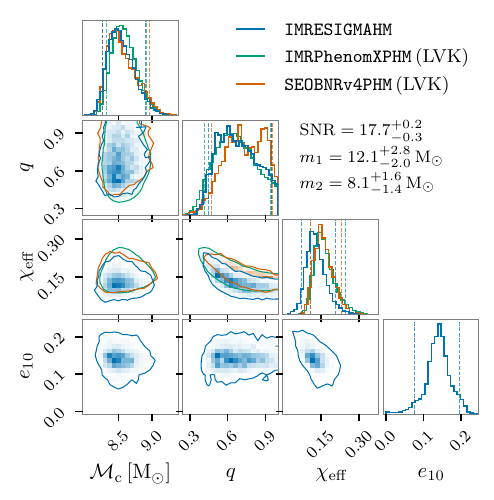}
    \caption{
    Same as Fig.~\ref{fig: GW200129-LVK-comparison}, but for GW191204\_17.
    An isotropic spin prior was used for the $z$-components of the spins in the \imresigmahm{} analysis (cf. Sec.~\ref{sec: priors}) to ensure a fair comparison with the LVK results.
    }
    \label{fig: GW191204_17-LVK-comparison}
\end{figure}

GW191204\_17 is a low-mass BBH event ($M\simeq 20 \mathrm{M}_\odot$). It was detected by the two LIGO detectors with a network SNR $\simeq 17$, and was identified as one of the few events with positive $\chieff{}$ with no posterior support at zero~\cite{KAGRA:2021vkt}. GW191204\_17 has several features that make it a particularly promising candidate for probing eccentricity:
\begin{itemize}
    \item \textbf{Long inspiral duration:}
    As a low-mass binary ($M \simeq 20\,\mathrm{M}_\odot$), it spends a relatively long duration in the sensitive frequency band of the detectors, accumulating numerous early-inspiral cycles where imprints of eccentricity are the most prominent~\citep{PhysRev.136.B1224, Postnov:2014tza, Saini:2023wdk}.
    \item \textbf{High SNR:} Its relatively high network $\mathrm{SNR} \simeq 17$, combined with its long in-band duration, provides substantial information for constraining eccentricity, disentangling it from other physical effects, and reducing the influence of adopted priors on the inferred eccentricity~\citep{Romero-Shaw:2022fbf, Xu:2022zza, Divyajyoti:2023rht, Divyajyoti:2025cwq, Jan:2025zcm, CalderonBustillo:2020xms, Tibrewal:2026jci}. For instance, inference of lower-SNR events such as GW200208\_22 ($\mathrm{SNR} \simeq 8$) can be particularly prior-sensitive (cf. Fig.~\ref{fig: GW200208-diff-priors}), while high-mass events such as GW190521~\citep{LIGOScientific:2020iuh, LIGOScientific:2020ufj, Romero-Shaw:2020thy, Romero-Shaw:2022xko, Gayathri:2020coq, Gamba:2021gap, Lange:2026eqx, Pompili:2026yxq, McMillin:2026qiq} and GW231123~\citep{LIGOScientific:2025rsn, Lange:2026eqx, Pompili:2026yxq, Wang:2026lur, McMillin:2026qiq} have short in-band durations, leaving fewer inspiral cycles to constrain eccentricity and disentangle it from other physical effects, thereby complicating the interpretation of their physical properties.
    \item \textbf{Circularization prior to merger:} Its long inspiral and modest eccentricity ensure that the binary circularizes well before merger. This makes it particularly well suited for analysis with existing IMR eccentric waveform models, which presently lack an eccentric merger-ringdown description, including \imresigmahm{} (cf.~Fig.~\ref{fig: events-summary-ecc-trunc}).
    \item \textbf{Clean data quality:} No instrumental glitches or data-quality issues have been reported for this event, unlike GW200129 and GW190701, where such issues complicate a robust inference of eccentricity~\citep{Gupte:2024jfe, Planas:2025jny, Gupte:2026whi}.
\end{itemize}
\begin{figure}
    \centering
    \includegraphics[width=\columnwidth]{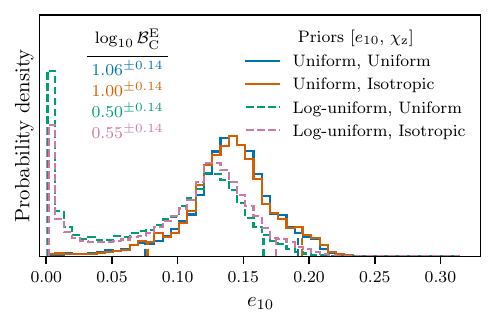}
    \caption{
    Same as Fig.~\ref{fig: GW200129-diff-priors}, but for GW191204\_17, with the log-uniform eccentricity prior spanning $e_{10} \in [6 \times 10^{-4}, 0.45]$.
    While the posterior develops a secondary mode at the lower boundary under the log-uniform prior, the event retains substantial Bayesian support for eccentricity ($\logbayesfactor{} \simeq 0.50$--$0.55$) across all the prior combinations tested.
    }
    \label{fig: GW191204_17-diff-priors}
\end{figure}
\begin{figure*}
    \centering
    \includegraphics[width=\columnwidth]{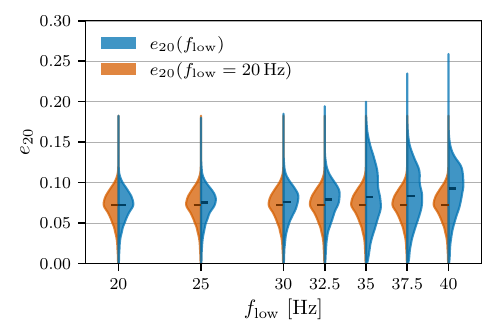}
    \includegraphics[width=\columnwidth]{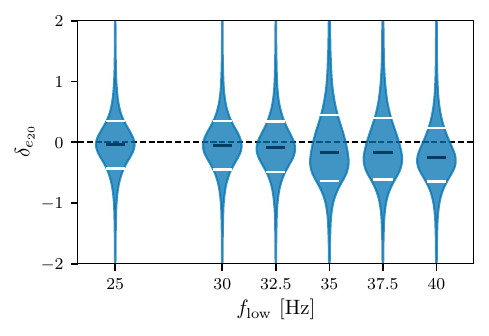}
    \caption{Same as Figure~\ref{fig: GW200129-EECT}, but for GW191204\_17 with $f_{\mathrm{low}} \in \{20, 25, 30, 32.5, 35, 37.5, 40\}\,\mathrm{Hz}$ and the waveform starting and reference frequencies ($f_{\rm ref}$) fixed at $20$~Hz. The priors on all binary parameters are also defined at $20$~Hz and kept identical across all analyses.
    \textit{Left:} Comparison of the eccentricity posteriors $e_{20}(f_{\mathrm{low}})$ obtained with different starting analysis frequencies $f_{\mathrm{low}}$ (\textit{blue distributions}) against that obtained with $f_{\mathrm{low}}=20\,\mathrm{Hz}$ (\textit{orange distribution}; repeated for ease of comparison). The inferred eccentricity remains largely consistent across the different analyses.
    \textit{Right:} Distributions of the deviation parameter $\delta_{e_{20}}$ (cf. Eq.~\eqref{eqn: deviation-parameter}), which remain consistent with zero within their $1\sigma$ intervals (\textit{white lines}) throughout.
    }
    \label{fig: GW191204_17-EECT}
\end{figure*}

Despite its relatively high SNR and long in-band inspiral, GW191204\_17 has received comparatively little attention in eccentric analyses. 
It was recovered by an eccentric matched-filter search, employing the (2,2)-mode version of the eccentric--aligned-spin EOB model \texttt{SEOBNRv5EHM}~\citep{Gamboa:2024hli}, with the maximum-likelihood template exhibiting an eccentricity of $0.18$ at $20 \, \mathrm{Hz}$~\citep{Wang:2025yac}.
Recently, \citep{Zeeshan:2026pga} and \citep{Malagon:2026uev} analyzed the GWTC-4 catalog using the RIFT PE pipeline~\citep{Lange:2018pyp, Wysocki:2019grj, Wofford:2022ykb, Wagner:2025bih} employing \texttt{SEOBNRv5EHM}, while \citep{Malagon:2026uev} additionally cross-checked the inference using the eccentric--aligned-spin version of the EOB model \texttt{TEOBResumS-Dal\'i}~\citep{Chiaramello:2020ehz, Nagar:2024dzj, Nagar:2024oyk}. Although they recover mild eccentric features peaking around $e \simeq 0.07$ at $20\,\mathrm{Hz}$ with both waveform models, their resulting Bayes factors for the eccentric hypothesis remain marginally negative, providing no decisive evidence for orbital eccentricity.

Our analyses find GW191204\_17 with the second-strongest evidence for eccentricity after GW200129, with $\logbayesfactor \gtrsim 1.0$ (cf.~Fig.~\ref{fig: bayes-factors}). 
Figure~\ref{fig: GW191204_17-LVK-comparison} compares our eccentric \imresigmahm{} results (blue) against the quasicircular LVK results from \imrphenomxphm{} (green) and \seobnrvfourphm{} (orange). As for GW200129, we perform the \imresigmahm{} analysis using an isotropic spin prior on the aligned spin components to allow a fair comparison with the LVK results. Unlike GW200129, the two LVK analyses are broadly consistent with each other for GW191204\_17, with \seobnrvfourphm{} showing slightly more support for near-equal masses.
The \imresigmahm{} source-frame chirp mass ($\chirpmass{} = 8.5_{-0.3}^{+0.4}\,\mathrm{M}_\odot$) and mass ratio ($q = 0.67^{+0.28}_{-0.22}$) posteriors agree well with the LVK results, whereas the effective spin shifts to slightly lower values ($\chieff{} = 0.13^{+0.08}_{-0.05}$), reflecting the anti-correlation between $e_{10}$ and $\chieff{}$ seen in Fig.~\ref{fig: GW191204_17-LVK-comparison}~\citep{OShea:2021faf, Romero-Shaw:2021ual, Favata:2021vhw}. Nevertheless, $\chieff{}$ remains bounded away from zero, as in the LVK results~\citep{KAGRA:2021vkt}. Under this isotropic spin prior, we infer an eccentricity of $e_{10} = 0.14^{+0.05}_{-0.06}$ with an eccentric-to-quasicircular Bayes factor of $\logbayesfactor{} = 1.00 ^{\pm 0.14}$.
Evolving our posteriors to $20$ Hz using \imresigmahm{}'s orbital dynamics, we measure an eccentricity of $e_{20} \simeq 0.07$, matching the estimate from Refs.~\citep{Zeeshan:2026pga, Malagon:2026uev}, although the definitions of eccentricity differ across waveform models.
The Bayes factors reported in Ref.~\citep{Zeeshan:2026pga} ($\logbayesfactor{} \simeq -0.15$) and Ref.~\citep{Malagon:2026uev} ($\logbayesfactor{} \simeq -0.07$ and $-0.31$ with \texttt{SEOBNRv5EHM} and \texttt{TEOBResumS-Dal\'i}, respectively), however, are not directly comparable to ours. Those studies evaluate Bayes factors via the Savage-Dickey density ratio, which depends on the prior density at the $e_{20}=0$ boundary and the associated density estimation, and adopt different prior choices across parameters. 
In contrast, we directly obtain Bayesian evidences using nested sampling with \texttt{bilby} to compute Bayes factors (cf.~\eqref{eqn: bayes-factor}).
Finally, as expected for a low-mass binary with moderate eccentricity, imposing the late-inspiral quasicircularity cut $e_{\rm{end}}^{\rm{insp}} < 0.05$ leaves the GW191204\_17 posteriors unchanged (cf.~Fig.~\ref{fig: events-summary-ecc-trunc}).
We also verify in Sec.~\ref{sec:teobresums} that our eccentricity inference for GW191204\_17 remains robust when spin precession is modeled simultaneously using the eccentric--spin-precessing EOB waveform model \texttt{TEOBResumS-Dal\'i}.

Following the approach adopted for GW200129, we next assess the prior sensitivity of the eccentricity inference for GW191204\_17. We analyze it using both a uniform eccentricity prior over $e_{10} \in [0, 0.45]$ and a log-uniform prior over $e_{10} \in [6 \times 10^{-4}, 0.45]$, paired with either uniform or isotropic priors on the $z$-components of the dimensionless spins (cf. Sec.~\ref{sec: priors}). We also perform the corresponding quasicircular \imresigmahm{} analyses to compute eccentric-to-quasicircular Bayes factors. The resulting eccentricity posteriors and log Bayes factors are shown in Figure~\ref{fig: GW191204_17-diff-priors}.

We find that GW191204\_17 retains substantial Bayesian support for eccentricity across both eccentricity priors tested. Under the uniform eccentricity prior, the posterior peaks cleanly at $e_{10} \simeq 0.14$ with little support below $e_{10} \simeq 0.05$, yielding $\logbayesfactor{} = 1.06 ^{\pm 0.14}$ (uniform spin) and $\logbayesfactor{} = 1.00 ^{\pm 0.14}$ (isotropic spin). Under the conservative log-uniform prior, which concentrates most of its prior mass near zero, a secondary peak around $e_{10} \simeq 0.12$--$0.13$ persists alongside a spike at the lower prior boundary. Crucially, while the Bayes factors decrease from $\logbayesfactor{} \simeq 1.0$ to $\logbayesfactor{} \simeq 0.50$--$0.55$ under the log-uniform prior, they still meet the threshold for substantial evidence in favor of an eccentric merger~\cite{Jeffreys:1939xee}. Lastly, as for GW200129, changing the spin priors has virtually no effect on the eccentricity inference for this event.
The maximum log-likelihood difference (cf. Eq.~\eqref{eqn: likelihood-difference}) provides further support for the robustness of this result. It remains remarkably stable across all four prior combinations, with $\Delta\log_{10}\mathcal{L}_{\max}\simeq 2.43\text{--}2.58$. Thus, despite the redistribution of posterior support toward the lower eccentricity boundary under the log-uniform prior, the peak likelihood improvement of the eccentric model over the quasicircular model is preserved. Together with the consistently positive Bayes factors, \textit{this reinforces the evidence for eccentricity in GW191204\_17 across the prior choices considered.}

Next, we perform ECT to test the consistency of inferred eccentricity upon successively removing low-frequency content from the data. As for GW200129, we use only the dominant $(2,2)$-mode \imresigma{} model for these analyses to reduce the computational cost. We analyze the event with progressively increasing starting analysis frequencies $f_{\mathrm{low}} \in \{20, 25, 30, 32.5, 35, 37.5, 40\}\,\mathrm{Hz}$, while keeping the waveform starting and reference frequencies ($f_{\mathrm{ref}}$) fixed at $20$~Hz.
The left panel of Figure~\ref{fig: GW191204_17-EECT} compares the eccentricity posteriors $e_{20}(f_{\rm low})$ measured at $20~\rm Hz$ using different starting analysis frequencies $f_{\rm low}$ (blue distributions) against that obtained with $f_{\rm low}=20\,\mathrm{Hz}$ (orange distribution, repeated for ease of comparison). The right panel shows the corresponding distributions of the deviation parameter $\delta_{e_{20}}$ (cf. Eq.~\eqref{eqn: deviation-parameter}). 

We find that the inferred eccentricity remains consistent across all the considered starting analysis frequencies, with the deviation parameter remaining consistent with zero within $1\sigma$-intervals throughout. However, we observe a marginal drift of the $e_{20}$ posteriors towards higher eccentricities as $f_{\mathrm{low}}$ increases, accompanied by a corresponding drift of the $\delta_{e_{20}}$ posteriors towards negative values. Nevertheless, this mild drift does not lead to any appreciable inconsistency in the eccentricity measurements, with GW191204\_17 passing the ECT across all the considered frequency bands.

In addition, to test whether unmodeled spin precession could bias our aligned-spin \imresigmahm{} inference, we analyze GW191204\_17 with the eccentric--spin-precessing EOB model \texttt{TEOBResumS-Dal\'i} (Sec.~\ref{sec:teobresums}). Incorporating spin precession yields $e_{10} = 0.16^{+0.05}_{-0.05}$ and $\log_{10}\mathcal{B}^{\mathrm{E}}_{\mathrm{C}} = 1.38^{\pm 0.14}$, consistent with our aligned-spin results, while leaving $\precspin{}$ only weakly constrained, confirming that spin precession alone does not account for the apparent eccentric modulations.
\textit{Taken together with its glitch-free data quality, complete pre-merger circularization, consistent eccentricity inference across the detector band, and substantial Bayesian support even under conservative eccentricity priors, GW191204\_17 stands out as a particularly promising new eccentric BBH candidate, warranting dedicated follow-up investigations.}

\subsection{GW200208\_22, GW190620, GW190701}
\label{sec: marginal-ecc-events}
Beyond GW200129 and GW191204\_17, we find three additional GWTC-3 events--GW200208\_22, GW190620, and GW190701--that exhibit lower, yet substantial, statistical support for eccentricity ($0.5 \lesssim \logbayesfactor{} < 1.0$; cf. Figure~\ref{fig: bayes-factors}). 
All three of these events have previously been highlighted as eccentric candidates in independent analyses~\citep{Romero-Shaw:2021ual, Romero-Shaw:2022xko, Gupte:2024jfe, Planas:2025jny, Romero-Shaw:2025vbc, McMillin:2025hof, Pompili:2026yxq}. However, as we show below, all three exhibit strong sensitivity to the eccentricity prior and important waveform-modeling caveats that preclude any confident claim of orbital eccentricity, namely analyses for GW200208\_22 hitting against \imresigmahm{}'s $q=1/6$ mass-ratio limit of validity, and a breakdown of its late-inspiral quasicircularity approximation in the high-mass, high-eccentricity events GW190701 and GW190620.

\begin{figure}
    \centering
    \includegraphics[width=\columnwidth]{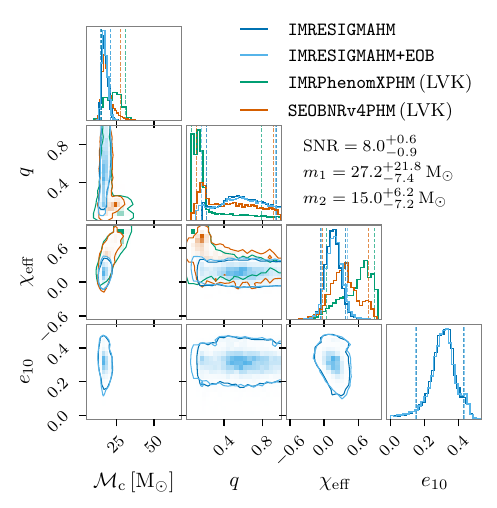}
    \caption{Same as Fig.~\ref{fig: GW200129-LVK-comparison}, but for GW200208\_22, comparing eccentric \imresigmahm{} (\textit{blue}, $q \ge 1/6$) and modular \imresigmahm{}\texttt{+EOB} (\textit{light blue}, using \texttt{SEOBNRv5HM} for the merger-ringdown to extend coverage to $q \ge 1/10$) against public LVK \imrphenomxphm{} (\textit{green}) and \seobnrvfourphm{} (\textit{orange}) posteriors. An isotropic spin prior was used for the \imresigmahm{} analyses. The network SNR and source-frame component masses obtained from the \imresigmahm{}\texttt{+EOB} analysis are also listed.
    }
    \label{fig: GW200208-LVK-comparison}
\end{figure}

\paragraph{GW200208\_22.}
This event was identified as a low-SNR, modest-significance candidate ($\mathrm{SNR} \simeq 8.0$) with a comparatively high false-alarm rate (FAR) in GWTC-3~\citep{KAGRA:2021vkt}, which remains high even in dedicated searches using eccentric template banks~\citep{Wang:2025yac}. As noted in GWTC-3~\citep{KAGRA:2021vkt}, the quasicircular LVK analyses exhibit notable waveform systematics and substantial support for unequal masses and high positive effective spin (cf. Figs.~\ref{fig: events-summary2} and~\ref{fig: GW200208-LVK-comparison}). 
It has been found to be eccentric in multiple studies~\citep{Romero-Shaw:2022xko, Gupte:2024jfe, Planas:2025jny, Romero-Shaw:2025vbc, McMillin:2025hof, Pompili:2026yxq}, with~\citep{Romero-Shaw:2025vbc} identifying it as possibly the least ambiguous eccentric candidate due to its moderately long duration and absence of any data quality issues.

Figure~\ref{fig: GW200208-LVK-comparison} compares our eccentric \imresigmahm{} results (blue) against the LVK posteriors obtained with \imrphenomxphm{} (green) and \seobnrvfourphm{} (orange). Whereas \imrphenomxphm{} peaks sharply at extreme mass ratios ($q \lesssim 0.25$), higher chirp mass ($\chirpmass{} \simeq 25$--$30\,\mathrm{M}_\odot$), and high effective spin ($\chieff{} \simeq 0.6$--$0.8$), with \seobnrvfourphm{} displaying a bimodal distribution spanning both that mode and a more moderate-$q$ mode, eccentric \imresigmahm{} strongly prefers the lower-mass ($\chirpmass{} \simeq 17\,\mathrm{M}_\odot$), more symmetric ($q \gtrsim 0.4$), low-spin ($\chieff{} \simeq 0.1$--$0.2$) eccentric mode, peaking around $e_{10} \simeq 0.30$. This support for a lower-mass eccentric binary is consistent with earlier eccentric analyses~\citep{Romero-Shaw:2022xko, Gupte:2024jfe, Romero-Shaw:2025vbc}. Moreover, imposing $e_{\mathrm{end}}^{\rm insp} < 0.05$ in Fig.~\ref{fig: events-summary-ecc-trunc} leaves the GW200208\_22 eccentricity posterior virtually invariant, confirming that late-inspiral quasicircularity is preserved in this lower-mass mode.

\begin{figure}
    \centering
    \includegraphics[width=\columnwidth]{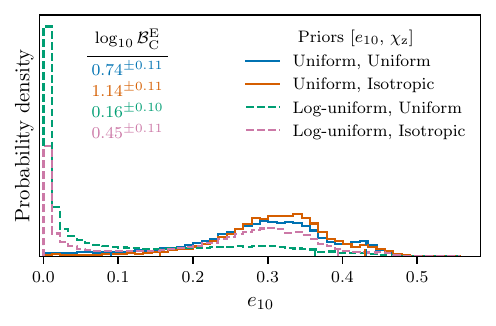}
    \caption{Same as Fig.~\ref{fig: GW200129-diff-priors}, but for GW200208\_22. Both the eccentricity and spin priors strongly influence $\logbayesfactor{}$, with the isotropic spin prior penalizing the high-$\chieff{}$ quasicircular mode relative to the low-$\chieff{}$ eccentric mode (cf. Figs.~\ref{fig: GW200208-LVK-comparison} and~\ref{fig: events-summary2}).
    }
    \label{fig: GW200208-diff-priors}
\end{figure}
Assessing prior sensitivity in Figure~\ref{fig: GW200208-diff-priors}, we obtain $\logbayesfactor{} = 0.74 ^{\pm 0.11}$ under our fiducial uniform priors on spin and eccentricity, which rise to $\logbayesfactor{} = 1.14 ^{\pm 0.11}$ under the isotropic spin and uniform eccentricity priors. Under the log-uniform eccentricity prior, a sharp spike forms near $e_{10} \simeq 0$, reducing support for the eccentric hypothesis to $\logbayesfactor{} = 0.16 ^{\pm 0.10}$ (uniform spin) and $\logbayesfactor{} = 0.45 ^{\pm 0.11}$ (isotropic spin). Notably, unlike GW200129 and GW191204\_17, GW200208\_22 exhibits pronounced sensitivity to the \textit{spin} prior, with the isotropic spin prior increasing $\logbayesfactor{}$ by $\simeq 0.3$--$0.4$ for both eccentricity priors. This behavior follows directly from the posterior structure in Fig.~\ref{fig: GW200208-LVK-comparison}: because the isotropic aligned-spin prior concentrates significantly more prior mass near zero spin than a flat prior, it penalizes the high-$\chieff{}$ quasicircular mode relative to the low-$\chieff{}$ eccentric mode, thereby boosting $\logbayesfactor{}$.
The estimated maximum log-likelihood differences also vary across these analyses. In particular, the sampled maximum decreases from $\Delta\log_{10}\mathcal L_{\max}\simeq 3.41$ to $\simeq 2.12$ under the log-uniform eccentricity prior with uniform spins. Although this may indicate differences in the likelihood regions explored by the respective runs, it does not by itself establish a change in the global maximum likelihood.

However, our default \imresigmahm{} analysis is restricted to $q \ge 1/6$ due to its \nrsur{} merger-ringdown attachment~\citep{Varma:2019csw, Paul:2024ujx}. As seen in Fig.~\ref{fig: events-summary2}, our quasicircular \imresigmahm{} analysis substantially rails against this $q = 1/6$ boundary, which can artificially suppress the quasicircular Bayesian evidence and bias $\logbayesfactor{}$ upward. To this end, exploiting the modularity of \imresigmahm{}, we could replace \nrsur{} with \texttt{SEOBNRv5HM}~\citep{Pompili:2023tna} as the merger-ringdown piece (labeled \imresigmahm{}\texttt{+EOB} in Fig.~\ref{fig: GW200208-LVK-comparison}), extending its coverage down to $q \ge 1/10$. The eccentric \imresigmahm{}\texttt{+EOB} posteriors (light blue) closely reproduce the default \imresigmahm{} inference, retaining the $e_{10} \simeq 0.3$ peak and low $\chieff{}$ while admitting only a minor tail below $q = 1/6$. 
However, we leave a detailed investigation with this extended-mass-ratio model to future work.

\paragraph{GW190620.}
\begin{figure}
    \centering
    \includegraphics[width=\columnwidth]{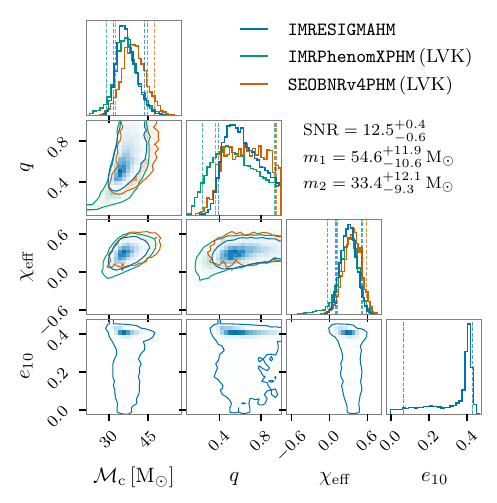}
    \caption{Same as Fig.~\ref{fig: GW200129-LVK-comparison}, but for GW190620, comparing eccentric \imresigmahm{} (\textit{blue}, isotropic spin prior) against public LVK \imrphenomxphm{} (\textit{green}) and \seobnrvfourphm{} (\textit{orange}) posteriors.
    }
    \label{fig: GW190620-LVK-comparison}
\end{figure}
\begin{figure}
    \centering
    \includegraphics[width=\columnwidth]{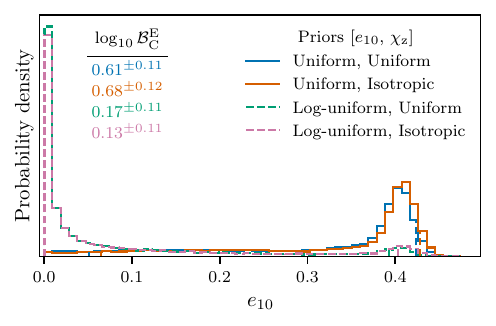}
    \caption{Same as Fig.~\ref{fig: GW200129-diff-priors}, but for GW190620, showing the severe suppression of the $e_{10} \simeq 0.40$ peak under the log-uniform eccentricity prior.
    }
    \label{fig: GW190620-diff-priors}
\end{figure}
This massive BBH event was observed by LIGO Livingston and Virgo with $\mathrm{SNR} \simeq 12$, and has previously been identified as an eccentric candidate in several studies~\citep{Romero-Shaw:2021ual, Gupte:2024jfe, McMillin:2025hof}.
Figure~\ref{fig: GW190620-LVK-comparison} compares eccentric \imresigmahm{} (isotropic spin prior) against the quasicircular LVK posteriors, recovering source-frame component masses $m_1 = 54.6^{+11.9}_{-10.6}\,\mathrm{M}_\odot$ and $m_2 = 33.4^{+12.1}_{-9.3}\,\mathrm{M}_\odot$, positive effective spin ($\chieff{} \simeq 0.3$), and mass ratio peaking around $q \simeq 0.55$--$0.65$, with a modest downward shift in $\chirpmass{}$ relative to \imrphenomxphm{} and \seobnrvfourphm{}. Under the uniform eccentricity prior ($e_{10} \in [0, 0.475]$), the eccentricity posterior exhibits a sharp, localized peak around $e_{10} \simeq 0.40$ atop a broad, flat low-eccentricity tail extending down to $e_{10} = 0$, yielding $\logbayesfactor{} = 0.61 ^{\pm 0.11}$ (uniform spin) and $\logbayesfactor{} = 0.68 ^{\pm 0.12}$ (isotropic spin; Fig.~\ref{fig: GW190620-diff-priors}). Adopting the log-uniform eccentricity prior concentrates nearly all posterior probability near $e_{10} \simeq 0$, severely suppressing the $e_{10} \simeq 0.40$ peak and reducing the log Bayes factor to uninformative levels of $\logbayesfactor{} = 0.17 ^{\pm 0.11}$ (uniform spin) and $\logbayesfactor{} = 0.13 ^{\pm 0.11}$ (isotropic spin), with minimal dependence on the spin prior.
By contrast, the maximum log-likelihood difference remains broadly consistent across all four prior choices at $\Delta \log_{10}\mathcal{L}_{\max} \simeq 2.95\text{--}3.32$, showing that the collapse of $\logbayesfactor{}$ to uninformative values under the log-uniform prior is primarily an Occam-factor penalty from the narrow $e_{10} \simeq 0.40$ peak.

\paragraph{GW190701.}
\begin{figure}
    \centering
    \includegraphics[width=\columnwidth]{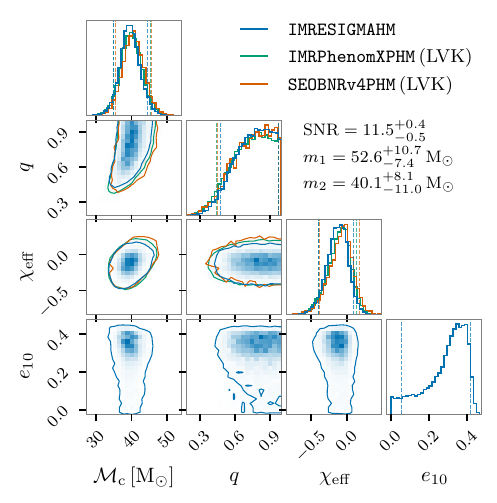}
    \caption{Same as Fig.~\ref{fig: GW200129-LVK-comparison}, but for GW190701, comparing eccentric \imresigmahm{} (\textit{blue}, isotropic spin prior) against public LVK \imrphenomxphm{} (\textit{green}) and \seobnrvfourphm{} (\textit{orange}) posteriors.
    }
    \label{fig: GW190701-LVK-comparison}
\end{figure}
\begin{figure}
    \centering
    \includegraphics[width=\columnwidth]{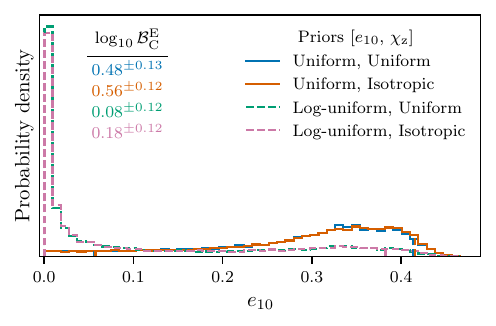}
    \caption{Same as Fig.~\ref{fig: GW200129-diff-priors}, but for GW190701, demonstrating the collapse of eccentric support under the log-uniform eccentricity prior.
    }
    \label{fig: GW190701-diff-priors}
\end{figure}
This system is another massive BBH event, detected across the three-detector LIGO-Virgo network with moderate $\mathrm{SNR} \simeq 11$, and has been found to be eccentric with moderate significance in various studies~\citep{Gupte:2024jfe, Planas:2025jny, Pompili:2026yxq}. 
Figure~\ref{fig: GW190701-LVK-comparison} compares our eccentric \imresigmahm{} results (isotropic spin prior) against the public LVK \imrphenomxphm{} and \seobnrvfourphm{} analyses~\citep{ligo_scientific_collaboration_and_virgo_2022_6477076}. \imresigmahm{} recovers source-frame component masses $m_1 = 52.6^{+10.7}_{-7.4}\,\mathrm{M}_\odot$ and $m_2 = 40.1^{+8.1}_{-11.0}\,\mathrm{M}_\odot$, a nearly equal mass ratio, and a mildly negative-to-zero effective spin $\chieff{} \simeq -0.1$, closely matching the results from both quasicircular LVK analyses. Under the uniform eccentricity prior ($e_{10} \in [0, 0.475]$), the $e_{10}$ posterior displays a broad peak around $e_{10} \simeq 0.32$--$0.35$ atop a persistent flat tail extending to $e_{10} = 0$, yielding modest Bayes factors of $\logbayesfactor{} = 0.48 ^{\pm 0.13}$ (uniform spin) and $\logbayesfactor{} = 0.56 ^{\pm 0.12}$ (isotropic spin; Fig.~\ref{fig: GW190701-diff-priors}). Because of this substantial low-eccentricity support, switching to the log-uniform eccentricity prior shifts most of the posterior density into a sharp spike near $e_{10} \simeq 0$ and suppresses the Bayes factor to inconclusive values of $\logbayesfactor{} = 0.08 ^{\pm 0.12}$ (uniform spin) and $\logbayesfactor{} = 0.18 ^{\pm 0.12}$ (isotropic spin). Additionally, GW190701 required glitch mitigation in LIGO Livingston~\citep{ligo_scientific_collaboration_and_virgo_2022_6477076}, and recent work~\citep{Gupte:2026whi} has found that the inferred eccentricity in this event is also sensitive to the glitch-mitigation procedure.
Across these four prior combinations, $\Delta \log_{10}\mathcal{L}_{\max}$ remains within $\simeq 2.41\text{-}2.71$, again confirming that the drop in $\logbayesfactor{}$ under the log-uniform prior is dominated by prior-volume suppression. 

Both GW190620 ($M \simeq 88\,\mathrm{M}_\odot$, $e_{10} \simeq 0.40$) and GW190701 ($M \simeq 93\,\mathrm{M}_\odot$, $e_{10} \simeq 0.35$) are high-mass, high-eccentricity candidates in which only a few inspiral cycles enter the sensitive band of detectors above $20\,\mathrm{Hz}$ and the merger-ringdown dominates the observed signal. 
Because \imresigmahm{} attaches a quasicircular \nrsur{} merger-ringdown to its eccentric inspiral, it assumes that the binary has radiated away virtually all its orbital eccentricity prior to this attachment~\citep{Paul:2024ujx}. 
To test this assumption directly, Fig.~\ref{fig: events-summary-ecc-trunc} filters the eccentric posteriors to retain only the samples whose eccentricity at the end of the attachment window satisfies $e_{\mathrm{end}}^{\rm insp} < 0.05$. In stark contrast to GW200129, GW191204\_17, and GW200208\_22, whose eccentricity posteriors remain essentially untouched by this filtering, it completely eliminates both the sharp $e_{10} \simeq 0.40$ peak in GW190620 and the broad $e_{10} \simeq 0.35$ peak in GW190701, leaving broad, uninformative posteriors extending below $e_{10} \lesssim 0.3$. 
This demonstrates that the apparent eccentricity signatures in these two events in our analyses are driven by templates that retain significant residual eccentricity at merger, beyond the regime in which a quasicircular merger-ringdown prescription is justified.
Consequently, our analyses cannot establish compelling evidence for either the quasicircular or the eccentric hypothesis in these events. While enforcing the validity condition of the merger-ringdown prescription renders the eccentricity posteriors uninformative, the high-eccentricity features recovered in the unfiltered analyses, together with independent indications of substantial eccentricity in these events, motivate further investigation of alternative hypotheses rather than a straightforward acceptance of the null quasicircular interpretation.
We therefore regard the eccentricity of both events as inconclusive within our current waveform framework.
Accurately probing this high-mass, high-eccentricity regime will require waveform models that consistently incorporate eccentric merger-ringdown dynamics (e.g.~\citep{Islam:2021mha, Nee:2025nmh, Islam:2026blk}; also see~\citep{McMillin:2025hof} which analyzes GW190620 with targeted eccentric NR simulations). 

\subsection{Events with Hints of Eccentricity but Inconclusive Bayes Factors}
\label{sec: inconclusive-eccentric}
\begin{figure*}
    \centering
    \includegraphics[width=\textwidth]{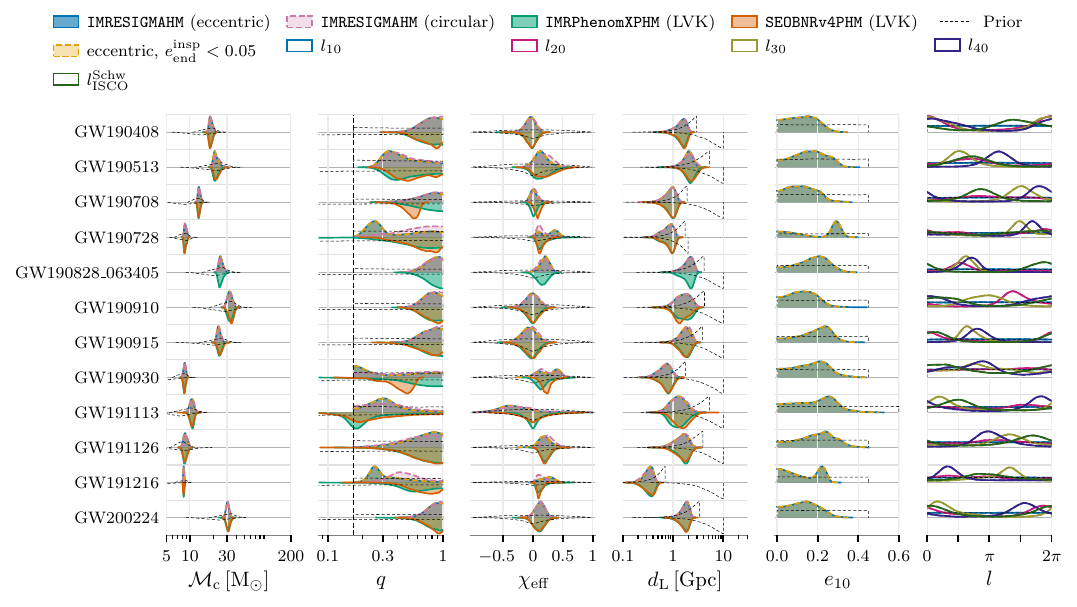}
    \caption{Same as Fig.~\ref{fig: events-summary-ecc-trunc}, showing events that retain eccentric posterior modes away from zero yet have inconclusive Bayes factors (cf.\ Fig.~\ref{fig: bayes-factors}). These modes persist even after removing high ending-inspiral eccentricity sample points (\textit{light orange distributions with dashed outlines})}
    \label{fig: events-summary-ecc-trunc-inconclusive}
\end{figure*}

\begin{figure*}
    \centering
    \includegraphics[width=\textwidth]{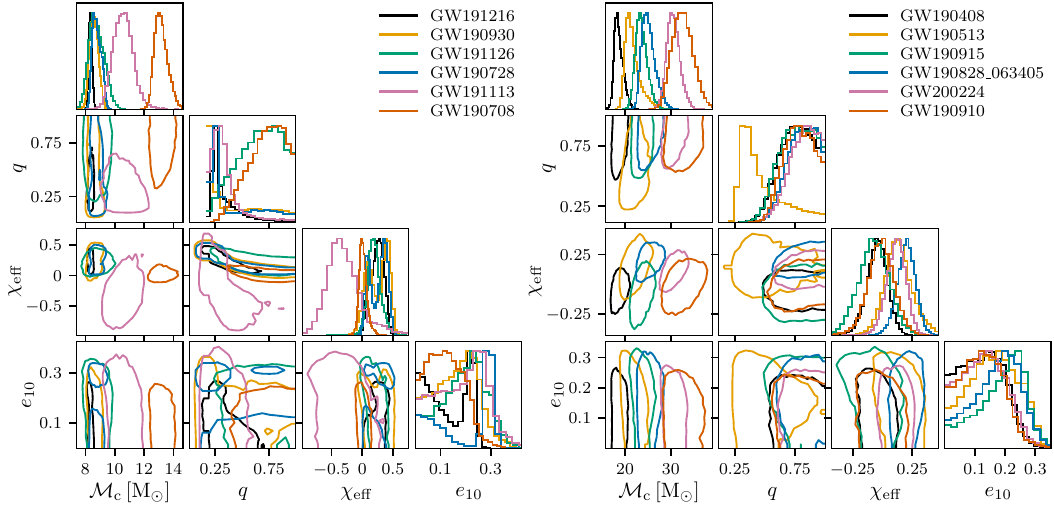}
    \caption{Two-dimensional 90\% credible regions and one-dimensional marginal posteriors of the source-frame chirp mass ($\chirpmass{}$), mass ratio ($q$), effective spin ($\chieff{}$), and eccentricity at $10$\,Hz ($e_{10}$) from the eccentric \imresigmahm{} analyses of the 12 events in Fig.~\ref{fig: events-summary-ecc-trunc-inconclusive}, shown separately for the low-mass (\textit{left}; $\chirpmass{} \lesssim 14\, \rm M_\odot$) and heavier (\textit{right}; $\chirpmass{} \simeq 18$-$35\, \rm M_\odot$) events.}
    \label{fig: eccentric-inconclusive-corner}
\end{figure*}

We also note 12 events shown in Figs.~\ref{fig: events-summary-ecc-trunc-inconclusive} and~\ref{fig: eccentric-inconclusive-corner}, whose eccentricity posteriors peak away from zero yet whose eccentric-to-quasicircular Bayes factors are inconclusive, $-0.18 \leq \logbayesfactor{} \leq 0.24$ (cf.\ Fig.~\ref{fig: bayes-factors}).
Unlike for GW190620 and GW190701 (cf. Sec.~\ref{sec: marginal-ecc-events}), these peaks persist after removing samples with high end-of-inspiral eccentricity $e_{\rm end}^{\rm insp} \geq 0.05$.
Their eccentric features therefore do not rely on samples for which the quasicircular merger-ringdown of \imresigmahm{} is unjustified.
Bayes factors close to unity are nonetheless expected for such posteriors, as although the posteriors of these events peak away from zero, they retain substantial support at $e_{10} = 0$.
Among these events, the results for GW190930 and GW191113 should be interpreted with caution, as their \imresigmahm{} posteriors rail against the model's $q = 1/6$ limit.

Figure~\ref{fig: eccentric-inconclusive-corner} shows how the eccentricity correlates with the other intrinsic parameters, separately for the low-mass ($\chirpmass{} \lesssim 14\, \rm M_\odot$; left panel) and heavier ($\chirpmass{} \simeq 18$-$35\, \rm M_\odot$; right panel) events.
For the low-mass events, whose signals complete many cycles in the sensitive band, the chirp mass is tightly constrained and nearly uncorrelated with $e_{10}$, whereas the mass ratio and effective spin follow the well-known degeneracy at fixed chirp mass, in which a lower $q$ is compensated by a larger $\chieff{}$~\citep{Cutler:1994ys, Poisson:1995ef, Baird:2012cu}.
Eccentricity extends this degeneracy. For instance, the eccentric modes of GW190728 ($e_{10} \simeq 0.28$) and GW191216 ($e_{10} \simeq 0.22$) lie predominantly at their unequal-mass, high-$\chieff{}$ end, whereas their near-circular modes extend to comparable masses and lower $\chieff{}$.
These correlations agree with the expectation that a quasicircular analysis of an eccentric signal infers more comparable masses than the true ones~\citep{Romero-Shaw:2021ual, OShea:2021faf, Favata:2021vhw} and allowing for eccentricity opens up more unequal masses.
The railing posterior of GW190930 follow the same pattern, with largest eccentricities supported only close to the $q = 1/6$ boundary.

For the heavier events, which complete fewer cycles in band, the eccentricity posteriors are broad, peaking at $e_{10} \simeq 0.12$-$0.23$ with support extending down to $e_{10} = 0$, and are only weakly correlated with the other parameters.
The most pronounced peaks occur for GW190828\_063405 ($e_{10} \simeq 0.20$) and GW190915 ($e_{10} \simeq 0.23$), whereas the posteriors of GW190408, GW190910, and GW200224, as well as that of the low-mass GW190708, rise only gently from $e_{10} = 0$ to broad maxima at $e_{10} \simeq 0.12$-$0.15$.
The mass-ratio posteriors favor comparable masses, except for that of GW190513, which peaks at $q \simeq 0.35$, in line with the support for unequal masses in the LVK analyses~\citep{LIGOScientific:2020ibl, LIGOScientific:2021usb}.
Beyond a mild shift of $\chieff{}$ toward lower values at larger $e_{10}$ for some events (most clearly GW190915), reminiscent of the anticorrelation found for GW191204\_17 (cf.\ Fig.~\ref{fig: GW191204_17-LVK-comparison}), we find no systematic trend.
Consequently, the eccentric and quasicircular \imresigmahm{} posteriors of these events are nearly indistinguishable, apart from a slight shift in $\chieff{}$ for GW190513 (Fig.~\ref{fig: events-summary-ecc-trunc-inconclusive}), and both broadly agree with the LVK results.
As for the eccentric candidates, the mean anomaly of several of these events (e.g., GW190513, GW190728, GW190828\_063405, GW190915, and GW191216) develops peaks when evolved to $30$--$40$\,Hz, as discussed in Sec.~\ref{sec: mean-anomaly-measurement}.

We also note that GW190513 and GW191113 required glitch mitigation in LIGO Livingston and LIGO Hanford data, respectively.
As GW200129 illustrates, such issues can affect eccentricity inference, and these events would merit similar robustness tests before their eccentric features are interpreted.
To summarize, while these events do not provide conclusive evidence for eccentricity, their persistent eccentric posterior features make them interesting candidates for further investigation through dedicated robustness tests.

\subsection{Spin-Precessing Eccentric Inference of GW200129 and GW191204\_17 with \texttt{TEOBResumS-Dal\'i}}
\label{sec:teobresums}

Of the five candidates exceeding our initial Bayes-factor threshold, only GW200129 and GW191204\_17 yield $\logbayesfactor{} \geq 1$, thus strongly favoring eccentricity~\citep{jeffreys1998theory}. Because \imresigmahm{} restricts BH spins to be aligned with the orbital angular momentum, unmodeled spin-induced orbital precession in these two primary candidates could in principle bias their inferred orbital eccentricity~\citep{Romero-Shaw:2022fbf, Xu:2022zza, Divyajyoti:2025cwq, Tibrewal:2026jci}. To test whether the evidence for eccentricity in GW200129 and GW191204\_17 persists when orbital eccentricity and spin precession are modeled simultaneously, we perform supplementary PE analyses using the eccentric, spin-precessing effective-one-body waveform model \texttt{TEOBResumS-Dal\'i}~\citep{Chiaramello:2020ehz, Nagar:2024dzj, Nagar:2024oyk, Gamba:2025qfg}. These runs adopt the same data settings as our main analyses in Secs.~\ref{sec: GW200129} and~\ref{sec: GW191204_17}.

\begin{figure*}[t]
    \centering
    \includegraphics[width=0.49\textwidth]{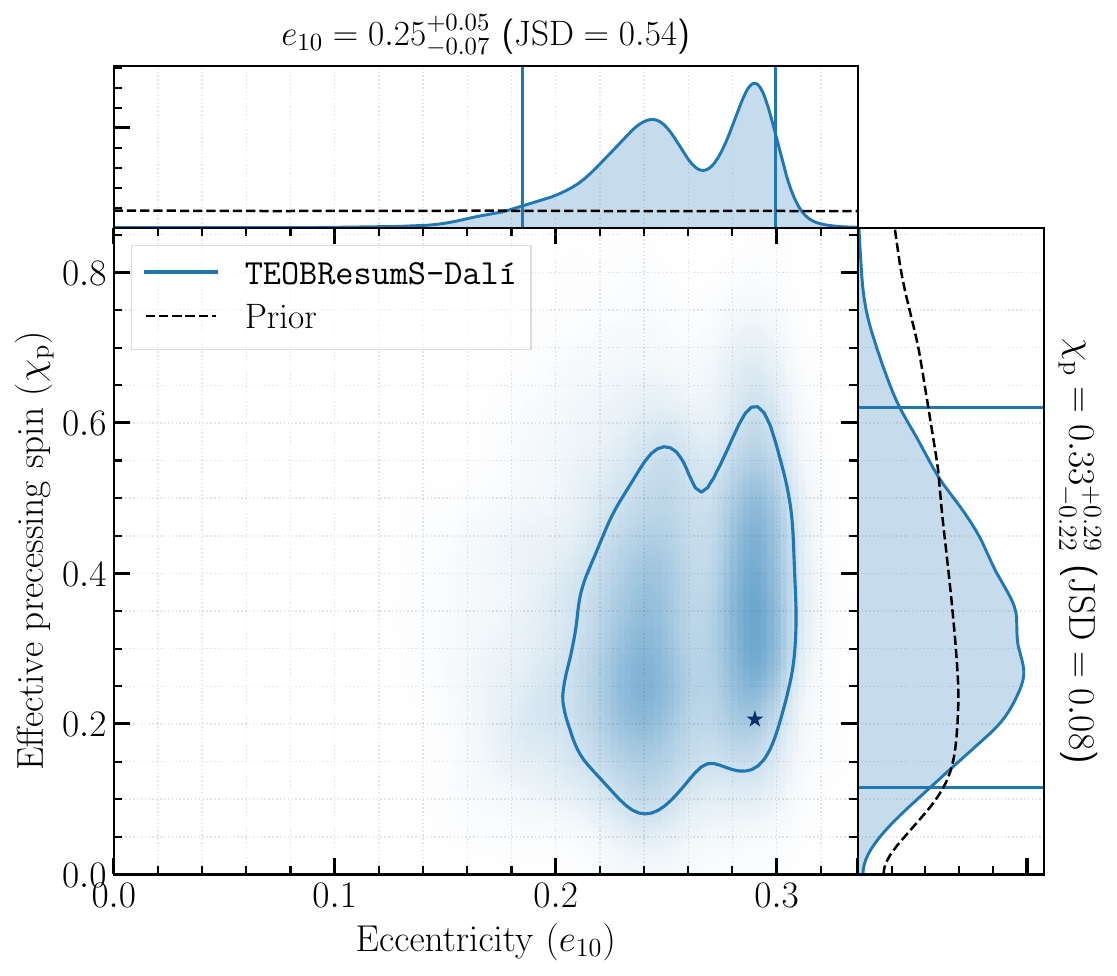}
    \hfill
    \includegraphics[width=0.49\textwidth]{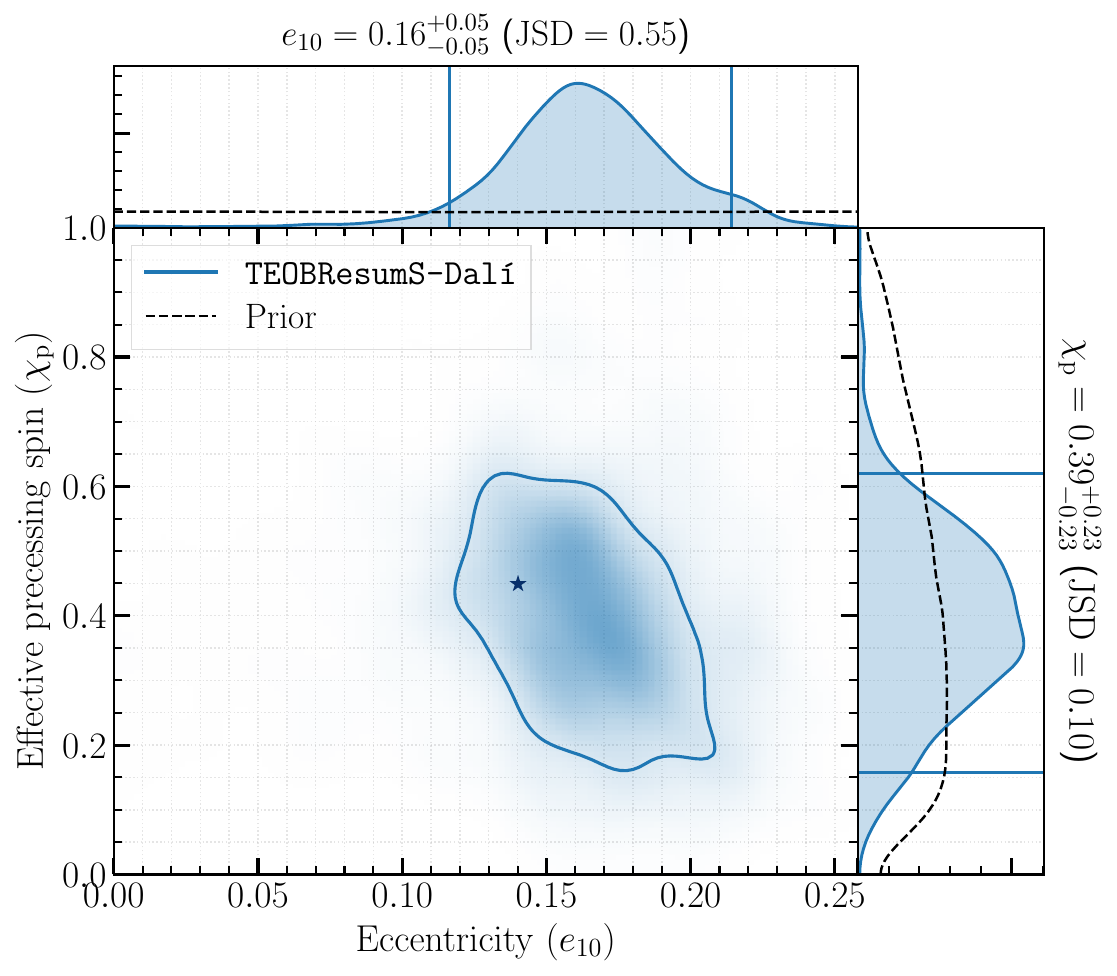}
    \caption{Joint two-dimensional posterior distributions of the eccentricity at a reference orbit-averaged frequency of $10\,\mathrm{Hz}$ ($e_{10}$) and effective precession spin ($\chi_{\mathrm{p}}$) recovered with the eccentric, spin-precessing model \texttt{TEOBResumS-Dal\'i} for GW200129 (left) and GW191204\_17 (right). Solid blue contours indicate the $90\%$ credible regions, and stars denote the maximum-likelihood samples. The top and right sub-panels show the corresponding one-dimensional marginalized posteriors (blue) alongside the priors (dashed black curves), with the medians, equal-tailed $90\%$ credible intervals, and Jensen--Shannon divergences (JSD, in bits) relative to the priors quoted in the titles.}
    \label{fig:teobresums_ecc_chip}
\end{figure*}

\begin{figure*}
    \centering
    \includegraphics[width=0.49\textwidth]{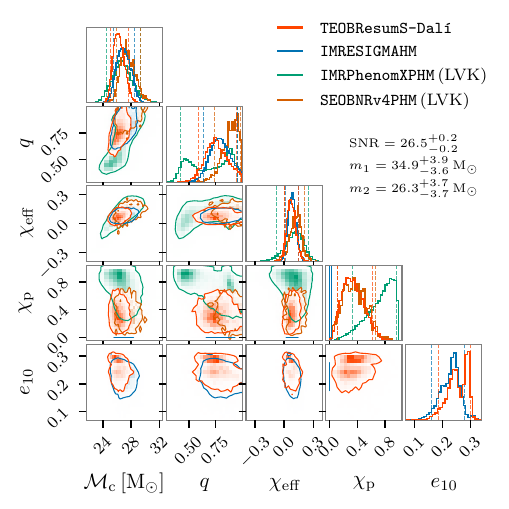}
    \hfill
    \includegraphics[width=0.49\textwidth]{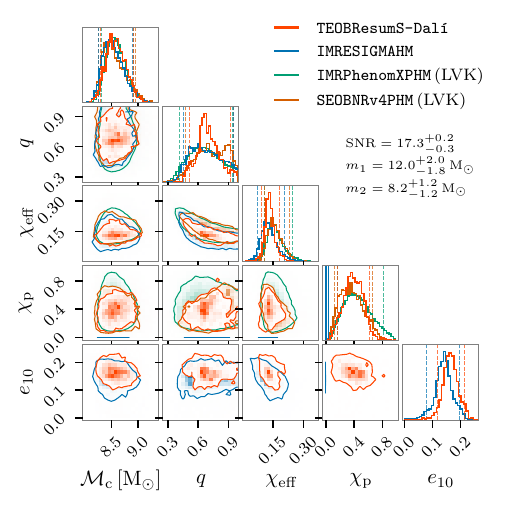}
    \caption{Comparison of posterior distributions obtained with the eccentric, spin-precessing model \texttt{TEOBResumS-Dal\'i} (red-orange) against our eccentric, aligned-spin \texttt{IMRESIGMAHM} results (blue) and the public quasicircular, spin-precessing LVK results from \texttt{IMRPhenomXPHM} (green) and \texttt{SEOBNRv4PHM} (brown) for GW200129 (left) and GW191204\_17 (right). All analyses shown here employ an isotropic prior on the dimensionless spin vectors (or its induced projection on $\chi_{i,z}$ for \texttt{IMRESIGMAHM}). Contours and vertical dashed lines denote the $90\%$ credible regions, and the network SNR and source-frame component masses quoted in each panel correspond to the \texttt{TEOBResumS-Dal\'i} recovery.}
    \label{fig:teobresums_comparison}
\end{figure*}

We note, however, that \texttt{TEOBResumS-Dal\'i} omits mode asymmetries between $+m$ and $-m$ multipoles in the co-precessing frame, which can affect the measurement of spin-induced orbital precession~\citep{Kolitsidou:2024vub, Estelles:2025zah}.
Given the high computational cost of eccentric, spin-precessing inference, we work with a single prior configuration for spins and eccentricity: an isotropic prior on the full dimensionless spin vectors (and its induced projection onto the aligned-spin components for the aligned-spin comparison runs) paired with a uniform prior on eccentricity. To isolate the evidence for orbital eccentricity within each spin sector, we compute $\log_{10}\mathcal{B}^{\mathrm{E}}_{\mathrm{C}}$ by comparing the eccentric hypothesis against the quasicircular hypothesis under the same spin prescription, that is, aligned-spin eccentric versus aligned-spin quasicircular ($\log_{10}\mathcal{B}^{\mathrm{E,aligned}}_{\mathrm{C,aligned}}$), and precessing-spin eccentric versus precessing-spin quasicircular ($\log_{10}\mathcal{B}^{\mathrm{E,prec}}_{\mathrm{C,prec}}$). The resulting inferred parameters and Bayes factors are summarized in Table~\ref{tab:teobresums_bf} and illustrated in Figs.~\ref{fig:teobresums_ecc_chip} and~\ref{fig:teobresums_comparison}.

For GW200129 (left panels of Figs.~\ref{fig:teobresums_ecc_chip} and~\ref{fig:teobresums_comparison}), \texttt{TEOBResumS-Dal\'i} recovers decisive support (on Jeffreys' scale~\cite{Jeffreys:1939xee}) for non-zero eccentricity against the corresponding quasicircular baselines, yielding $\log_{10}\mathcal{B}^{\mathrm{E}}_{\mathrm{C}} = 4.83 ^{\pm 0.15}$ (aligned-spin) and $\log_{10}\mathcal{B}^{\mathrm{E}}_{\mathrm{C}} = 4.77 ^{\pm 0.15}$ (precessing-spin), with $e_{10} = 0.25^{+0.05}_{-0.07}$ ($0.24^{+0.06}_{-0.05}$ for aligned spins), leaving the eccentric support unchanged within statistical uncertainties when spin precession is allowed. Notably, the precessing \texttt{TEOBResumS-Dal\'i} eccentricity posterior exhibits a bimodal structure (consistent with \cite{Chiaramello:2025bhi}) with peaks near $e_{10} \simeq 0.24$ and $e_{10} \simeq 0.29$, and its maximum-likelihood sample lies in the upper mode ($e_{10} = 0.29$, $\chi_{\mathrm{p}} = 0.21$). Our predominantly unimodal \texttt{IMRESIGMAHM} posterior ($e_{10} = 0.23^{+0.05}_{-0.07}$) coincides closely with the lower-eccentricity mode, whereas the upper mode mirrors the secondary peak near $e_{10} \simeq 0.31$ seen in our LIGO-Livingston-only \texttt{IMRESIGMAHM} analysis (left panel of Fig.~\ref{fig: GW200129-diff-datasets}, Sec.~\ref{sec: GW200129}). Moreover, when both eccentricity and spin precession are permitted, \texttt{TEOBResumS-Dal\'i} suppresses the high-$\chi_{\mathrm{p}}$ ($\chi_{\mathrm{p}} \gtrsim 0.8$), asymmetric-mass ($q \simeq 0.5$) mode favored by quasicircular \texttt{IMRPhenomXPHM}. Instead, it recovers a nearly equal-mass binary ($q = 0.76^{+0.19}_{-0.17}$), in close agreement with \texttt{IMRESIGMAHM} and \texttt{SEOBNRv4PHM}, alongside moderate, prior-dominated precession ($\chi_{\mathrm{p}} = 0.33^{+0.29}_{-0.22}$, $\mathrm{JSD} = 0.08\;\mathrm{bits}$ relative to the prior, versus $0.54\;\mathrm{bits}$ for $e_{10}$) similar to that of \texttt{SEOBNRv4PHM}, a behavior that may also partly reflect the omission of co-precessing mode asymmetries, which are shown to be essential for capturing the strong precession of GW200129 in quasicircular analyses~\citep{Hannam:2021pit, Ghosh:2023mhc, Kolitsidou:2024vub}.
Nevertheless, comparing the eccentric, aligned-spin \texttt{TEOBResumS-Dal\'i} model directly against its quasicircular, spin-precessing counterpart yields $\log_{10}\mathcal{B}^{\mathrm{E,aligned}}_{\mathrm{C,prec}} = 4.73 ^{\pm 0.15}$, confirming that the waveform modulations in GW200129 are far better explained by orbital eccentricity than by spin precession alone (subject to the sub-$50\,\mathrm{Hz}$ LIGO Livingston data-quality caveats discussed in Sec.~\ref{sec: GW200129}).

\begin{table*}
    \caption{Recovered eccentricity at $10\,\mathrm{Hz}$ ($e_{10}$, quoting posterior medians and $90\%$ credible intervals) and eccentric-to-quasicircular log Bayes factors ($\log_{10}\mathcal{B}^{\mathrm{E}}_{\mathrm{C}}$) for GW200129 and GW191204\_17 obtained with \texttt{TEOBResumS-Dal\'i} under aligned-spin and precessing-spin configurations (using isotropic spin priors and uniform eccentricity priors), alongside our \imresigmahm{} values for reference. In each row, $\log_{10}\mathcal{B}^{\mathrm{E}}_{\mathrm{C}}$ compares the eccentric model against the quasicircular model within the same spin configuration (aligned-spin or precessing-spin).}
    \label{tab:teobresums_bf}
    \begin{ruledtabular}
    \begin{tabular}{lcccc}
        & \multicolumn{2}{c}{GW200129} & \multicolumn{2}{c}{GW191204\_17} \\
        \cline{2-3} \cline{4-5}
        Waveform Model & $e_{10}$ & $\log_{10}\mathcal{B}^{\mathrm{E}}_{\mathrm{C}}$ & $e_{10}$ & $\log_{10}\mathcal{B}^{\mathrm{E}}_{\mathrm{C}}$ \\
        \hline
        \texttt{IMRESIGMAHM} (aligned-spin) & $0.23^{+0.05}_{-0.07}$ & $3.50^{\pm 0.15}$ & $0.14^{+0.05}_{-0.06}$ & $1.00^{\pm 0.14}$ \\
        \texttt{TEOBResumS-Dal\'i} (aligned-spin) & $0.24^{+0.06}_{-0.05}$ & $4.83^{\pm 0.15}$ & $0.18^{+0.05}_{-0.06}$ & $1.21^{\pm 0.14}$ \\
        \texttt{TEOBResumS-Dal\'i} (precessing-spin) & $0.25^{+0.05}_{-0.07}$ & $4.77^{\pm 0.15}$ & $0.16^{+0.05}_{-0.05}$ & $1.38^{\pm 0.14}$ \\
    \end{tabular}
    \end{ruledtabular}
\end{table*}

For GW191204\_17 (right panels of Figs.~\ref{fig:teobresums_ecc_chip} and~\ref{fig:teobresums_comparison}), \texttt{TEOBResumS-Dal\'i} likewise recovers $e_{10} = 0.16^{+0.05}_{-0.05}$ when spin precession is included (and $0.18^{+0.05}_{-0.06}$ in the aligned-spin case), in close agreement with both our \texttt{IMRESIGMAHM} measurement ($e_{10} = 0.14^{+0.05}_{-0.06}$) and the $e_{20}\simeq 0.07$ ($e_{10}\simeq 0.15$) posterior peak reported in earlier analyses with \texttt{SEOBNRv5EHM} and \texttt{TEOBResumS-Dal\'i} (\cite{Zeeshan:2026pga, Malagon:2026uev}; cf.\ Sec.~\ref{sec: GW191204_17}), while remaining bounded well away from zero. Correspondingly, the eccentric hypothesis remains strongly favored over its quasicircular counterpart within each spin configuration, yielding $\log_{10}\mathcal{B}^{\mathrm{E}}_{\mathrm{C}} = 1.21 ^{\pm 0.14}$ (aligned-spin) and $1.38 ^{\pm 0.14}$ (precessing-spin) that are consistent within statistical uncertainties (cf. Table~\ref{tab:teobresums_bf}). Moreover, comparing the eccentric, aligned-spin model directly against the quasicircular, spin-precessing baseline within \texttt{TEOBResumS-Dal\'i} still yields strong support for eccentricity ($\log_{10}\mathcal{B}^{\mathrm{E,aligned}}_{\mathrm{C,prec}} = 1.03 ^{\pm 0.14}$), showing that spin precession alone cannot account for the signal modulations. 
However, the joint $(e_{10}, \chi_{\mathrm{p}})$ posterior (right panel of Fig.~\ref{fig:teobresums_ecc_chip}), where $\chi_{\mathrm{p}}$ denotes the effective precession spin parameter~(see Eq.~\eqref{eq:chi_p}; \cite{Schmidt:2014iyl, Hannam:2013oca}), displays a mild anti-correlation (Spearman rank correlation coefficient $\rho_{\mathrm{s}} = -0.28$), reflecting the partial trade-off between eccentric and precessional waveform modulations~\citep{Romero-Shaw:2022fbf, Divyajyoti:2025cwq}, with the maximum-likelihood sample lying at $(e_{10}, \chi_{\mathrm{p}}) \simeq (0.14, 0.45)$. 
Crucially, $e_{10}$ remains bounded away from zero across the entire supported range of $\chi_{\mathrm{p}}$. Furthermore, $\chi_{\mathrm{p}}$ itself is only weakly informed ($\chi_{\mathrm{p}} = 0.39^{+0.23}_{-0.23}$, with a Jensen--Shannon divergence of $0.11\;\mathrm{bits}$ relative to the prior on $\chi_{\mathrm{p}}$ induced by the isotropic spin prior, compared with $0.56\;\mathrm{bits}$ for $e_{10}$), with the data primarily ruling out large precession ($\chi_{\mathrm{p}} \gtrsim 0.6$).
While $\mathcal{M}_{\rm c}$, $q$, and $\chi_{\mathrm{eff}}$ remain consistent across all four waveform models (see right panel of Fig.~\ref{fig:teobresums_comparison}), the broad $\chi_{\mathrm{p}}$ posterior indicates that the data only weakly constrain the degree of spin precession. Furthermore, the maximum-likelihood configuration has $\chi_{\mathrm{p}} \simeq 0.45$, suggesting that a moderately precessing configuration can also provide a good fit to the data. 
Because \texttt{TEOBResumS-Dal\'i} omits co-precessing frame mode asymmetries, whose exclusion is known to suppress signatures of spin precession~\citep{Kolitsidou:2024vub, Ghosh:2023mhc}, the data may even permit stronger precession than captured here.
Thus, the possibility that GW191204\_17 is a \textit{mildly precessing, eccentric binary} cannot be ruled out, motivating dedicated follow-up studies with more robust waveform models and additional consistency checks to better characterize the source.

Across both events, \texttt{TEOBResumS-Dal\'i} yields larger $\log_{10}\mathcal{B}^{\mathrm{E}}_{\mathrm{C}}$ values than \texttt{IMRESIGMAHM} even in the aligned-spin case: more substantially for GW200129 ($3.50 \to 4.83$, despite nearly identical $e_{10}$ medians and a slightly lower recovered network SNR of $26.5$ versus $27.2$) and modestly for GW191204\_17 ($1.00 \to 1.21$).
This offset well exceeds nested-sampling uncertainties and arises primarily from intrinsic waveform-modeling systematics between \texttt{TEOBResumS-Dal\'i} and \texttt{IMRESIGMAHM}, specifically between the EOB treatment of eccentric plunge-merger-ringdown dynamics in the former and the quasicircular NR-surrogate hybridization in the latter, alongside differences in how initial eccentricity $e_{10}$ is parameterized across the two frameworks. Nevertheless, across both waveform families, including spin precession neither accounts for the apparent eccentric modulations nor substantially alters the inferred eccentricity in GW200129 and GW191204\_17, indicating that unmodeled spin precession plays at most a subdominant role in eccentricity evidence, though future analyses incorporating co-precessing mode asymmetries will be valuable to fully resolve any residual precession-eccentricity trade-offs.

\section{Dependence of mean anomaly measurement on frequency of definition}
\label{sec: mean-anomaly-measurement}
\begin{figure*}
    \centering
    \includegraphics[width=\textwidth]{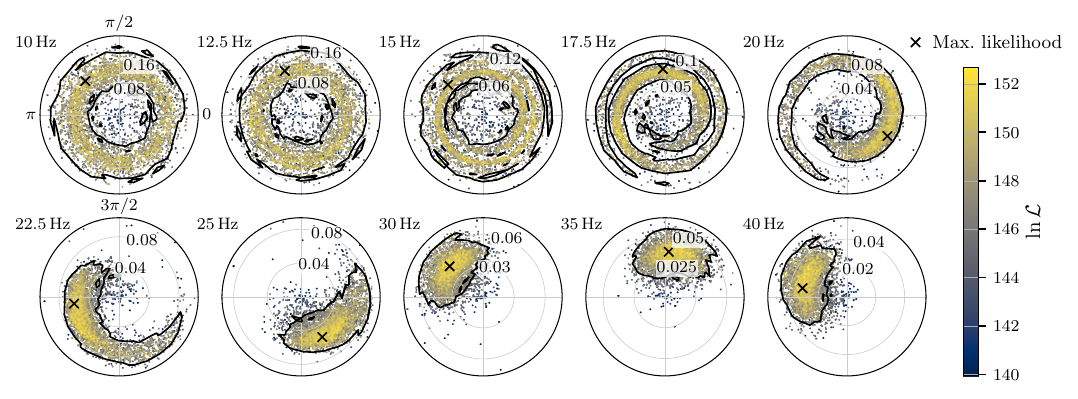}
    \caption{Joint eccentricity and mean anomaly posteriors of the eccentric candidate GW191204\_17, defined at different frequencies. The radial and azimuthal coordinates denote eccentricity and mean anomaly, respectively, and the radial scale differs between panels, following the decay of the eccentricity.
    The posteriors were obtained at a reference frequency of $10$ Hz, and evolved to higher frequencies using \imresigmahm{}'s orbital dynamics. The samples are colored by their log-likelihood values, with the maximum-likelihood point labeled by a \textit{cross}, and the \textit{black contours} enclose the 90\% credible regions. 
    The mean anomaly is largely unconstrained between $10$ and $20$\,Hz and becomes progressively better constrained at higher frequencies, as the angular extent of the contours decreases. The radial extent of the contours, in contrast, shrinks roughly in proportion to the eccentricity itself (note the varying radial scale in different plots), so the fractional uncertainty in eccentricity changes little (cf.\ Fig.~\ref{fig: el-evolution-diagnostics}).
    }
    \label{fig: el-evolution}
\end{figure*}
We find that the choice of frequency at which the mean anomaly is defined strongly affects how well it can be inferred in eccentric Bayesian parameter estimation analyses. Figures~\ref{fig: events-summary1} and~\ref{fig: events-summary2} show the posterior on $l$ at the reference frequency of our analysis, $f_{\rm ref} = 10$\,Hz ($l_{10}$), together with the posteriors obtained by evolving each posterior sample with \imresigmahm{}'s orbital dynamics to $f = 20$, $30$ and $40$\,Hz, and to the Schwarzschild ISCO frequency ($l_{20}$, $l_{30}$, $l_{40}$ and $l_{\rm ISCO}^{\rm Schw}$). For every event in the catalog, $l_{10}$ is largely indistinguishable from its uniform prior. This includes even our eccentric candidates GW200129, GW191204\_17, GW200208\_22, GW190620, and GW190701, whose eccentricity posteriors significantly exclude zero. However, when the same samples are evolved to higher frequencies, the mean-anomaly posteriors of many events develop clear peaks. This structure is most pronounced at $30$ and $40$\,Hz, weaker at $20$\,Hz, and broadens again at the Schwarzschild ISCO frequency. For our eccentric candidates GW200129, GW191204\_17, GW200208\_22, GW190620, and GW190701, the sharpest peaks occur in $l_{30}$. The frequency at which $l$ is best constrained varies from event to event, and is listed for each event (with a least count of $5$ Hz) along with the corresponding mean anomaly in Table~\ref{tab: properties}.
Conversely, for events whose eccentricity posteriors are tightly confined to small values (e.g., GW190412, GW190426\_19, GW190521\_03, GW200220\_06), $l$ remains uninformative at all frequencies. This is expected because the periapsis becomes undefined in the quasicircular limit, rendering the mean anomaly unmeasurable and degenerate with the reference orbital phase.
\begin{figure}
    \centering
    \includegraphics[width=\columnwidth]{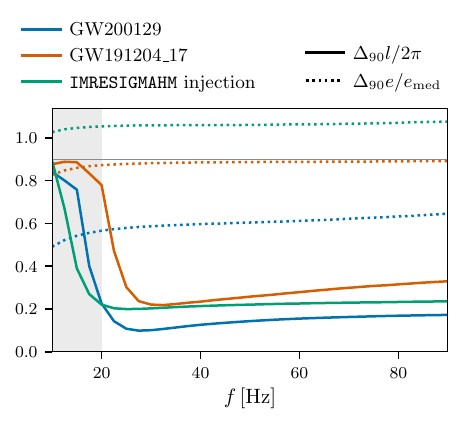}
    \caption{
    Diagnostic summary statistics of the mean anomaly and eccentricity posteriors as functions of the frequency ($f$) at which they are defined, for GW200129 (\textit{blue}), GW191204\_17 (\textit{orange}), and the eccentric--spinning \imresigmahm{} injection of Sec.~\ref{sec: injections} (\textit{green}). \textit{Solid lines} show the length of the shortest single arc (allowed to wrap through $l = 0 \equiv 2\pi$) of the circle that contains 90\% of the mean anomaly posterior samples, $\Delta_{90}l$, in units of $2\pi$. \textit{Dotted lines} show the fractional width of the 90\% credible interval of the eccentricity, $\Delta_{90}e/e_{\rm med}$, where $e_{\rm med}$ is the median eccentricity. The \textit{gray horizontal line} marks $\Delta_{90}l/2\pi = 0.9$, the value for an unconstrained, uniform mean anomaly distribution. The \textit{gray band} marks frequencies below the low-frequency cutoff of the analyses, $f_{\rm low}=20$\,Hz (cf. Sec.~\ref{sec: pe-setup}). All posteriors were obtained at $f_{\rm ref} = 10$\,Hz and evolved to higher frequencies in steps of $2.5$ Hz with \imresigmahm{}'s orbital dynamics.
    }
    \label{fig: el-evolution-diagnostics}
\end{figure}

To illustrate this effect further, we consider GW191204\_17, one of the new eccentric candidates for which we find substantial evidence for eccentricity in our study, with total mass $M\simeq 20\,\rm{M_\odot}$, and an eccentricity $e_{10} \simeq 0.14$ at $10$ Hz. Since mean anomaly is an angle, we show the joint eccentricity and mean anomaly posteriors in polar coordinates in Figure~\ref{fig: el-evolution}, with the radial and angular coordinates denoting eccentricity and mean anomaly, respectively. The radial scale differs between panels for better visibility of the mean anomaly extent of the posteriors. The contours enclose the 90\% credible regions, and the samples are colored by their log-likelihood values. We find that mean anomaly is completely unconstrained at $10$ Hz. As we move to higher frequencies, we observe that the smeared-out high-likelihood regions at $10$ Hz begin to ``unwind" in mean anomaly (i.e., in the azimuth) to develop a spiral structure in the $15$-$20$ Hz range\footnote{This same spiral structure would appear as multiple wrapped bands of high-likelihood regions when the eccentricity and mean anomaly are represented in conventional Cartesian coordinates.}, and finally settle into confined azimuthal sectors at higher frequencies. Note that the mean anomaly remains fairly unconstrained even at 20 Hz, which is the analysis starting frequency. Additionally, we also note the expected decay of eccentricity with frequency (note the varying radial scale in different plots).

We attribute this behavior to the nature of $l$. Unlike eccentricity, which decays slowly and monotonically with frequency, mean anomaly is a rapidly advancing orbital angle. The data constrain $l$ through the eccentricity-induced modulations of the signal at the frequencies where most of its SNR accumulates. Referring this information to $10$\,Hz, below the sensitive band of the LVK detectors as well as the low-frequency cutoff of the analyzed data (i.e., $f_{\rm low} = 20\, \rm{Hz}$; cf. Sec.~\ref{sec: pe-setup}), requires propagating it across all the radial orbits completed in between. Their number depends on the masses, spins, and eccentricity, and the uncertainties in these parameters can spread the accumulated mean anomaly over more than $2\pi$. This wraps the posterior around the circle and makes $l_{10}$ uninformative even when $l$ is well measured in band (read Figure~\ref{fig: el-evolution} from bottom-right to top-left). 
Therefore, \textit{a flat mean-anomaly posterior at a frequency outside the sensitive band \textit{does not} imply that the data carry no information about it.} 

We also note that a similar phenomenon has been studied in the literature for the measurement of in-plane spin angles in precessing systems, where they were shown to be measured best close to the merger, where the waveform is the most sensitive to variations in spins~\citep{Varma:2021csh, Farr:2014qka}. However, unlike precession, eccentricity of a binary decays as it inspirals, making the measurement of mean anomaly difficult at later times. Following~\citep{Varma:2021csh}, we also plot the mean anomaly measured at the Schwarzschild ISCO frequency for all the events in Figure~\ref{fig: events-summary1} and Figure~\ref{fig: events-summary2}, and find it to be less well constrained than at $30$ and $40$\,Hz.

To quantify the frequency at which these eccentric parameters are best constrained, we define the following diagnostic summary statistics. 
For mean anomaly, we compute the length of the shortest single arc (allowed to wrap through $l = 0 \equiv 2\pi$) of the circle that contains 90\% of its posterior samples, denoted by $\Delta_{90} l$. We quote it as a fraction of the circle, $\Delta_{90} l/2\pi$, which would be 0 for a perfectly measured $l$ and 0.9 for a completely unconstrained, uniform mean anomaly posterior.
For eccentricity, we compute the fractional width of its posteriors, $\Delta_{90}e/e_{\rm{med}}$, where $\Delta_{90}e$ is the width of the $90\%$ credible interval of the eccentricity posterior, and $e_{\rm{med}}$ denotes its median. 

Figure~\ref{fig: el-evolution-diagnostics} shows these quantities as functions of the frequency at which the posteriors are defined. It shows these results for two of our strongest eccentric candidates GW200129 (blue; $M^{\rm{det}}=71.4^{+2.3}_{-2.1} \rm{M_\odot}$, $e_{10}=0.23^{+0.04}_{-0.07}$) and GW191204\_17 (orange; $M^{\rm{det}}=22.8^{+1.4}_{-0.6} \rm{M_\odot}$ , $e_{10}=0.14^{+0.05}_{-0.07}$), as well as the eccentric-spinning \imresigmahm{} injection from Sec.~\ref{sec: injections} (green; $M^{\rm{det}}=74.9^{+1.7}_{-1.4} \rm{M_\odot}$, $e_{10}=0.09^{+0.04}_{-0.05}$). 
In all three cases, the mean anomaly is unconstrained at $10$\,Hz, where $\Delta_{90}l / 2 \pi$ is close to $0.9$ (gray line).
Moving to higher frequencies, $\Delta_{90}l$ decreases in the $10$-$20$ Hz band, below the low-frequency cutoff ($f_{\rm low} = 20\, \rm{Hz}$) of the analyses (gray band). This improvement therefore does not arise from data at these frequencies, but rather because the reference point simply moves closer to the frequencies at which $l$ is measured best, so fewer orbits separate the two. 
$\Delta_{90} l$ attains a minimum above $20$\,Hz and then starts to slowly rise again. The frequency of this minimum indicates where the data effectively pin down the radial phase. It is set by the competition between the decay of the eccentricity, which weakens the eccentricity-induced modulations at higher frequencies, and the accumulation of SNR as the signal sweeps through the sensitivity band of the detectors.
The \imresigmahm{} injection achieves it the earliest at $25$ Hz, followed by GW200129 at $27.5\,\rm Hz$, and GW191204\_17 at $32.5\,\rm{Hz}$.
On the other hand, we find the fractional width of the eccentricity posterior $\Delta_{90}e/e_{\rm{med}}$ does not change appreciably.
We leave a systematic study of these trends, and their dependence on the masses, spins, eccentricity, and SNR of the analyzed signals, for a future study.

A more constrained measurement of mean anomaly could be useful in several ways. For binaries with high eccentricity and/or high masses that may remain significantly eccentric by merger, mean anomaly would govern their near-merger phasing, and hence the merger dynamics. Therefore, its constrained measurement may lead to improved predictions of the merger remnant's mass, spin, and kick velocity~\citep{Radia:2021hjs, Nee:2025zdy, Ravichandran:2026iec}. Also, as seen in the bottom row of Fig.~\ref{fig: el-evolution}, defining mean anomaly at higher frequencies admits a simpler likelihood structure in the eccentricity-mean anomaly subspace, replacing the wrapped, spiral-shaped high-likelihood regions in $10-20$\,Hz with a compact, nearly unimodal one. Adopting a definition of mean anomaly where it is constrained the best can therefore ease the parameter space exploration of stochastic samplers, improving their convergence and leading to more computationally efficient sampling of the eccentric parameter space~\citep{Roulet:2022kot, Ramos-Buades:2023yhy, Roulet:2026mzz}.

\section{Discussion and Conclusions}
\label{sec: conclusion}
In this work, we performed a systematic Bayesian analysis of 82 BBH events from GWTC-3~\citep{LIGOScientific:2018mvr, LIGOScientific:2020ibl, LIGOScientific:2021usb, KAGRA:2021vkt} using \imresigmahm{}~\citep{Paul:2024ujx, esigmapy}, an aligned-spin, eccentric IMR waveform model incorporating higher-order spherical harmonic modes. Built by combining post-Newtonian, self-force, and black hole perturbation theory in the inspiral with the quasicircular NR surrogate \texttt{NRSur7dq4}~\citep{Varma:2019csw} for the plunge-merger-ringdown (PMR), \imresigmahm{} offers a modeling framework independent of the effective-one-body and phenomenological approximants used in prior catalog studies. Thus, in addition to providing a comprehensive eccentric analysis of black hole binaries from GWTC-3, it also serves as a crucial cross-check of previously existing eccentric analyses.  

Across the bulk of the catalog, the source properties inferred with \imresigmahm{} are broadly consistent with the public quasicircular LVK analyses. Furthermore, comparing eccentric and quasicircular \imresigmahm{}  runs reveals strong agreement for most events, demonstrating that including orbital eccentricity as a free parameter neither biases standard source parameters nor substantially inflates statistical uncertainties when eccentricity is absent or unmeasurable. Where noticeable discrepancies against the public LVK posteriors arise, they are primarily driven by three factors: (i) analyses hitting the $q \ge 1/6$ mass-ratio limit of validity of \imresigmahm{}, (ii) differences between our fiducial uniform prior placed on the aligned-spin components $\chi_{i,z}$ and the isotropic spin prior used by the LVK analyses (which concentrates prior weight near $\chi_{\mathrm{eff}} \simeq 0$), and (iii) waveform systematics, particularly in systems with spin-precession signatures such as GW191109 and GW200129, or in events which exhibit some eccentricity support away from zero in our analyses. 

We also report a significantly improved measurement of the mean anomaly, an angular orbital parameter that, together with eccentricity, characterizes an eccentric binary. 
We find that while mean anomaly remains largely unconstrained in our analyses when defined at the waveform initialization reference frequency of $10\,\mathrm{Hz}$, evolving the posterior samples to higher frequencies yields noticeably tighter constraints, highlighting \textit{the sensitivity of mean-anomaly inference to the choice of its frequency of definition}. Apart from providing a complete characterization of an eccentric binary, defining the mean anomaly at a frequency where it is better constrained can also simplify the likelihood structure in the eccentric subspace, potentially leading to improvements in the convergence and efficiency of stochastic samplers in traversing the high-dimensional eccentric binary parameter space in GW Bayesian parameter estimation analyses. 

Evaluating eccentric-to-quasicircular $\log_{10}$ Bayes factors ($\log_{10}\mathcal{B}^{\rm E}_{\rm C}$) across a subset of \NumCircEvents{} events, we find that 41 show no statistically significant support for either the eccentric or the quasicircular BBH hypothesis, two display substantial preference for a quasicircular binary, while five exhibit substantial to decisive evidence for eccentricity  ($\log_{10}\mathcal{B}^{\rm E}_{\rm C} \gtrsim 0.5$): GW200129 ($\log_{10}\mathcal{B}^{\rm E}_{\rm C} = 3.57 ^{\pm 0.15}$), GW191204\_17 ($1.06 ^{\pm 0.14}$), GW200208\_22 ($0.74 ^{\pm 0.11}$), GW190620 ($0.61 ^{\pm 0.11}$), and GW190701 ($0.48 ^{\pm 0.13}$). To further scrutinize these five candidates, we subjected each to prior-sensitivity checks, ensured their robustness against the late-inspiral circularization approximation of \imresigmahm{}, and performed targeted follow-up tests, finding: 
\begin{itemize}
\item \textbf{GW200129:} This event exhibits the strongest and most prior-robust eccentric signature ($e_{10} \simeq 0.23$), with an eccentricity evidence that remains largely consistent under the Eccentricity Consistency Test (ECT) and persists when spin precession is included simultaneously with orbital eccentricity using \texttt{TEOBResumS-Dal\'i} (Sec.~\ref{sec:teobresums}). However, this evidence relies heavily on LIGO Livingston data below $50\,\mathrm{Hz}$, the band affected by an overlapping instrumental glitch. 
While our targeted zero-noise injections demonstrate that a genuinely eccentric signal with GW200129-like parameters naturally exhibits the same sensitivity to sub-$50\,\mathrm{Hz}$ Livingston data, the overlap with the glitch prevents us from fully disentangling the eccentricity signature from potential residual data-quality artifacts.

\item \textbf{GW191204\_17:} We report the first substantial Bayesian evidence for eccentricity in this low-mass ($M \simeq 20\,{\rm M}_\odot$), high-SNR ($\rho_{\mathrm{net}} \simeq 17.7$) binary ($e_{10} = 0.14^{+0.05}_{-0.07}$), and identify it as a particularly promising new eccentric BBH candidate.
Owing to its low mass, it accumulates many early-inspiral cycles in the sensitive frequency bands of the detectors, where the imprints of eccentricity are the most prominent. 
Furthermore, its modest initial eccentricity also ensures late-inspiral circularization, placing it squarely within the regime where current IMR waveform models utilizing a quasicircular merger-ringdown are most reliable. 
We find that even under a conservative log-uniform eccentricity prior that heavily favors near-zero values, it retains substantial support for an eccentric merger ($\log_{10}\mathcal{B}^{\rm E}_{\rm C} \simeq 0.50$\text{--}$0.55$), while the maximum log-likelihood improvement over the corresponding quasicircular analyses remains virtually invariant across all four prior combinations ($\Delta\log_{10}\mathcal{L}_{\max} \simeq 2.43\text{--}2.58$), confirming that the peak goodness-of-fit is preserved. 
We also find that the inferred eccentricity remains consistent across different frequency bands of the analyzed data, passing our ECT over all the considered starting analysis frequencies.
We likewise verify with \texttt{TEOBResumS-Dal\'i} that accounting for spin precession leaves the eccentricity inference largely unchanged, while leaving open the possibility of a mildly precessing, eccentric system (Sec.~\ref{sec:teobresums}), as is generally expected for eccentric binaries given the spin--orbit misalignment in their dynamical assembly.
Combined with its glitch-free data quality, long inspiral, and substantial Bayesian support even under conservative eccentricity priors, these independent lines of evidence establish GW191204\_17 as a particularly promising new eccentric BBH candidate, warranting dedicated follow-up investigations.
Despite receiving comparatively little attention in earlier eccentric studies~\cite{Wang:2025yac, Zeeshan:2026pga, Malagon:2026uev}, our \imresigmahm{} analysis provides one of the first detailed eccentric Bayesian investigations of this system.
While this work was being finalized, we were made aware of an independent investigation that also identifies this event as an eccentric BBH candidate~\cite{Unai2026}, providing independent support for its eccentric interpretation.

\item \textbf{GW200208\_22:} This event displays moderate support for an eccentric ($e_{10} \simeq 0.30$), more symmetric ($q \gtrsim 0.4$), low-spin binary in place of the unequal-mass, high-$\chi_{\mathrm{eff}}$ mode favored by quasicircular models. Preliminary checks with our modular \texttt{IMRESIGMAHM+EOB} extension (using \texttt{SEOBNRv5HM} down to $q \ge 1/10$) confirm that the eccentric mode itself is unaffected by the $q = 1/6$ mass ratio limit of \imresigmahm{}. Having said that, the low SNR ($\simeq 8$), strong sensitivity to both spin and eccentricity priors, and railing of the quasicircular comparison run against the $q = 1/6$ limit our confidence for the eccentric hypothesis.

\item \textbf{GW190620 and GW190701:} Both are massive systems ($M \simeq 88$--$93\,M_\odot$) whose apparent eccentricities ($e_{10} \simeq 0.32$--$0.40$) collapse under a log-uniform eccentricity prior and vanish almost entirely when discarding samples with residual end-of-inspiral eccentricity $e_{\mathrm{end}}^{\mathrm{insp}} \ge 0.05$ (retaining only $\sim 26\%$ of posterior samples). Because \imresigmahm{} utilizes a quasicircular merger-ringdown piece, these signals lie outside the regime where the waveform model can be trusted, rendering their eccentricity claim weaker within our framework. They also motivate that GW waveform models be updated to capture the merger physics of binaries that retain non-negligible eccentricity near plunge.
\end{itemize}

Comparing our catalog findings against previous eccentric studies~\citep{Romero-Shaw:2021ual, Romero-Shaw:2022xko, Gupte:2024jfe, Planas:2025jny, Romero-Shaw:2025vbc, Pompili:2026yxq} underscores the critical role of cross-model validation. Four of our five candidates (GW200129, GW200208\_22, GW190620, and GW190701) overlap with previously reported eccentric candidates, corroborating the presence of eccentric features in their signals, while GW191204\_17 emerges as a compelling new candidate whose substantial Bayesian evidence for eccentricity is uncovered here for the first time. Conversely, six other previously claimed events yield uninformative Bayes factors in our analysis (including short-duration, high-mass systems such as GW190521\_03~\citep{LIGOScientific:2020iuh, LIGOScientific:2020ufj}, to which inspiral-only eccentricity prescriptions are inherently insensitive), although some retain support for eccentricity in their posteriors. The recovery of a common set of candidates across independent models strengthens their credibility, whereas remaining discrepancies reflect current waveform systematics. In particular, long-inspiraling, low-mass systems like GW191204\_17 circularize well before merger, providing clean probes of eccentricity for current IMR models. If confirmed, residual eccentricities of $e_{10} \sim 0.1$--$0.2$ in stellar-mass BBHs would challenge isolated binary evolution and point towards dynamical formation channels~\citep{Zevin:2021rtf, Romero-Shaw:2022xko}. 

Several developments would sharpen these results. They include: (i) eccentric, spin-precessing waveform models~\citep{Gamba:2024cvy, Albanesi:2025txj, Morras:2025nlp, Morras:2026fho, Alvaro-Diaz:2026acu, Gamboa:2026ybr} to break degeneracies in events such as GW200129 and GW191109; (ii) an eccentric plunge-merger-ringdown for massive binaries~\citep{Islam:2021mha, Nee:2025nmh, Islam:2026blk, McMillin:2025hof} capable of reliably probing massive, short-duration mergers such as GW190620, GW190701, and GW190521\_03; (iii) wider mass-ratio coverage, (iv) faster eccentric models for long-duration signals~\citep{Maurya:2025shc} to make full Bayesian inference tractable and enable deeper, comprehensive studies of low-mass events such as GW191204\_17 and the neutron star--black hole merger GW200105~\citep{Morras:2025xfu, Planas:2025plq, Jan:2025fps}, which accumulate eccentricity evidence over long inspirals and may offer the cleanest opportunities to measure it; and (v) joint inference of signals and glitches~\citep{Cheung:2026myt}.
These developments will be important as eccentric analyses expand to the fourth observing run~\citep{LIGOScientific:2025slb, LIGOScientific:2026wfs} and, eventually, to third-generation detectors~\citep{2017arXiv170200786A, Babak:2021mhe, Punturo:2010zz, Hild:2011np, LIGOScientific:2016wof, Reitze:2019iox}, which will significantly improve the prospects for robustly identifying eccentric binaries~\citep{Saini:2023wdk} and shed light on the formation pathways of compact binary coalescences.

\begin{acknowledgments} A. Maurya thanks Aditya Vijaykumar, Shasvath J. Kapadia, Md. Arif Shaikh, Sajad A. Bhat, Avinash Tiwari, Tejaswi Venumadhav Nerella, and Alexander H. Nitz for helpful discussions.
We also thank Srashti Goyal for LSC Publication \& Presentation review of this manuscript.
A. Maurya acknowledges the significant help in software troubleshooting from the existing chats on the \texttt{Bilby help} and \texttt{DI: help} channels over the LIGO Mattermost server. 
We thank the members of the Astrophysics \& Relativity group at the International Centre for Theoretical Sciences (ICTS) for valuable discussions. 
A. Maurya, A. Mishra, K.P., P.K., and S.M. acknowledge support of the Department of Atomic Energy, Government of India, under project no. RTI4019 at ICTS. K.P. also acknowledges the project ``Enabling Einstein Telescope" with file number OCENW.XL.23.106 of the research programme XL (formerly OC ENW-LARGE) which is (partly) financed by the Dutch Research Council (NWO) under the grant \href{https://doi.org/10.61686/SBOYK19267}{https://doi.org/10.61686/SBOYK19267}. 
A. Maurya is an Infosys Fellow supported by the Infosys Foundation and acknowledges the financial support from the Infosys-TIFR Leading Edge travel grant. 
P.K. acknowledges the support by the Ashok and Gita Vaish Early Career Faculty Fellowship at ICTS. 
CKM acknowledges the support of SERB’s Core Research Grant No. CRG/2022/007959.
Parts of this work were carried out during visits to the Institute for Computational and Experimental Research in Mathematics (ICERM) at Brown University; A. Maurya and P.K. gratefully acknowledge their financial support, with A. Maurya also acknowledging the support from the International Travel Support (ITS) scheme under the Anusandhan National Research Foundation (ANRF). 

This material is based upon work supported by NSF's LIGO Laboratory which is a major facility fully funded by the National Science Foundation.
Most of the computations for this work were performed on the Alice, SONIC, TETRIS, MARIO, and CONTRA clusters at ICTS, which are supported by the
Department of Atomic Energy, Government of India, under project no. RTI4013.
The authors are also grateful for computational resources provided by the LIGO Laboratory and supported by National Science Foundation Grants PHY-0757058 and PHY-0823459.

This research has made use of data or software obtained from the Gravitational Wave Open Science Center (gwosc.org), a service of the LIGO Scientific Collaboration, the Virgo Collaboration, and KAGRA. This material is based upon work supported by NSF's LIGO Laboratory which is a major facility fully funded by the National Science Foundation, as well as the Science and Technology Facilities Council (STFC) of the United Kingdom, the Max-Planck-Society (MPS), and the State of Niedersachsen/Germany for support of the construction of Advanced LIGO and construction and operation of the GEO600 detector. Additional support for Advanced LIGO was provided by the Australian Research Council. Virgo is funded, through the European Gravitational Observatory (EGO), by the French Centre National de Recherche Scientifique (CNRS), the Italian Istituto Nazionale di Fisica Nucleare (INFN) and the Dutch Nikhef, with contributions by institutions from Belgium, Germany, Greece, Hungary, Ireland, Japan, Monaco, Poland, Portugal, Spain. KAGRA is supported by Ministry of Education, Culture, Sports, Science and Technology (MEXT), Japan Society for the Promotion of Science (JSPS) in Japan; National Research Foundation (NRF) and Ministry of Science and ICT (MSIT) in Korea; Academia Sinica (AS) and National Science and Technology Council (NSTC) in Taiwan.

This work made use of the following software packages: \texttt{astropy} \citep{astropy:2013, astropy:2018, astropy:2022, astropy_10882679}, {\tt bilby}~\cite{bilby_paper, bilby_pipe_paper}, {\tt GWPy}~\citep{gwpy}, \texttt{Jupyter} \citep{2007CSE.....9c..21P, kluyver2016jupyter}, \texttt{matplotlib} \citep{Hunter:2007}, \texttt{numpy} \citep{numpy}, \texttt{python} \citep{python}, \texttt{scipy} \citep{2020SciPy-NMeth, scipy_10543017}, \texttt{corner} \citep{corner-Foreman-Mackey-2016, corner.py_7101954}, \texttt{Cython} \citep{cython:2011}, \texttt{dynesty} \citep{2020MNRAS.493.3132S, 2004AIPC..735..395S, article, dynesty_12537467}, \texttt{h5py} \citep{collette_python_hdf5_2014}, \texttt{LALSuite} \citep{lalsuite, swiglal}, \texttt{PESummary}~\citep{Hoy:2020vys}, \texttt{gw\_eccentricity}~\citep{Shaikh:2023ypz, Shaikh:2025tae}, \texttt{PyCBC} \citep{PyCBC_10013996}, and \texttt{sympy} \citep{sympy_12691504}.
Software citation information partly aggregated using \texttt{\href{https://flatironinstitute.github.io/software-citation-station/}{The Software Citation Station}} \citep{software-citation-station-paper, software-citation-station-zenodo}.

This document has LIGO preprint number {\tt LIGO-P2600649}.

\subsubsection*{AI Usage Declaration} \vspace{-4pt}
Generative AI tools, including Claude (Anthropic), ChatGPT (OpenAI), and Gemini (Google), were used to assist with selected aspects of code development and figure preparation as well as language editing. All AI-assisted text, code, and outputs were reviewed and validated by the authors, who take full responsibility for the scientific content, analyses, interpretation, and conclusions presented in this work.
\end{acknowledgments}

\section*{Data Availability} \vspace{-4pt}
The posterior samples from the eccentric and quasicircular \imresigmahm{} analyses presented in Figures~\ref{fig: events-summary1} and~\ref{fig: events-summary2} are publicly available in the accompanying data release~\citep{esigmahmv1-pe-zenodo}.

\appendix
\input{appendix}

\bibliography{references}

\end{document}

%% file: appendix.tex
\onecolumngrid

\section{Event Properties Summary} \vspace{-15pt}
\label{app:event_properties_summary}
\onecolumngrid
\begingroup
\footnotesize
\renewcommand{\arraystretch}{1.3}
\setlength{\LTcapwidth}{\textwidth}
\stepcounter{footnote}\edef\capfn{\arabic{footnote}}
\begin{longtable}{lcccccccccc}
\caption{Properties of the events inferred with \imresigmahm{} (cf. Figs.~\ref{fig: events-summary1} and~\ref{fig: events-summary2}). For the binary parameters, we quote the median and the 90\% credible interval (between the 5th and 95th percentiles). 
Component masses $m_1$ and $m_2$ are given in the source frame, $\chieff{}$ is the effective spin, $d_{\rm L}$ is the luminosity distance, and
$e_{10}$ is the eccentricity measured at $10$ Hz. We also report the corresponding gauge-independent eccentricity values $e_{10}^{\rm gw}$ at $10$~Hz, obtained using \texttt{gw\_eccentricity}~\citep{Shaikh:2023ypz, Shaikh:2025tae}\protect\footnotemark[\capfn]; the values are obtained using the \texttt{Amplitude} method and are reported only for events for which fewer than 2.5\% of the total posterior samples fail to be post-processed.
Since mean anomaly at 10 Hz ($l_{10}$) remains largely unconstrained for all the events, we instead report $l_{f_l}$, which is the mean anomaly defined at the frequency $f_l$ where it is best measured (cf. Sec.~\ref{sec: mean-anomaly-measurement}). Note that we only consider frequencies in steps of $5\,\rm Hz$ from $10$ Hz onward to find the best frequency of measurement $f_l$. The error bars on mean anomaly denote the boundaries of the shortest single arc (allowed to wrap through $l = 0 \equiv 2\pi$) of the circle that contains 90\% of its posterior samples (cf. Fig.~\ref{fig: el-evolution-diagnostics}); we do not report a mean anomaly measurement if it remains largely unconstrained.
$\rho_{\rm net}$ is the median network matched-filter SNR, and $\mathcal{B}^{\rm E}_{\rm C}$ is the eccentric-to-quasicircular Bayes factor. 
The events in which we find substantial evidence for eccentricity ($\logbayesfactor{} \geq 0.5$) are indicated in blue boldface font. Events claimed to be eccentric in earlier analyses~\citep{Wu:2020zwr, Romero-Shaw:2021ual, Romero-Shaw:2022xko, Romero-Shaw:2020thy, Gayathri:2020coq, Gamba:2021gap, Gupte:2024jfe, Planas:2025jny, Romero-Shaw:2025vbc, McMillin:2025hof, Zeeshan:2026pga, Malagon:2026uev, Lange:2026eqx, Pompili:2026yxq, McMillin:2026qiq} are marked with a dagger ($^\dagger$).
} 
\\
\label{tab: properties} \\
\toprule
Event name & $m_1\,[\rm{M_\odot}]$ & $m_2\,[\rm{M_\odot}]$ & $\chi_{\rm eff}$ & $d_{\rm L}\,[\rm{Gpc}]$ & $e_{10}$ & $e_{10}^{\rm GW}$ & $f_l\,[\rm{Hz}]$ & $l_{f_l}$ & $\rho_{\rm net}$ & $\log_{10}\mathcal{B}^{\rm E}_{\rm C}$\\
\midrule
\endfirsthead
\toprule
Event name & $m_1\,[\rm{M_\odot}]$ & $m_2\,[\rm{M_\odot}]$ & $\chi_{\rm eff}$ & $d_{\rm L}\,[\rm{Gpc}]$ & $e_{10}$ & $e_{10}^{\rm GW}$ & $f_l\,[\rm{Hz}]$ & $l_{f_l}$ & $\rho_{\rm net}$ & $\log_{10}\mathcal{B}^{\rm E}_{\rm C}$\\
\midrule
\endhead
\bottomrule
\endfoot
\input{Tables/events-summary-table-with-egw-and-best-mean-anomaly}
\end{longtable}
\footnotetext[\capfn]{We use the version of the code available at \href{https://git.ligo.org/md.shaikh/gw_eccentricity}{https://git.ligo.org/md.shaikh/gw\_eccentricity} with git hash \texttt{7b352fb09cd75a6d4faa067ff830545f65f44588}, utilizing the posterior post-processing functionality of the package along with its \texttt{ESIGMAHM} plugin.}
\endgroup
\twocolumngrid

\section{Notes on Figures~\ref{fig: events-summary1} and~\ref{fig: events-summary2}}
\label{sec: catalog-figure-technical-notes}
All curves are Gaussian kernel density estimates (KDEs) of the samples, with bandwidths from Scott's rule~\citep{scott1992multivariate}, computed in $\log_{10}$ of $\chirpmass{}$, $q$, and $d_{\rm L}$, and reflected at the boundaries of the prior range of each analysis. The mean anomaly $l$ is an angle, so its KDEs are instead periodic on $[0, 2\pi)$. Because Scott's rule sets the bandwidth from the spread of the samples, which for an angle depends on where the circle is cut open, we cut it opposite to the circular mean of the samples (i.e., $\arg \,\langle e^{il}\rangle$) before computing the KDE. Otherwise, a posterior peaked near $l = 0 \equiv 2\pi$ would appear spread over the whole range and be strongly oversmoothed.

Within each cell, all curves (the \imresigmahm{} ones in the upper half, the LVK ones in the lower half, and the priors) are normalized to unit area and drawn on one common vertical scale, set by the tallest curve in the cell, so their densities can be compared directly. The exception is the $d_{\rm L}$ column. There the priors rise steeply up to the upper end of their range, far above the posteriors, so each prior curve is scaled to its own peak and does not set the common scale of the posteriors.

The \imresigmahm{} priors are drawn from the analytic priors stored in the result files. For the LVK analyses, we show the priors of the \imrphenomxphm{} analyses, using the stored prior samples where available and otherwise drawing samples from the stored analytic priors; the \seobnrvfourphm{} analyses store neither. For GW170608, GW190707, GW190720, GW190725 and GW190728, neither prior samples nor analytic priors are stored, so the LVK prior is drawn from the chirp-mass, mass-ratio, component-mass, spin-magnitude and distance ranges in their \texttt{LALInference}~\citep{Veitch:2014wba} configuration files.

We use the cosmologically reweighted results (\texttt{*\_mixed\_cosmo.h5}). Their posteriors were reweighted from the luminosity-distance prior used in sampling, uniform in Euclidean volume ($\propto d_{\rm L}^2$), to a prior uniform in comoving volume and source-frame time. Their stored prior samples and analytic priors, however, still correspond to the $\propto d_{\rm L}^2$ sampling prior. For the priors of the source-frame chirp mass and the luminosity distance, we therefore draw samples from the analytic \imrphenomxphm{} priors of each release (from the configuration-file priors for the five events above), with the luminosity-distance prior replaced by a prior uniform in comoving volume and source-frame time over the same distance range, in the cosmology of the release~\citep{Planck:2015fie}. We then convert the samples to the source frame, $\mathcal{M}^{\rm src} = \mathcal{M}^{\rm det}/(1+z)$, with the redshift $z(d_{\rm L})$ computed in the same cosmology.

For each event, the mean-anomaly posterior $l_f$ at $f\,$Hz (and likewise $l_{\rm ISCO}^{\rm Schw}$) is shown only if \textit{all} the $l_{10}$ posterior samples could be evolved to that frequency. All frequencies refer to the detector-frame orbit-averaged frequency of the $(2,2)$ mode.

%% file: Tables/events-summary-table-with-egw-and-best-mean-anomaly.tex
GW150914\_095045 & $34.0^{+4.3}_{-2.3}$ & $29.9^{+2.3}_{-3.8}$ & $-0.06^{+0.10}_{-0.10}$ & $0.46^{+0.14}_{-0.16}$ & $0.07^{+0.09}_{-0.06}$ & $0.08^{+0.10}_{-0.07}$ & $30$ & $1.53^{+1.92}_{-1.74}$ & $26.0$ & $-0.16^{\pm 0.14}$ \\
GW151012\_095443 & $25.9^{+16.6}_{-7.1}$ & $13.5^{+4.9}_{-4.9}$ & $0.19^{+0.31}_{-0.25}$ & $0.98^{+0.67}_{-0.47}$ & $0.16^{+0.19}_{-0.15}$ & $0.19^{+0.21}_{-0.17}$ & $50$ & $0.04^{+2.35}_{-2.27}$ & $9.3$ & $-0.01^{\pm 0.11}$ \\
GW151226\_033853$^{\dagger}$ & $14.3^{+5.9}_{-3.7}$ & $7.4^{+2.4}_{-1.9}$ & $0.18^{+0.17}_{-0.09}$ & $0.46^{+0.18}_{-0.21}$ & $0.05^{+0.09}_{-0.05}$ & $0.06^{+0.10}_{-0.05}$ & -- & -- & $12.6$ & $-0.32^{\pm 0.13}$ \\
GW170104\_101158 & $28.2^{+6.0}_{-3.7}$ & $21.3^{+3.7}_{-4.1}$ & $-0.03^{+0.16}_{-0.17}$ & $1.09^{+0.41}_{-0.48}$ & $0.08^{+0.14}_{-0.07}$ & $0.09^{+0.17}_{-0.08}$ & $45$ & $2.48^{+2.63}_{-2.31}$ & $13.8$ & -- \\
GW170608\_020116$^{\dagger}$ & $12.1^{+9.8}_{-2.7}$ & $7.0^{+1.9}_{-2.7}$ & $0.04^{+0.30}_{-0.09}$ & $0.33^{+0.12}_{-0.12}$ & $0.06^{+0.14}_{-0.05}$ & $0.06^{+0.15}_{-0.06}$ & $35$ & $0.42^{+2.33}_{-2.73}$ & $15.3$ & $-0.61^{\pm 0.14}$ \\
GW170729\_185629$^{\dagger}$ & $55.4^{+11.3}_{-12.1}$ & $32.4^{+11.0}_{-9.2}$ & $0.33^{+0.22}_{-0.23}$ & $2.53^{+1.64}_{-1.27}$ & $0.12^{+0.28}_{-0.11}$ & $0.15^{+0.35}_{-0.14}$ & -- & -- & $10.7$ & $-0.14^{\pm 0.11}$ \\
GW170809\_082821 & $33.3^{+7.7}_{-4.5}$ & $25.2^{+4.2}_{-5.4}$ & $0.11^{+0.16}_{-0.17}$ & $1.08^{+0.33}_{-0.43}$ & $0.07^{+0.12}_{-0.06}$ & $0.09^{+0.15}_{-0.08}$ & -- & -- & $12.8$ & -- \\
GW170814\_103043 & $30.9^{+5.8}_{-3.5}$ & $24.4^{+2.9}_{-3.7}$ & $0.05^{+0.12}_{-0.12}$ & $0.57^{+0.19}_{-0.23}$ & $0.08^{+0.11}_{-0.07}$ & $0.09^{+0.13}_{-0.08}$ & $55$ & $1.95^{+2.45}_{-2.21}$ & $17.6$ & -- \\
GW170818\_022509 & $33.9^{+6.6}_{-3.9}$ & $27.5^{+3.7}_{-4.8}$ & $-0.01^{+0.17}_{-0.20}$ & $1.22^{+0.37}_{-0.44}$ & $0.07^{+0.13}_{-0.06}$ & $0.08^{+0.15}_{-0.07}$ & -- & -- & $11.9$ & -- \\
GW170823\_131358 & $37.7^{+9.4}_{-5.8}$ & $29.4^{+6.1}_{-7.1}$ & $0.09^{+0.21}_{-0.24}$ & $1.99^{+0.92}_{-0.95}$ & $0.10^{+0.16}_{-0.09}$ & $0.13^{+0.19}_{-0.11}$ & -- & -- & $12.1$ & -- \\
GW190403\_051519 & $81.7^{+26.2}_{-30.9}$ & $20.7^{+28.7}_{-5.8}$ & $0.80^{+0.15}_{-0.23}$ & $8.36^{+6.35}_{-4.06}$ & $0.15^{+0.17}_{-0.13}$ & -- & -- & -- & $7.5$ & $0.25^{\pm 0.10}$ \\
GW190408\_181802 & $24.6^{+4.8}_{-3.3}$ & $18.8^{+3.3}_{-3.6}$ & $-0.04^{+0.13}_{-0.16}$ & $1.48^{+0.49}_{-0.65}$ & $0.12^{+0.11}_{-0.11}$ & $0.14^{+0.13}_{-0.13}$ & $30$ & $0.07^{+1.98}_{-1.67}$ & $14.7$ & $-0.05^{\pm 0.13}$ \\
GW190412\_053044 & $32.8^{+4.9}_{-3.8}$ & $8.1^{+1.0}_{-0.9}$ & $0.25^{+0.10}_{-0.09}$ & $0.63^{+0.19}_{-0.19}$ & $0.04^{+0.08}_{-0.04}$ & $0.05^{+0.09}_{-0.04}$ & -- & -- & $19.7$ & -- \\
GW190413\_052954 & $32.9^{+10.6}_{-6.4}$ & $24.3^{+6.5}_{-6.9}$ & $-0.02^{+0.34}_{-0.41}$ & $3.36^{+2.19}_{-1.48}$ & $0.17^{+0.26}_{-0.15}$ & $0.21^{+0.32}_{-0.18}$ & $25$ & $5.84^{+2.84}_{-2.15}$ & $9.0$ & -- \\
GW190413\_134308 & $47.7^{+12.5}_{-9.4}$ & $34.5^{+10.3}_{-11.7}$ & $0.03^{+0.30}_{-0.41}$ & $4.01^{+2.45}_{-1.91}$ & $0.19^{+0.20}_{-0.17}$ & $0.26^{+0.27}_{-0.23}$ & -- & -- & $10.5$ & -- \\
GW190421\_213856 & $41.5^{+10.0}_{-7.3}$ & $31.9^{+8.6}_{-9.5}$ & $-0.15^{+0.26}_{-0.33}$ & $2.34^{+1.54}_{-1.22}$ & $0.13^{+0.28}_{-0.12}$ & $0.17^{+0.35}_{-0.15}$ & $25$ & $1.04^{+2.41}_{-2.64}$ & $10.8$ & $-0.16^{\pm 0.11}$ \\
GW190426\_190642 & $110.2^{+51.7}_{-27.7}$ & $72.2^{+31.7}_{-39.5}$ & $0.36^{+0.43}_{-0.69}$ & $4.43^{+3.54}_{-2.41}$ & $0.03^{+0.08}_{-0.02}$ & -- & -- & -- & $8.7$ & $-0.56^{\pm 0.09}$ \\
GW190503\_185404 & $40.6^{+8.8}_{-7.4}$ & $25.5^{+9.4}_{-8.5}$ & $-0.13^{+0.32}_{-0.38}$ & $1.46^{+0.73}_{-0.54}$ & $0.40^{+0.09}_{-0.36}$ & $0.49^{+0.12}_{-0.45}$ & $35$ & $2.75^{+1.26}_{-3.04}$ & $12.4$ & $0.26^{\pm 0.13}$ \\
GW190512\_180714 & $24.3^{+5.9}_{-6.4}$ & $12.3^{+3.7}_{-2.3}$ & $0.05^{+0.13}_{-0.14}$ & $1.43^{+0.54}_{-0.58}$ & $0.07^{+0.12}_{-0.06}$ & $0.08^{+0.14}_{-0.07}$ & -- & -- & $12.7$ & -- \\
GW190513\_205428 & $39.3^{+8.4}_{-11.7}$ & $16.1^{+8.9}_{-3.2}$ & $0.13^{+0.22}_{-0.18}$ & $2.01^{+0.78}_{-0.78}$ & $0.16^{+0.12}_{-0.14}$ & $0.19^{+0.15}_{-0.16}$ & $35$ & $0.46^{+1.42}_{-1.29}$ & $12.8$ & $0.10^{\pm 0.12}$ \\
GW190514\_065416 & $38.9^{+14.1}_{-8.5}$ & $27.4^{+9.5}_{-10.0}$ & $-0.23^{+0.42}_{-0.46}$ & $3.61^{+2.66}_{-1.97}$ & $0.23^{+0.20}_{-0.21}$ & $0.30^{+0.25}_{-0.26}$ & -- & -- & $8.1$ & -- \\
GW190517\_055101 & $34.8^{+8.2}_{-6.5}$ & $26.2^{+5.8}_{-6.4}$ & $0.64^{+0.16}_{-0.18}$ & $2.19^{+1.76}_{-1.04}$ & $0.13^{+0.21}_{-0.11}$ & $0.15^{+0.24}_{-0.13}$ & -- & -- & $10.5$ & -- \\
GW190519\_153544 & $59.2^{+10.8}_{-10.6}$ & $41.1^{+11.2}_{-11.1}$ & $0.46^{+0.17}_{-0.20}$ & $3.61^{+1.70}_{-1.56}$ & $0.15^{+0.21}_{-0.13}$ & -- & -- & -- & $15.8$ & -- \\
GW190521\_030229$^{\dagger}$ & $97.0^{+17.5}_{-18.8}$ & $54.4^{+15.7}_{-14.5}$ & $-0.16^{+0.42}_{-0.41}$ & $3.22^{+2.71}_{-1.75}$ & $0.08^{+0.09}_{-0.07}$ & -- & -- & -- & $14.3$ & $-0.06^{\pm 0.12}$ \\
GW190521\_074359 & $42.5^{+4.6}_{-3.9}$ & $35.7^{+3.9}_{-5.0}$ & $0.11^{+0.09}_{-0.10}$ & $0.85^{+0.41}_{-0.30}$ & $0.06^{+0.08}_{-0.05}$ & $0.07^{+0.10}_{-0.06}$ & $30$ & $2.97^{+2.13}_{-1.85}$ & $26.0$ & $-0.38^{\pm 0.14}$ \\
GW190527\_092055 & $36.3^{+20.5}_{-9.1}$ & $23.8^{+12.9}_{-9.8}$ & $0.14^{+0.34}_{-0.40}$ & $2.71^{+3.37}_{-1.46}$ & $0.20^{+0.23}_{-0.18}$ & $0.24^{+0.29}_{-0.22}$ & $25$ & $1.98^{+2.24}_{-2.85}$ & $8.0$ & $0.07^{\pm 0.10}$ \\
GW190602\_175927 & $68.0^{+16.8}_{-12.6}$ & $47.1^{+13.7}_{-17.0}$ & $0.21^{+0.25}_{-0.30}$ & $3.18^{+2.01}_{-1.41}$ & $0.16^{+0.18}_{-0.15}$ & -- & -- & -- & $13.2$ & -- \\
\textcolor[HTML]{0072B2}{\textbf{GW190620\_030421}$^{\dagger}$} & $54.5^{+12.5}_{-10.7}$ & $35.6^{+11.7}_{-10.1}$ & $0.36^{+0.22}_{-0.23}$ & $3.12^{+1.60}_{-1.47}$ & $0.38^{+0.04}_{-0.33}$ & $0.48^{+0.08}_{-0.41}$ & $25$ & $2.95^{+1.25}_{-1.45}$ & $12.5$ & $0.61^{\pm 0.11}$ \\
GW190630\_185205 & $36.1^{+7.2}_{-6.0}$ & $23.9^{+5.1}_{-4.8}$ & $0.15^{+0.13}_{-0.14}$ & $0.84^{+0.51}_{-0.37}$ & $0.05^{+0.09}_{-0.05}$ & $0.06^{+0.10}_{-0.05}$ & -- & -- & $16.4$ & -- \\
\textcolor[HTML]{0072B2}{\textbf{GW190701\_203306}$^{\dagger}$} & $52.0^{+10.8}_{-7.3}$ & $39.6^{+8.1}_{-11.0}$ & $-0.21^{+0.28}_{-0.35}$ & $1.92^{+0.75}_{-0.71}$ & $0.32^{+0.10}_{-0.26}$ & $0.42^{+0.14}_{-0.34}$ & $25$ & $3.26^{+2.83}_{-0.90}$ & $11.5$ & $0.48^{\pm 0.13}$ \\
GW190706\_222641 & $71.7^{+18.7}_{-17.1}$ & $44.5^{+17.5}_{-14.9}$ & $0.41^{+0.26}_{-0.29}$ & $3.57^{+3.03}_{-2.06}$ & $0.16^{+0.17}_{-0.14}$ & -- & -- & -- & $13.4$ & -- \\
GW190707\_093326 & $11.2^{+3.3}_{-1.4}$ & $8.7^{+1.2}_{-1.8}$ & $-0.09^{+0.11}_{-0.07}$ & $0.76^{+0.35}_{-0.35}$ & $0.09^{+0.14}_{-0.08}$ & $0.10^{+0.15}_{-0.09}$ & -- & -- & $13.2$ & $-0.32^{\pm 0.13}$ \\
GW190708\_232457 & $17.6^{+6.1}_{-2.4}$ & $13.1^{+2.0}_{-3.2}$ & $0.01^{+0.13}_{-0.09}$ & $0.90^{+0.32}_{-0.39}$ & $0.12^{+0.12}_{-0.10}$ & $0.13^{+0.13}_{-0.11}$ & $35$ & $5.53^{+1.72}_{-1.42}$ & $13.5$ & $-0.10^{\pm 0.12}$ \\
GW190719\_215514 & $39.4^{+59.0}_{-13.3}$ & $21.3^{+11.4}_{-6.9}$ & $0.45^{+0.43}_{-0.41}$ & $4.21^{+4.25}_{-2.37}$ & $0.18^{+0.25}_{-0.16}$ & $0.22^{+0.30}_{-0.20}$ & -- & -- & $7.9$ & -- \\
GW190720\_000836 & $15.4^{+5.6}_{-4.9}$ & $6.8^{+2.6}_{-1.6}$ & $0.21^{+0.16}_{-0.16}$ & $0.89^{+0.59}_{-0.39}$ & $0.10^{+0.12}_{-0.09}$ & $0.11^{+0.13}_{-0.10}$ & $30$ & $1.24^{+2.21}_{-2.44}$ & $10.3$ & $-0.36^{\pm 0.13}$ \\
GW190725\_174728 & $13.1^{+7.5}_{-4.3}$ & $5.7^{+2.4}_{-1.8}$ & $-0.05^{+0.32}_{-0.27}$ & $1.04^{+0.51}_{-0.46}$ & $0.10^{+0.17}_{-0.09}$ & $0.10^{+0.18}_{-0.09}$ & -- & -- & $9.2$ & -- \\
GW190727\_060333 & $38.2^{+7.6}_{-5.3}$ & $30.3^{+5.9}_{-6.9}$ & $0.14^{+0.24}_{-0.27}$ & $3.06^{+1.14}_{-1.21}$ & $0.28^{+0.17}_{-0.25}$ & $0.35^{+0.23}_{-0.31}$ & $35$ & $0.86^{+2.29}_{-2.60}$ & $11.8$ & $0.20^{\pm 0.12}$ \\
GW190728\_064510 & $19.5^{+4.0}_{-9.0}$ & $5.7^{+3.8}_{-0.9}$ & $0.30^{+0.16}_{-0.25}$ & $0.80^{+0.29}_{-0.33}$ & $0.27^{+0.04}_{-0.26}$ & $0.30^{+0.04}_{-0.28}$ & $25$ & $2.51^{+2.50}_{-1.57}$ & $13.5$ & $0.10^{\pm 0.14}$ \\
GW190731\_140936 & $41.1^{+11.5}_{-8.6}$ & $29.8^{+10.0}_{-10.2}$ & $0.13^{+0.25}_{-0.34}$ & $3.40^{+2.59}_{-1.85}$ & $0.25^{+0.18}_{-0.22}$ & $0.31^{+0.22}_{-0.28}$ & $30$ & $2.52^{+1.25}_{-3.09}$ & $8.9$ & $0.13^{\pm 0.10}$ \\
GW190803\_022701 & $37.0^{+9.6}_{-6.5}$ & $27.8^{+7.3}_{-8.1}$ & $-0.01^{+0.27}_{-0.33}$ & $3.15^{+1.72}_{-1.52}$ & $0.21^{+0.22}_{-0.19}$ & $0.27^{+0.28}_{-0.24}$ & $25$ & $5.31^{+2.64}_{-1.91}$ & $9.3$ & $0.00^{\pm 0.10}$ \\
GW190805\_211137 & $44.9^{+15.9}_{-10.9}$ & $31.7^{+12.5}_{-10.6}$ & $0.55^{+0.28}_{-0.35}$ & $6.35^{+4.38}_{-3.46}$ & $0.21^{+0.19}_{-0.19}$ & $0.27^{+0.25}_{-0.24}$ & -- & -- & $8.0$ & $0.10^{\pm 0.10}$ \\
GW190828\_063405 & $32.3^{+5.0}_{-4.0}$ & $26.1^{+4.3}_{-4.4}$ & $0.20^{+0.12}_{-0.13}$ & $2.06^{+0.66}_{-0.85}$ & $0.18^{+0.10}_{-0.15}$ & $0.22^{+0.12}_{-0.18}$ & $35$ & $5.94^{+0.96}_{-1.01}$ & $16.7$ & $0.23^{\pm 0.13}$ \\
GW190828\_065509 & $25.6^{+6.4}_{-7.7}$ & $10.0^{+3.6}_{-1.8}$ & $0.08^{+0.17}_{-0.21}$ & $1.48^{+0.71}_{-0.68}$ & $0.14^{+0.12}_{-0.12}$ & $0.15^{+0.13}_{-0.14}$ & $40$ & $5.31^{+1.91}_{-2.44}$ & $10.4$ & $-0.09^{\pm 0.12}$ \\
GW190910\_112807 & $42.6^{+7.4}_{-6.1}$ & $33.2^{+6.2}_{-6.1}$ & $-0.01^{+0.18}_{-0.18}$ & $1.61^{+1.01}_{-0.75}$ & $0.12^{+0.11}_{-0.11}$ & $0.15^{+0.14}_{-0.13}$ & $25$ & $5.54^{+1.90}_{-1.72}$ & $14.5$ & $-0.09^{\pm 0.11}$ \\
GW190915\_235702 & $31.1^{+6.5}_{-4.3}$ & $23.9^{+4.1}_{-4.6}$ & $-0.07^{+0.20}_{-0.22}$ & $1.73^{+0.69}_{-0.69}$ & $0.20^{+0.09}_{-0.17}$ & $0.24^{+0.11}_{-0.20}$ & $30$ & $2.11^{+1.24}_{-0.95}$ & $13.1$ & $0.21^{\pm 0.12}$ \\
GW190916\_200658 & $46.1^{+18.3}_{-13.6}$ & $25.5^{+13.5}_{-10.4}$ & $0.37^{+0.34}_{-0.41}$ & $5.40^{+4.42}_{-2.83}$ & $0.21^{+0.20}_{-0.18}$ & $0.27^{+0.27}_{-0.23}$ & -- & -- & $8.1$ & -- \\
GW190925\_232845 & $21.3^{+8.8}_{-3.2}$ & $15.6^{+2.7}_{-4.3}$ & $0.10^{+0.20}_{-0.18}$ & $0.88^{+0.38}_{-0.36}$ & $0.12^{+0.18}_{-0.10}$ & $0.13^{+0.21}_{-0.12}$ & $40$ & $0.77^{+2.49}_{-2.39}$ & $9.7$ & -- \\
GW190926\_050336 & $37.7^{+16.4}_{-9.9}$ & $22.9^{+10.2}_{-9.5}$ & $-0.12^{+0.35}_{-0.47}$ & $3.59^{+3.16}_{-2.02}$ & $0.22^{+0.20}_{-0.20}$ & $0.28^{+0.25}_{-0.25}$ & $25$ & $4.07^{+2.81}_{-2.15}$ & $8.1$ & $0.13^{\pm 0.10}$ \\
GW190929\_012149$^{\dagger}$ & $62.8^{+13.9}_{-14.3}$ & $26.6^{+14.0}_{-11.2}$ & $-0.12^{+0.31}_{-0.36}$ & $3.05^{+2.42}_{-1.32}$ & $0.17^{+0.21}_{-0.16}$ & $0.24^{+0.29}_{-0.21}$ & -- & -- & $9.7$ & $0.11^{\pm 0.10}$ \\
GW190930\_133541 & $18.4^{+7.3}_{-8.1}$ & $5.7^{+3.7}_{-1.3}$ & $0.28^{+0.21}_{-0.29}$ & $0.69^{+0.32}_{-0.30}$ & $0.17^{+0.12}_{-0.15}$ & $0.18^{+0.13}_{-0.16}$ & $60$ & $3.46^{+2.12}_{-1.82}$ & $10.0$ & $0.04^{\pm 0.12}$ \\
GW191103\_012549 & $13.6^{+6.6}_{-3.7}$ & $6.9^{+2.5}_{-2.0}$ & $0.23^{+0.20}_{-0.16}$ & $0.97^{+0.48}_{-0.48}$ & $0.13^{+0.15}_{-0.12}$ & $0.14^{+0.17}_{-0.13}$ & $35$ & $6.06^{+2.45}_{-2.53}$ & $9.0$ & -- \\
GW191105\_143521 & $10.7^{+5.5}_{-1.7}$ & $7.6^{+1.4}_{-2.3}$ & $-0.06^{+0.21}_{-0.13}$ & $1.12^{+0.43}_{-0.48}$ & $0.12^{+0.14}_{-0.11}$ & $0.13^{+0.15}_{-0.11}$ & $35$ & $4.06^{+2.40}_{-2.42}$ & $9.7$ & -- \\
GW191109\_010717$^{\dagger}$ & $63.6^{+7.1}_{-8.1}$ & $38.8^{+10.5}_{-8.7}$ & $-0.43^{+0.23}_{-0.23}$ & $1.15^{+0.73}_{-0.47}$ & $0.15^{+0.14}_{-0.13}$ & $0.20^{+0.18}_{-0.17}$ & $20$ & $1.24^{+1.52}_{-2.72}$ & $17.3$ & $0.12^{\pm 0.13}$ \\
GW191113\_071753 & $22.7^{+8.0}_{-7.8}$ & $6.9^{+3.0}_{-1.3}$ & $-0.33^{+0.59}_{-0.36}$ & $1.24^{+0.96}_{-0.56}$ & $0.20^{+0.13}_{-0.18}$ & $0.22^{+0.15}_{-0.20}$ & $40$ & $5.89^{+2.35}_{-1.69}$ & $8.0$ & $-0.06^{\pm 0.12}$ \\
GW191126\_115259 & $12.3^{+6.9}_{-2.4}$ & $8.3^{+1.9}_{-2.6}$ & $0.19^{+0.20}_{-0.16}$ & $1.50^{+0.74}_{-0.72}$ & $0.20^{+0.12}_{-0.17}$ & $0.22^{+0.13}_{-0.18}$ & $50$ & $1.59^{+1.79}_{-1.59}$ & $8.6$ & $0.24^{\pm 0.12}$ \\
GW191127\_050227 & $52.8^{+32.0}_{-16.6}$ & $28.2^{+14.8}_{-12.2}$ & $0.40^{+0.36}_{-0.47}$ & $4.41^{+3.28}_{-2.36}$ & $0.19^{+0.19}_{-0.17}$ & $0.25^{+0.24}_{-0.22}$ & -- & -- & $9.1$ & -- \\
GW191129\_134029 & $11.4^{+4.7}_{-2.6}$ & $6.4^{+1.8}_{-1.6}$ & $0.04^{+0.20}_{-0.11}$ & $0.72^{+0.28}_{-0.32}$ & $0.08^{+0.11}_{-0.07}$ & $0.08^{+0.12}_{-0.08}$ & $35$ & $2.13^{+2.16}_{-2.33}$ & $13.3$ & $-0.30^{\pm 0.13}$ \\
GW191204\_110529 & $26.7^{+11.2}_{-5.9}$ & $19.3^{+5.3}_{-6.0}$ & $0.02^{+0.28}_{-0.35}$ & $1.78^{+1.92}_{-1.06}$ & $0.10^{+0.18}_{-0.09}$ & $0.12^{+0.21}_{-0.11}$ & -- & -- & $8.8$ & -- \\
\textcolor[HTML]{0072B2}{\textbf{GW191204\_171526}} & $12.3^{+2.5}_{-2.0}$ & $7.9^{+1.6}_{-1.2}$ & $0.13^{+0.08}_{-0.06}$ & $0.64^{+0.17}_{-0.23}$ & $0.14^{+0.05}_{-0.07}$ & $0.15^{+0.05}_{-0.07}$ & $30$ & $2.42^{+0.71}_{-0.68}$ & $17.7$ & $1.06^{\pm 0.14}$ \\
GW191215\_223052 & $23.7^{+6.0}_{-3.6}$ & $17.9^{+3.5}_{-3.5}$ & $-0.04^{+0.18}_{-0.23}$ & $2.15^{+0.81}_{-0.93}$ & $0.15^{+0.22}_{-0.14}$ & $0.18^{+0.26}_{-0.16}$ & $50$ & $6.19^{+2.06}_{-2.05}$ & $11.1$ & $-0.02^{\pm 0.12}$ \\
GW191216\_213338 & $18.7^{+2.9}_{-6.9}$ & $5.3^{+2.6}_{-0.6}$ & $0.25^{+0.15}_{-0.19}$ & $0.33^{+0.09}_{-0.11}$ & $0.12^{+0.12}_{-0.11}$ & $0.13^{+0.13}_{-0.12}$ & $85$ & $3.31^{+2.43}_{-2.10}$ & $18.7$ & $-0.18^{\pm 0.14}$ \\
GW191222\_033537 & $45.2^{+11.3}_{-8.2}$ & $33.1^{+9.6}_{-10.8}$ & $-0.07^{+0.23}_{-0.29}$ & $2.80^{+1.69}_{-1.51}$ & $0.18^{+0.22}_{-0.16}$ & $0.23^{+0.28}_{-0.20}$ & $25$ & $1.15^{+1.71}_{-2.77}$ & $12.5$ & $0.07^{\pm 0.11}$ \\
GW191230\_180458 & $48.2^{+12.1}_{-8.7}$ & $36.8^{+10.3}_{-11.0}$ & $-0.10^{+0.31}_{-0.40}$ & $4.10^{+2.27}_{-1.93}$ & $0.17^{+0.21}_{-0.16}$ & $0.24^{+0.29}_{-0.21}$ & -- & -- & $10.4$ & -- \\
GW200112\_155838 & $35.2^{+6.2}_{-4.1}$ & $28.0^{+4.1}_{-4.9}$ & $0.08^{+0.13}_{-0.14}$ & $1.30^{+0.43}_{-0.49}$ & $0.05^{+0.09}_{-0.04}$ & $0.06^{+0.10}_{-0.05}$ & -- & -- & $19.8$ & -- \\
GW200128\_022011 & $41.7^{+11.2}_{-8.4}$ & $32.8^{+8.5}_{-8.6}$ & $0.12^{+0.21}_{-0.23}$ & $3.20^{+2.44}_{-1.66}$ & $0.14^{+0.18}_{-0.13}$ & $0.18^{+0.23}_{-0.16}$ & $25$ & $0.32^{+2.37}_{-2.13}$ & $10.7$ & -- \\
\textcolor[HTML]{0072B2}{\textbf{GW200129\_065458}$^{\dagger}$} & $34.2^{+3.3}_{-3.0}$ & $28.3^{+2.8}_{-3.2}$ & $0.10^{+0.07}_{-0.07}$ & $0.70^{+0.33}_{-0.28}$ & $0.23^{+0.04}_{-0.07}$ & $0.27^{+0.05}_{-0.09}$ & $30$ & $6.17^{+0.31}_{-0.33}$ & $27.2$ & $3.57^{\pm 0.15}$ \\
GW200202\_154313 & $10.0^{+4.8}_{-1.4}$ & $7.4^{+1.1}_{-2.2}$ & $-0.01^{+0.18}_{-0.08}$ & $0.40^{+0.14}_{-0.17}$ & $0.09^{+0.12}_{-0.08}$ & $0.09^{+0.12}_{-0.08}$ & $70$ & $4.87^{+2.10}_{-2.27}$ & $10.9$ & $-0.20^{\pm 0.14}$ \\
GW200208\_130117 & $37.4^{+9.1}_{-6.2}$ & $26.6^{+6.4}_{-7.2}$ & $-0.12^{+0.27}_{-0.30}$ & $2.20^{+1.01}_{-0.85}$ & $0.12^{+0.19}_{-0.11}$ & $0.15^{+0.23}_{-0.13}$ & $20$ & $0.09^{+2.46}_{-2.60}$ & $10.8$ & -- \\
\textcolor[HTML]{0072B2}{\textbf{GW200208\_222617}$^{\dagger}$} & $27.8^{+38.1}_{-7.7}$ & $15.8^{+6.5}_{-6.0}$ & $0.24^{+0.60}_{-0.27}$ & $3.27^{+4.88}_{-1.67}$ & $0.30^{+0.13}_{-0.21}$ & $0.35^{+0.16}_{-0.24}$ & $30$ & $1.35^{+1.87}_{-1.57}$ & $7.8$ & $0.74^{\pm 0.11}$ \\
GW200209\_085452 & $34.8^{+9.8}_{-6.5}$ & $27.4^{+7.4}_{-6.9}$ & $-0.17^{+0.26}_{-0.33}$ & $3.04^{+2.04}_{-1.78}$ & $0.24^{+0.19}_{-0.21}$ & $0.29^{+0.23}_{-0.26}$ & $30$ & $5.78^{+1.77}_{-2.56}$ & $9.7$ & -- \\
GW200216\_220804 & $49.7^{+16.9}_{-11.7}$ & $31.3^{+13.2}_{-15.5}$ & $0.18^{+0.38}_{-0.55}$ & $4.19^{+3.25}_{-2.38}$ & $0.20^{+0.20}_{-0.18}$ & $0.26^{+0.26}_{-0.23}$ & -- & -- & $8.1$ & -- \\
GW200219\_094415 & $36.3^{+9.1}_{-6.3}$ & $27.4^{+7.4}_{-8.4}$ & $-0.19^{+0.28}_{-0.34}$ & $3.20^{+1.72}_{-1.50}$ & $0.19^{+0.24}_{-0.17}$ & $0.24^{+0.30}_{-0.22}$ & -- & -- & $10.7$ & $-0.03^{\pm 0.11}$ \\
GW200220\_061928 & $83.7^{+30.0}_{-22.1}$ & $57.1^{+26.1}_{-26.0}$ & $-0.02^{+0.50}_{-0.61}$ & $5.78^{+5.08}_{-3.16}$ & $0.05^{+0.09}_{-0.04}$ & -- & -- & -- & $7.2$ & -- \\
GW200220\_124850 & $37.7^{+11.6}_{-8.1}$ & $27.1^{+8.8}_{-8.7}$ & $-0.21^{+0.38}_{-0.45}$ & $3.79^{+2.89}_{-2.06}$ & $0.22^{+0.22}_{-0.20}$ & $0.29^{+0.28}_{-0.26}$ & -- & -- & $8.5$ & $0.02^{\pm 0.10}$ \\
GW200224\_222234 & $38.9^{+5.8}_{-4.0}$ & $32.1^{+4.3}_{-5.7}$ & $0.12^{+0.12}_{-0.14}$ & $1.76^{+0.45}_{-0.57}$ & $0.13^{+0.12}_{-0.11}$ & $0.16^{+0.14}_{-0.14}$ & $30$ & $0.69^{+1.95}_{-1.49}$ & $20.0$ & $-0.05^{\pm 0.14}$ \\
GW200225\_060421 & $18.1^{+3.8}_{-2.4}$ & $13.9^{+2.5}_{-2.5}$ & $-0.29^{+0.31}_{-0.19}$ & $1.12^{+0.51}_{-0.52}$ & $0.12^{+0.13}_{-0.11}$ & $0.14^{+0.15}_{-0.12}$ & $65$ & $0.31^{+2.28}_{-2.17}$ & $12.4$ & $-0.15^{\pm 0.12}$ \\
GW200302\_015811 & $38.3^{+7.7}_{-8.3}$ & $18.4^{+7.8}_{-4.0}$ & $-0.04^{+0.25}_{-0.23}$ & $1.27^{+0.98}_{-0.61}$ & $0.13^{+0.18}_{-0.11}$ & $0.15^{+0.22}_{-0.14}$ & $25$ & $5.49^{+2.24}_{-2.54}$ & $10.9$ & -- \\
GW200306\_093714 & $28.1^{+13.0}_{-7.0}$ & $16.2^{+6.3}_{-6.1}$ & $0.46^{+0.25}_{-0.51}$ & $2.32^{+1.76}_{-1.20}$ & $0.17^{+0.24}_{-0.15}$ & $0.19^{+0.27}_{-0.17}$ & $40$ & $3.10^{+2.54}_{-2.26}$ & $7.7$ & $-0.22^{\pm 0.10}$ \\
GW200308\_173609 & $33.2^{+26.7}_{-9.6}$ & $17.0^{+13.5}_{-5.8}$ & $0.78^{+0.16}_{-0.72}$ & $5.80^{+4.59}_{-2.82}$ & $0.14^{+0.14}_{-0.12}$ & -- & -- & -- & $7.1$ & $0.23^{\pm 0.11}$ \\
GW200311\_115853 & $33.2^{+5.7}_{-3.2}$ & $27.6^{+3.5}_{-5.3}$ & $-0.06^{+0.15}_{-0.16}$ & $1.14^{+0.28}_{-0.39}$ & $0.08^{+0.13}_{-0.07}$ & $0.09^{+0.16}_{-0.08}$ & $45$ & $0.21^{+2.86}_{-1.95}$ & $17.9$ & -- \\
GW200316\_215756 & $22.3^{+4.8}_{-10.3}$ & $5.3^{+3.2}_{-0.8}$ & $0.34^{+0.13}_{-0.29}$ & $0.92^{+0.55}_{-0.38}$ & $0.07^{+0.12}_{-0.06}$ & $0.08^{+0.13}_{-0.07}$ & -- & -- & $10.4$ & -- \\
GW200322\_091133 & $39.3^{+8.2}_{-13.1}$ & $8.1^{+2.7}_{-1.3}$ & $0.89^{+0.08}_{-0.36}$ & $2.60^{+1.61}_{-1.20}$ & $0.34^{+0.10}_{-0.26}$ & $0.40^{+0.11}_{-0.30}$ & $25$ & $2.92^{+2.00}_{-2.77}$ & $8.3$ & -- \\